\documentclass[10pt,conference,letterpaper]{IEEEtran}
\usepackage[letterpaper,top=54bp,bottom=72bp,left=45.35bp,right=45.35bp,columnsep=18bp]{geometry}
\usepackage{amsmath,amssymb,graphicx,booktabs,xcolor}
\usepackage[font=footnotesize,labelsep=colon]{caption}
\newcommand{\LFpanel}[2][1]{\includegraphics[scale=#1]{#2.pdf}}
\graphicspath{{figs/}}

\renewcommand{\thesection}{\arabic{section}}
\renewcommand{\thesectiondis}{\thesection.}
\renewcommand{\thesubsection}{\thesection.\arabic{subsection}}
\renewcommand{\thesubsectiondis}{\thesubsection.}
\renewcommand{\thesubsubsection}{\thesubsection.\arabic{subsubsection}}
\renewcommand{\thesubsubsectiondis}{\thesubsubsection.}
\renewcommand{\thetable}{\arabic{table}}
\renewcommand{\tablename}{Table}
\definecolor{ink}{HTML}{1E2329}
\definecolor{sec}{HTML}{5E6670}
\definecolor{hair}{HTML}{C8CDD4}
\definecolor{frz}{HTML}{ECEEF1}
\definecolor{frzs}{HTML}{8B939D}
\definecolor{keep}{HTML}{2563AB}
\definecolor{drop}{HTML}{C8374B}
\definecolor{geo}{HTML}{C27A12}
\newcommand{\ven}[1]{{\fontsize{6.5}{7.5}\selectfont\textcolor{sec}{(#1)}}}
\newcommand{\meth}[2]{#1 \ven{#2}}

\definecolor{b1}{HTML}{D8E7F8}\definecolor{b2}{HTML}{B0CEEC}\definecolor{b3}{HTML}{6FA3D6}\definecolor{b4}{HTML}{1F569B}
\definecolor{r1}{HTML}{FCDBC4}\definecolor{r2}{HTML}{F3AF8E}\definecolor{r3}{HTML}{DB7558}\definecolor{r4}{HTML}{B5303A}
\definecolor{n0}{HTML}{F1F3F5}
\colorlet{b1t}{ink}\colorlet{b2t}{ink}\colorlet{b3t}{ink}\colorlet{b4t}{white}\colorlet{r1t}{ink}\colorlet{r2t}{ink}\colorlet{r3t}{ink}\colorlet{r4t}{white}\colorlet{n0t}{ink}
\newlength{\cw}\newlength{\cx}
\newcommand{\cel}[3][\cw]{{\setlength{\fboxsep}{0pt}\colorbox{#2}{\makebox[#1][c]{\rule[-2.8pt]{0pt}{10pt}\textcolor{#2t}{#3}}}}}
\newcommand{\chg}[3]{\cel[\cx]{#1}{#2\hspace{2.2pt}{\fontsize{6}{7}\selectfont #3}}}
\newcommand{\iv}[1]{{\fontsize{6.5}{7.5}\selectfont #1}}
\newcommand{\ga}{\hskip 4pt}\newcommand{\gb}{\hskip 9pt}
\newcommand{\kb}[2]{{\setlength{\fboxsep}{0pt}\colorbox{#1}{\makebox[25pt][c]{\rule[-2pt]{0pt}{8pt}\textcolor{#1t}{#2}}}\hspace{1pt}}}
\newcommand{\kblue}{\kb{b1}{3--10\%}\kb{b2}{10--25\%}\kb{b3}{25--50\%}\kb{b4}{$\geq$50\%}}\newcommand{\kred}{\kb{r1}{3--10\%}\kb{r2}{10--25\%}\kb{r3}{25--50\%}}
\newcommand{\key}[2]{\par\vspace{3pt}{\fontsize{6.5}{7.5}\selectfont\textcolor{sec}{#1}\hspace{4pt}\kblue\hspace{9pt}\textcolor{sec}{#2}\hspace{4pt}\kred}}
\newcommand{\keyd}[2]{\par\vspace{3pt}{\fontsize{6.5}{7.5}\selectfont\textcolor{sec}{#1}\hspace{4pt}\kblue\hspace{9pt}\textcolor{sec}{#2}\hspace{4pt}\kred\kb{r4}{$\geq$50\%}}}
\newcommand{\keyb}[2]{\par\vspace{3pt}{\fontsize{6.5}{7.5}\selectfont\textcolor{sec}{#1}\hspace{4pt}\kblue}}
\newcommand{\keyc}[2]{\par\vspace{3pt}{\fontsize{6.5}{7.5}\selectfont\renewcommand{\arraystretch}{1.12}\begin{tabular}{@{}r@{\hspace{4pt}}l@{}}\textcolor{sec}{#1}&\kblue\\\textcolor{sec}{#2}&\kred\end{tabular}}}
\newcommand{\pointkey}[3]{\par\vspace{3pt}{\fontsize{6.5}{7.5}\selectfont\textcolor{sec}{higher after LaminaFuse by (points)}\hspace{4pt}\kb{b1}{#1--#2}\kb{b2}{#2--#3}\kb{b3}{$\geq$#3}\hspace{9pt}\textcolor{sec}{lower by}\hspace{4pt}\kb{r1}{#1--#2}}}
\newcommand{\pointkeyr}[2]{\par\vspace{3pt}{\fontsize{6.5}{7.5}\selectfont\textcolor{sec}{more correct matches by (points)}\hspace{4pt}\kb{b1}{$<$#1}\kb{b2}{#1--#2}\kb{b3}{$\geq$#2}\hspace{9pt}\textcolor{sec}{fewer by}\hspace{4pt}\kb{r1}{$<$#1}\kb{r2}{#1--#2}}}
\newcommand{\celltable}{\footnotesize\setlength{\tabcolsep}{.5pt}\renewcommand{\arraystretch}{1.18}}

\usepackage[hidelinks,bookmarksnumbered,pdftitle={Keep the Detail, Leave the Light: RGB-NIR Fusion for Depth at Night and under Overexposure}]{hyperref}

\begin{document}
\bstctlcite{IEEEcontrol}
\pagestyle{plain}
\setlength{\parskip}{0pt plus 0.01pt} 

\title{Keep the Detail, Leave the Light: RGB-NIR Fusion\\ for Depth at Night and under Overexposure}
\IEEEoverridecommandlockouts
\newcommand{\LuEmail}{luguoy@iu.edu}
\author{\IEEEauthorblockN{Daerhan Jianati}
\IEEEauthorblockA{University of Illinois Urbana-Champaign\\
daerhan2@illinois.edu}
\and
\IEEEauthorblockN{Guoyu Lu\textsuperscript{*}}
\IEEEauthorblockA{Indiana University Bloomington%
\ifx\LuEmail\empty\else\\\LuEmail\fi}
\thanks{\textsuperscript{*}Corresponding author.}}
\IEEEaftertitletext{%
\vspace*{-22bp}
\noindent\begin{minipage}{\textwidth}
\captionsetup{type=figure}
\centering
\includegraphics{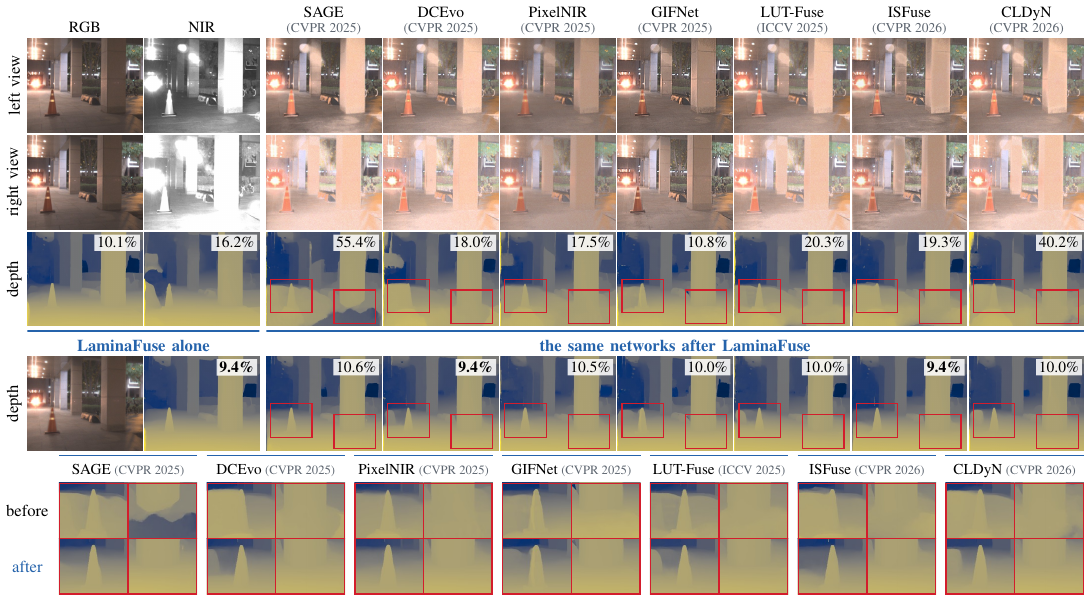}
\caption{Seven fusion networks on a night pair before and after base replacement. LaminaFuse alone appears at lower left. For each network, the bottom rows enlarge the boxed regions before and after LaminaFuse for the cone (left) and pavement (right). Depth from IGEV++~\cite{igev} (TPAMI 2025) runs from 2~m (yellow) to 50~m (blue). AbsRel uses valid LiDAR points across the pair, with the minimum in bold. Color images are brightened for display.}
\label{fig:teaser}
\end{minipage}\par\vspace{\dbltextfloatsep}%
}
\maketitle
\thispagestyle{plain}

\begin{abstract}
We present LaminaFuse, a training-free method for combining color (RGB) and near-infrared (NIR) images to estimate depth at night, even when a robot's lamp overexposes nearby surfaces. The lamp reveals texture in the dark. Yet in 28\% of the cases we tested, fusing RGB and NIR gave worse stereo depth than either input alone. We find that fusion also transfers broad variations in NIR brightness that can differ between views of the same surface. We separate this smooth component, the base, from local detail and derive how the share of NIR in the base affects the displacement of a match. The best share depends on the spatial scale of the brightness change as well as on its strength, and a search on images with known disturbances confirms the predicted shares. At night, however, a robot does not know the disturbance in advance, and a strong one can make any fixed share of NIR in the base costly. LaminaFuse therefore takes the base from RGB and the detail from both bands or from a fusion network. Which of the two inputs gives better depth depends on the scene and can change within seconds. Used alone, LaminaFuse has a lower mean stereo error than the better input in all three test sets, with no need to switch between them. After a fusion network, it lowers the mean error in 137 of 140 combinations of fusion network, stereo network, and test set. Across ten fusion networks, it reduces the depth error of 3D reconstructions by 26 to 46\%.
Code will be available at~\href{https://github.com/Darhan7/LaminaFuse}{\textcolor{keep}{\mbox{https://github.com/Darhan7/LaminaFuse}}}.
\end{abstract}

\begin{IEEEkeywords}
RGB-NIR fusion, stereo depth, night vision, overexposure, active illumination, 3D reconstruction
\end{IEEEkeywords}
\vspace{-6bp}

\section{Introduction}
\vspace{-3bp}
Mobile robots need depth at night, when color cameras record little more than street lamps and lit windows. A common remedy is a near-infrared (NIR) camera with its own lamp~\cite{pixelnir}. People do not see this light, and the NIR image shows texture that the color (RGB) image has lost in the dark. Image fusion merges the two images into one, so that stereo matching and 3D reconstruction can use both bands without any change. This is attractive because stereo networks that work in unseen scenes are available today~\cite{foundationstereo,fastfoundationstereo,las1}, and they expect ordinary images.

Consider the traffic cone scene in Fig.~\ref{fig:teaser}. Stereo finds depth with an error of 10.1\% from RGB and of 16.2\% from NIR. CLDyN~\cite{cldyn}, a recent fusion network, makes the scene easier to see, yet the depth error rises to 40.2\%. We found the same reversal in 28\% of the cases we tested across ten fusion networks~\cite{cddfuse,emma,cs2,sage,dcevo,pixelnir,gifnet,lut,isfuse,cldyn}. How can a clearer view make depth harder to estimate?

The right NIR image is about twice as bright as the left one, and the fused pairs inherit this difference. The difference alone does not explain the failure, because stereo still works on the NIR pair itself. We therefore look for the part of the fused image that causes it.

The robot's lamp reveals both the fine texture of a surface and a broad pattern of light across it. The texture helps to identify the same point in two views. The pattern can shift when the robot moves, and even a change in camera gain can make the point look different. A fusion trained to keep the brighter input at each pixel~\cite{cddfuse,dcevo} has good reason to preserve both. For depth, it may pay to give up much of the brightness that makes NIR useful to the eye.

We test this idea by keeping the local detail fixed and changing only the smooth part of the image, which we call the base. In the scene with the cone, taking the base from RGB brings the error of CLDyN down to 10.0\%, below that of either input. The detail is the same as before, so the failure lies in the base. How much harm a base does is not a matter of its strength alone. Two brightness changes of equal energy can move a match by very different amounts, depending on where the light varies relative to the texture in the matching window.

We derive this dependence from the squared error of window matching~\cite{okutomi1993}. The derivation predicts a favorable mixture of the two bases when the disturbance is known. At night it is unknown and can be large, which is a reason to take the base from RGB alone. LaminaFuse implements this choice in one step. It can combine the detail of both inputs directly or keep the detail selected by a trained fusion network.

Our contributions are (1) a study of when RGB-NIR fusion degrades stereo depth at night, (2) an analysis that relates the choice of base to the error of a match and predicts how the best mixture changes with spatial scale, and (3) LaminaFuse, a training-free method that replaces the base of an existing fusion and keeps its detail, for stereo and 3D reconstruction.

\section{Related Work}
\subsection{RGB-NIR Imaging in the Dark}
NIR light helps where visible light is scarce. Early work combined visible and infrared video of dark scenes~\cite{bilateral2007}, used a flash outside the visible range to remove the noise of a dark photograph~\cite{darkflash2009}, and transferred the contrast and the texture of an NIR image to a color photograph~\cite{zhang2008}. Recent networks denoise dark color images with NIR as a guide~\cite{darkvision,naid,fcenet}, and one of them learns how far each spatial frequency of the two bands can be trusted~\cite{fcenet}. The spectrum of the lamp can be designed for this purpose~\cite{spectrum2023}. RGB-NIR imaging has also reached 3D reconstruction, with a fusion in 3D space~\cite{dark3d2026} and Gaussian splatting that encodes the changing NIR light~\cite{nirgbgs2026}.

The PixelNIR data set brings RGB-NIR imaging to robot stereo. It offers pixel-aligned RGB and NIR stereo pairs, an NIR lamp on the robot, and a fusion for stereo networks~\cite{pixelnir}. A related system compares images with and without its NIR flash to recover shape and material~\cite{chung2026}. The same lamp that reveals texture can overexpose nearby surfaces, and its pattern moves across the scene as the robot travels.

\subsection{Fusion Networks}
Deep image fusion started with networks for exposure series and for infrared and visible pairs~\cite{deepfuse2017,densefuse2019,u2fusion2022}. Newer methods use a split into shared and modality-specific features~\cite{cddfuse}, equivariance constraints~\cite{emma}, contrastive learning~\cite{cs2}, semantic priors~\cite{sage}, evolutionary learning~\cite{dcevo}, one model for many fusion tasks~\cite{gifnet}, distilled look-up tables~\cite{lut}, or a masked diffusion model~\cite{maskdifuser}. The most recent ones learn features that stay stable when parts of the inputs are masked~\cite{isfuse} or adapt the fusion to the task that uses the image~\cite{cldyn}. Others are trained together with a detection or segmentation task~\cite{tardal,segmif2023}, remove the need for strictly paired training data~\cite{aptp}, follow human ratings~\cite{evafusion}, or target night scenes~\cite{dts2}. Most of them are trained and tested on single images for image quality or recognition. Whether the fused images of two views agree is not part of these goals.

\subsection{Base and Detail}
Splitting an image into a smooth base and local detail is a classical tool. In the logarithmic domain, light and reflectance form a sum, so a filter can treat them separately~\cite{oppenheim1968}, and the Retinex theory builds its account of human vision on the same separation~\cite{land1971}. Tone mapping compresses the base and keeps the detail~\cite{durand2002}. Flash photography takes the large-scale light from a photograph in ambient light and the detail from a flash photograph~\cite{flash2004,eisemann2004}. Fusion methods weight the bands of a pyramid by their local contrast~\cite{burt1993} or their exposure~\cite{mertens2007}, or they use separate weights for base and detail~\cite{guidedfusion2013}. Hybrid images combine the low frequencies of one picture with the high frequencies of another~\cite{hybrid2006}, and generative models exchange low frequencies to control color and layout~\cite{stablesr,ilvr}.

The same split has joined visible and infrared images for video of dark scenes~\cite{bilateral2007}, for denoising and better appearance~\cite{zhou2020,li2023,fdinr2026}, and for feature matching~\cite{sharma2016,park2020}. For better appearance at night, Li et al.~\cite{li2023,li2025} keep the base of each RGB channel. Their information complementary fusion (ICF) method mixes visible and NIR detail at two scales, with weights that vary across the image. For feature matching, Sharma and Van Gool~\cite{sharma2016} and Park~\cite{park2020} combine the base of RGB with NIR detail from edge-preserving filters. There, the base is chosen by appearance, by intuition, or by experiment.

We ask how far a change of light moves a match between two views. This question also leads to the RGB base. The light of the NIR lamp moves with the robot, so it can disturb both the appearance of a scene and the match. Our derivation gives conditions for choosing the RGB base and predicts how much NIR brightness to keep for a known disturbance. The same argument applies when a trained fusion network supplies the detail.

\subsection{Depth under Changing Light}
Census transforms~\cite{zabih1994} and other matching costs that tolerate brightness changes have been compared for color stereo~\cite{hirschmuller2009}, and the error of window matching under camera noise is known in closed form~\cite{okutomi1993}. Direct visual odometry calibrates the exposure and the vignetting of the camera~\cite{dso2018}. At night, the light of car lamps has been modeled in the training loss of depth networks~\cite{vankadari2022}, and stereo has been trained together with an image translation that handles light effects~\cite{sharma2020night}. Two exposures per camera extend the range of stereo~\cite{dualexposure2025}. Other work restores dark stereo images~\cite{lamba2023} or matches views of different spectral bands directly~\cite{tosi2022,brucker2024,sippel2024,qin2024}. In endoscopy, the falloff of the lamp light even serves as a cue for depth~\cite{lightdepth2023}. In 3D reconstruction, learned codes absorb changes of light between photographs~\cite{nerfw}, and a light that moves with the robot can be modeled explicitly~\cite{darkgs}. These methods adapt the matcher, its training, or the reconstruction. They do not state what a fused image has to satisfy so that an existing matcher or reconstruction can use it.

We ask this question of the fused image itself, namely whether the same point becomes easier to locate in the next view when only the base changes. This also lets us study the base of a trained fusion network without touching the detail that the network selects.

\section{Fusion for Two Views}
\label{sec:method}
\subsection{How Illumination and Exposure Affect Two Views}
\label{sec:light}
An NIR image mixes the scene with the light of the lamp and the setting of the camera. To see how, let $V$ be the largest RGB value at each pixel of a view and $N$ its NIR image, both scaled to $[0,1]$. We use the logarithms $v=\log(V+\varepsilon)$ and $n=\log(N+\varepsilon)$, where $\varepsilon=0.03$ limits the noise of dark pixels. Light and exposure act as sums in this domain under three conditions. The camera response follows a power law, the brightness is well above $\varepsilon$, and no value is clipped. A surface point $x$ then has in view $i$ the NIR value
\begin{equation}
n_i(x)\simeq \gamma\bigl(\log\rho(x)+\log e_i+\log L_i(x)\bigr),
\label{eq:model}
\end{equation}
where $\rho$ is NIR reflectance, $e_i$ includes exposure time and gain, $L_i$ is the incident light, and $\gamma$ is the camera response exponent. At the same point on a diffuse surface, the reflectance term cancels between views. A change in exposure adds a constant across the image. The lamp moves with the robot, so the illumination term can vary even on a stationary surface. It often varies smoothly within a surface and changes sharply at its edges.

\begin{figure*}[t]
\centering
\LFpanel{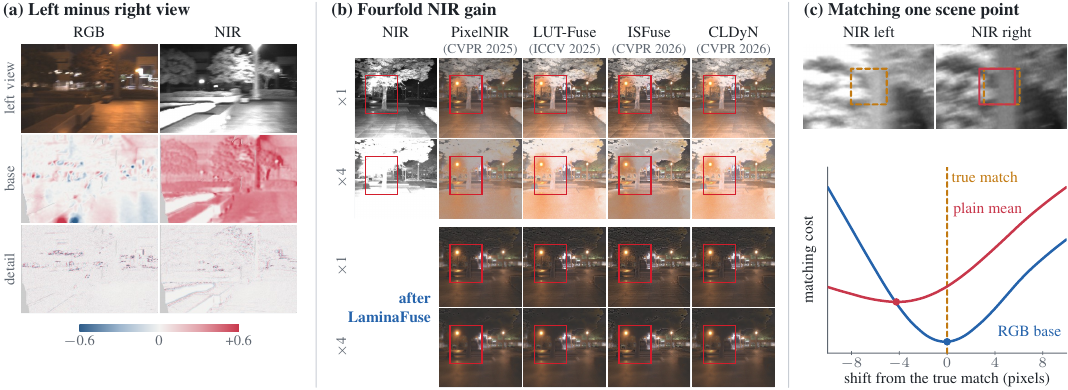}
\caption{Brightness and localization. (a)~A night scene and the difference in log brightness between corresponding points in the two views. The NIR base differs over most of the image. (b)~Red boxes mark the same area in the left view at the original and fourfold NIR gains. The network outputs follow the gain but change little after LaminaFuse. (c)~Matching cost for one point in (a) in a $33\times33$ window. Dots mark the minima. In the right image, the dashed amber window marks the true match and the solid red one the match with the plain mean.}
\label{fig:why}
\end{figure*}

This distinction suggests a simple measurement. We smooth the log image with a Gaussian filter $G$ of standard deviation 4 pixels and call $Gn$ the base and $(I-G)n$ the detail, where $I$ is the identity. Smooth reflectance can enter the base and a shadow edge can enter the detail. We now measure how much of the observed variation falls in the base, with 95\% intervals in brackets.

In the night images of PixelNIR~\cite{pixelnir}, a predictor fitted on other recordings explains 48\% [43, 53] of the variance of the NIR base within an image from pixel position and distance alone. For RGB it explains nothing ($-$1\% [$-$6, 3]). A recurring illumination pattern would produce such a contrast, although distance also carries information about scene geometry.

For depth, the relevant change occurs across views. Fig.~\ref{fig:why}(a) shows this change on another night pair. The NIR base differs over most of the image, while much of the local detail agrees. We measure the energy of both changes at corresponding points. The base accounts for 93\% [90, 95] of the summed energy on pairs with a large NIR brightness difference and for 85\% [82, 87] after the robot has moved at night. The NIR base also changes far more than the RGB base. The median ratio of the two energies is 36 and 10 in these two settings, and by day it falls to 1.0 and 1.3 (Section~\ref{sec:predict}).

These measurements suggest that we can retain NIR detail while keeping changes in NIR brightness out of the base.

\begin{figure*}[t]
\centering
\includegraphics{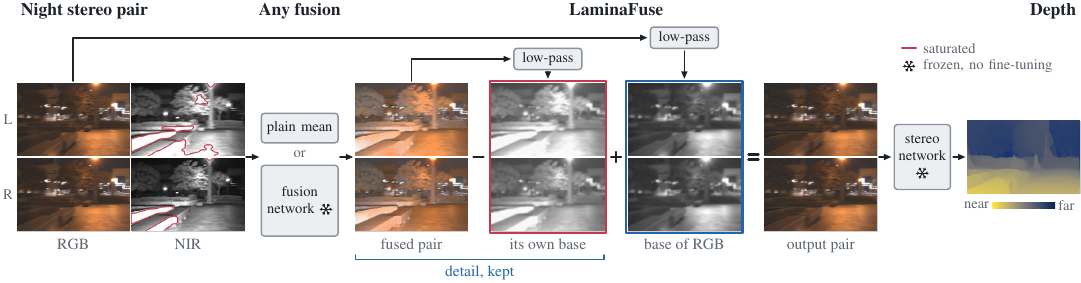}
\caption{LaminaFuse replaces the base of a fused pair with that of RGB and keeps its detail. The fused pair can be the plain mean of RGB and NIR or the output of a fusion network. The images show CLDyN~\cite{cldyn} (CVPR 2026) on the pair of Fig.~\ref{fig:why}(a), with depth from IGEV++~\cite{igev} (TPAMI 2025). Color images and bases are brightened for display.}
\label{fig:method}
\end{figure*}

\subsection{Two Requirements Fix the Base}
\label{sec:base}
We first consider the strictest version of this goal. Let $P$ be an ideal low-pass projection with $P^2=P$. In log image space we can then replace the base $Pn$ independently of the detail $(I-P)n$. For a fusion $T(v,n)$ we impose two requirements.
\begin{IEEEdescription}[\IEEEsetlabelwidth{R1}]
\item[R1] If $v$ and $n$ have the same base, $T(v,n)$ has this base.
\item[R2] If only the base of $n$ changes, that of $T(v,n)$ does not.
\end{IEEEdescription}
R1 preserves agreement. R2 deliberately gives up any information unique to the NIR base. Neither requirement dictates how to combine detail.

To see what these requirements imply, form $n'=Pv+(I-P)n$. This image has the detail of $n$ and the base of $v$. By R2, $T(v,n)$ and $T(v,n')$ have the same base. By R1, the latter has base $Pv$. Hence
\begin{equation}
P\,T(v,n)=Pv
\label{eq:forced}
\end{equation}
for every fusion that meets both requirements. Conversely, (\ref{eq:forced}) implies both R1 and R2. The asymmetry comes from R2. Reversing the roles of the two bands would select the NIR base, a choice we can test directly.

Existing networks are far from this choice. We fit the base of their output by the two input bases and a constant. With the fitted weights $c_v$ and $c_n$, the ratio $c_n/(c_v+c_n)$ measures the share of NIR. On 416 night images, its median ranges from 54\% for SAGE and GIFNet to 75\% for CS2Fusion. The fit describes each network without assuming that it mixes the two bases linearly.

\subsection{One Step, Two Uses}
\label{sec:step}
Given a log image $y$ whose detail we want to keep, we need a practical version of the ideal split. We take $v$ at the frequencies that the Gaussian passes and $y$ at those it attenuates,
\begin{equation}
T(y)=Gv+(I-G)\,y .
\label{eq:fuse}
\end{equation}
Replacing $G$ with $P$ gives exactly the requested base. A Gaussian blends the two sources near its cutoff, and the residual in the output base is $GT(y)-Gv=G(I-G)(y-v)$. Appendix~\ref{app:proofs} shows that $T(y)$ is also the unique minimizer of a quadratic objective that asks for the detail of $y$ and the base of $v$.

Fig.~\ref{fig:method} shows the two uses of (\ref{eq:fuse}). When $y$ is the log brightness of a network output, we keep the detail that the network selected and replace the base. When $y$ is the plain mean $(v+n)/2$, we obtain a fusion of its own with equal weights on the detail of both bands, which we call LaminaFuse alone.

The fused brightness is $F=\exp(T(y))-\varepsilon$, clipped to $[0,1]$. To return to color, each RGB channel $R_k$ gives the output channel $C_k=F(\kappa R_k/V+1-\kappa)$, where $\kappa$ rises smoothly from 0 to 1 as $GV$ goes from 0.02 to 0.10. At $V=0$ we set $R_k/V$ to 1. The output has the color of RGB where RGB is bright enough to carry color, and it turns gray in very dark areas, which avoids amplified color noise. We use this color rule for all methods that return a brightness image.

\subsection{What Lamp and Exposure Can Still Change}
\label{sec:leak}
For LaminaFuse alone we can follow any change $\delta$ in the recorded log NIR image, including clipping. Before the final conversion to color, the plain mean changes by $\delta/2$ and the output of (\ref{eq:fuse}) changes by exactly $(I-G)\delta/2$.

A constant change cancels everywhere. A linear ramp also cancels wherever the filter support stays inside the image. In this interior, if the second directional derivatives of $\delta$ are bounded in magnitude by $\beta$, the output change is at most $\sigma^2\beta/2$ for Gaussian scale $\sigma$ (Appendix~\ref{app:proofs}). Abrupt changes at object boundaries can survive. Clipping also erases texture inside a saturated region, which base replacement cannot recover.

To measure the sum of these effects, we multiplied 19 recorded night NIR images by two, four, and eight before clipping. This saturates 33, 62, and 87\% of their pixels. The output of LaminaFuse alone then changes by 4.5 to 4.7\% of the change of the logarithmic NIR image, and the plain mean by 50\%. In the example of Fig.~\ref{fig:why}(b), a fourfold gain changes the logarithmic output of the networks by 0.48 to 1.08 in the root mean square, and by 0.09 to 0.18 after LaminaFuse.

\section{How Much NIR Brightness Should Remain}
\label{sec:geometry}
Invariance gives us one endpoint. We now relax that requirement and ask how the error of a match changes as the NIR base returns. The key is that a change in brightness moves a match only to the extent that it looks like a change in position.

\subsection{The Error of a Match}
\label{sec:match}
Consider a window centered at a known correspondence. Let $\Delta$ be the difference in log brightness at that correspondence and $g$ the derivative of the second image along the search line. A small signed shift $t$ changes the residual to $\Delta+t g$ to first order. Minimizing the sum of squared residuals over the window gives~\cite{okutomi1993}
\begin{equation}
t=-\frac{\sum\Delta\,g}{\sum g^2},
\label{eq:error}
\end{equation}
provided $\sum g^2>0$. A disturbance that is orthogonal to $g$ leaves the match in place to first order, and one that is proportional to $g$ looks exactly like a displacement. For rectified stereo, a small disparity error of magnitude $|t|$ produces a relative depth error of approximately $|t|/d$ at disparity $d>0$ when depth is inversely proportional to disparity.

To vary only the base, we introduce an NIR share $0\le\lambda\le1$ and keep the same detail in every mixture.
\begin{equation}
z_\lambda=(1-\lambda)\,Gv+\lambda\,Gn+\tfrac{1}{2}(I-G)(v+n).
\label{eq:share}
\end{equation}
A share of zero gives the RGB base and thus LaminaFuse alone, and a share of one half gives the plain mean. At a fixed correspondence, the residual varies linearly with $\lambda$. When the detail provides most of the texture, we approximate the gradient by a common $g$ across mixtures. Under this approximation, (\ref{eq:error}) gives
\begin{equation}
t_\lambda=(1-\lambda)\,a+\lambda\,b,
\label{eq:mixture}
\end{equation}
where $a$ and $b$ are the signed shifts predicted with the RGB and NIR bases, respectively. Both include the residual from the shared detail.

\subsection{The Best Share}
\label{sec:best}
Let $A$ and $B$ be the mean squares of $a$ and $b$ over many scene points, and let $C$ be the mean of their product. The mean squared error with the share $\lambda$ is then
\begin{equation}
R(\lambda)=(1-\lambda)^2A+\lambda^2B+2\lambda(1-\lambda)\,C .
\label{eq:risk}
\end{equation}
The denominator below is the mean of $(a-b)^2$. If it is zero, all shares give the same error. Otherwise the minimum lies at
\begin{equation}
\lambda^*=\frac{A-C}{A+B-2C},
\label{eq:best}
\end{equation}
with the result clipped to $[0,1]$. This is the familiar rule for combining two correlated measurements~\cite{oruc2003}. Here the two measurements are estimates of the same position.

When the cross moment $C$ vanishes and $A>0$, the best share is $\lambda^*=1/(1+q)$, where $q=B/A$ compares the two mean squared shifts. With $q=3$, a quarter of the base should come from NIR, with $q=10$ only 9\%, and with $q=36$ only 3\%. For $B>A$, a positive cross moment reduces the preferred NIR share. It reaches zero when $C\ge A$.

Deciding whether to replace a given mixture is easier than finding the best share. For $\lambda>0$, we have $R(0)<R(\lambda)$ exactly when
\begin{equation}
\lambda B+2(1-\lambda)\,C>(2-\lambda)\,A,
\label{eq:rule}
\end{equation}
which reduces to $q>(2-\lambda)/\lambda$ when $C=0$ and $A>0$. For the plain mean, $\lambda=1/2$, the threshold is 3. If $B=4A$ and $C=0$, for example, the RGB base beats the plain mean even though the best share is 20\%. If we treat the fitted shares of Section~\ref{sec:base} as mixtures, the thresholds for the ten networks lie between about 1.7 and 2.7.

Fig.~\ref{fig:why}(c) shows the effect at one scene point of the pair in Fig.~\ref{fig:why}(a). With the RGB base, the cost is smallest next to the true match. With the plain mean, the smallest cost lies about four pixels away.

For a real image pair we measure how much each log base changes across views. In each window we average the squared differences at corresponding locations. The medians over windows give $S_v$ for RGB and $S_n$ for NIR. We call $S_n/S_v$ the base change ratio. It can approximate $q$ when the two changes project similarly onto the texture and the shared detail contributes little to the residual. Section~\ref{sec:known} tests this condition by varying the spatial scales at a fixed energy ratio.

\subsection{A Share for an Unknown Lamp}
\label{sec:unknown}
A robot rarely knows the disturbance before it fuses the images. Suppose that the error $A$ stays bounded while the error $B$ of the NIR base can be large. For a fixed share, (\ref{eq:risk}) gives
\begin{equation}
R(\lambda)\ge\bigl(\lambda\sqrt{B}-(1-\lambda)\sqrt{A}\,\bigr)^2,
\label{eq:bound}
\end{equation}
since $C\ge-\sqrt{AB}$. In this model the error of every fixed $\lambda>0$ grows without bound as $B$ grows, whereas $R(0)=A$. This is the reason to choose zero as the default when the NIR base is unreliable.

The precaution has a price. For $C=0$ and $A>0$, the excess error over the best share is $A/(1+q)$ at zero and $A(q-1)^2/(4(1+q))$ at one half. At $q=10$, they are $0.09A$ and $1.84A$. At $q=1$, averaging is best and zero costs $A/2$. Section~\ref{sec:ablation} measures this trade-off for real disturbances and stereo networks.

\subsection{A Lamp That Moves with the Robot}
\label{sec:lamp}
The same calculation also predicts a direction of error when the robot moves. Imagine that a surface shifts by $u$ pixels while the lamp pattern stays fixed in image coordinates. The surface texture favors the true motion and the lamp pattern favors zero. For small motion and approximately orthogonal texture and lamp gradients in the window, (\ref{eq:error}) gives
\begin{equation}
t=-u\,\frac{E_l}{E_s+E_l},
\label{eq:lamp}
\end{equation}
where $E_s$ and $E_l$ are the respective gradient energies of the scene and the lamp. The estimated displacement $u+t$ is too short. For translational parallax after rotation compensation, depth is proportional to the inverse displacement. In this case the relative depth bias is $E_l/E_s$ for $E_s>0$. A simultaneous stereo pair sees the same lamp on the surface, whereas a moving robot illuminates the surface from successive positions.

We check the size of this effect by adding a synthetic lamp pattern to real night texture. For displacements of 1 to 4 pixels, the model predicts 5.8\% less motion and the search finds 5.9\%. At 8 pixels the measured loss grows to 52\%, since the motion is no longer small. The next sections test the local model on images and then examine how far its predictions carry over to stereo networks and 3D reconstruction.

\section{Experiments}
\label{sec:experiments}
We first test how changes in illumination affect matching, then evaluate stereo depth and 3D reconstruction. We finally vary the base and detail separately to examine their contributions.

\subsection{Experimental Setup}
\label{sec:setup}
\subsubsection{Data and Ground Truth}
PixelNIR~\cite{pixelnir} provides pixel-aligned RGB and NIR stereo pairs of $540\times720$ pixels from a robot with an NIR lamp and a light detection and ranging (LiDAR) sensor. Our first set, Night, takes every eighth frame of four night recordings (827 pairs). To study large brightness differences, we also collect every second pair whose left and right NIR images differ by at least 0.25 stops at corresponding points. This gives the second set, Unequal, with 324 pairs from 34 events in three recordings. The brighter NIR image exceeds the other one by a factor of 1.5 at the median. The two sets share 53 pairs and contain 1,098 distinct pairs in total.

The third set comes from MS2~\cite{ms2}, which was recorded from a car with separate RGB and NIR stereo rigs. We take 96 evenly spaced pairs from each of its six night drives, all recorded on the same evening (576 pairs). The NIR image is warped into both RGB views with the released calibration and the depth that IGEV++~\cite{igev} computes from RGB, and pixels without an NIR sample take the value of $V$. By the released time stamps, the two images of a pair are about 32~ms apart at the median. Appendix~\ref{app:warp} describes registration on MS2. Overexposure is common in these data. NIR is saturated (intensity at least 0.98) in 6.5\% of the image area on Night and in 18.4\% on MS2, where 98\% of the pairs have more than 5\%.

We evaluate depth at LiDAR points from 0.5 to 80~m. In the released calibration of PixelNIR, the LiDAR points are displaced against the images by about 16 pixels to the right and 10 pixels down. We correct the corresponding rotation of 1.3$^\circ$ and fit one conversion from disparity to depth for all methods. Of the 163 frames used to fit this conversion, 103 also occur in the evaluation. Refitting on the remaining 60 frames changes the reduction for each fusion network by at most 0.1 percentage points on both PixelNIR sets (Appendix~\ref{app:lidar}).

\subsubsection{Fusion and Stereo Networks}
We test ten fusion networks from 2023 to 2026, so that the effect of the base can be seen with different ways of selecting detail. They are CDDFuse~\cite{cddfuse}, EMMA~\cite{emma}, CS2Fusion~\cite{cs2}, SAGE~\cite{sage}, DCEvo~\cite{dcevo}, PixelNIR~\cite{pixelnir}, GIFNet~\cite{gifnet}, LUT-Fuse~\cite{lut}, ISFuse~\cite{isfuse}, and CLDyN~\cite{cldyn}. PixelNIR was developed for NIR on this robot, and its published training list includes three of the four night recordings. Appendix~\ref{sec:denoise} adds two networks that denoise RGB with NIR as a guide.

Five stereo networks compute the depth, namely RAFT-Stereo~\cite{raft}, IGEV++~\cite{igev}, Foundation\-Stereo~\cite{foundationstereo}, Fast-Foundation\-Stereo~\cite{fastfoundationstereo}, and Lite Any Stereo~\cite{las1}. They range from an iterative network of 2021 to recent models trained to work in unseen scenes, so our conclusions do not rest on a single design. For MS2 we report depth errors for four of these networks, excluding RAFT-Stereo. We also evaluate RAFT-Stereo features on MS2 in Section~\ref{sec:features}. All fusion and stereo networks run with their released weights and without fine-tuning. Every fusion network receives the recorded RGB and NIR images and returns a brightness image, to which we add color as in Section~\ref{sec:step}. RGB alone passes through the same color step, and NIR alone enters the stereo networks as a gray image.

\subsubsection{Measures}
Our main measure is mean absolute relative error (AbsRel), the mean of $|\hat z-z|/z$ for predicted depth $\hat z$ and reference depth $z$. We first average over valid points in each pair for each stereo network. We weight networks equally, giving each recording equal weight on Night and each pair equal weight on Unequal and MS2. A regional mean requires at least 50 valid points in that region for the pair and network. We also report AbsRel on saturated regions, root mean square error (RMSE), and the fraction $\delta_1$ of points with $\max(\hat z/z,z/\hat z)<1.25$.

We report both mean AbsRel and the \emph{paired reduction}. For each pair and stereo network we divide the new error by the reference error. If $r$ is this ratio, the paired reduction is $100[1-\exp(\operatorname{mean}(\log r))]$ in percent, with the same weights as above. A positive reduction means a lower error. It can differ from the change of the two means, which depends more on pairs with large errors. For the intervals we resample blocks of 32 consecutive frames~\cite{kunsch1989} on Night, brightness events on Unequal, and pairs on MS2. Appendix~\ref{app:warp} also groups MS2 by drive.

\subsection{Testing the Derivation}
\label{sec:predict}
If the strength of a brightness change were enough to select the base, a fixed energy ratio would always favor the same mixture. We begin with a test that separates this idea from (\ref{eq:best}).

\subsubsection{The Best Share for a Known Disturbance}
\label{sec:known}
\begin{figure}[t]
\centering
\includegraphics{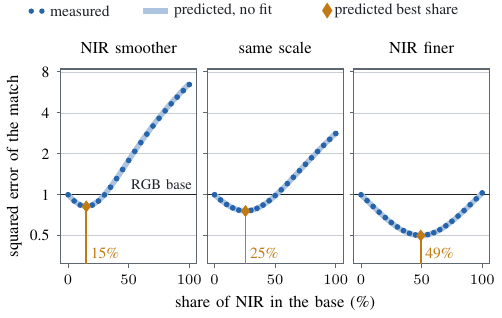}
\caption{The best share of NIR for a known disturbance. We vary the smoothness of both patterns while keeping the image-wide energy ratio of NIR to RGB at three. Dots show the squared error measured by a search over 4{,}272 windows at 21 shares. Curves show the prediction of (\ref{eq:risk}), which has no fitted parameter. Both are divided by the error with the RGB base alone (share zero). The best share is where the error is lowest.}
\label{fig:shift}
\end{figure}

We simulate a shift of 5 pixels in the log output of LaminaFuse alone for 48 night images of PixelNIR. In one view we add independent random patterns to the two bases. We smooth Gaussian noise at scales of $(2,8)$, $(4,4)$, or $(8,2)$ pixels for RGB and NIR, respectively. We normalize each pattern over the full image so that the NIR pattern has three times the energy of the RGB pattern. For each of 21 shares, we search 4,272 textured $33\times33$ windows within 8 pixels of the true shift, in steps of $1/32$ pixel with quadratic refinement.

If only the energy mattered, a quarter share would be best in all three cases. Fig.~\ref{fig:shift} shows that it is not. The best share is 15\% when the NIR pattern is smoother than the RGB pattern, 25\% when both have the same scale, and 50\% when it is finer. Equation~(\ref{eq:best}) predicts 15.0, 25.5, and 49.3\%. The reason lies in the matching window. A fine pattern changes its sign many times inside the window, and its effect on the match largely averages out. A smooth pattern makes one side of the window brighter than the other, and much more of it looks like a displacement.

The prediction holds for weak disturbances, with a root mean square of 0.001 for RGB in this test. The squared error with the RGB base relative to that with the plain mean then agrees with (\ref{eq:risk}) within 1\% for energy ratios of 1, 3, and 10. When the patterns are fifty times as strong, the first-order analysis no longer holds. The RGB base then loses more than predicted at small energy ratios and wins more than predicted at a large one.

\subsubsection{Disturbing One Band of Real Pairs}
\label{sec:disturb}
\begin{table}[t]
\centering
\caption{Squared matching error in px$^2$ when one band of the right image is disturbed on purpose. All images have the same detail and differ only in the base. Blue means that the RGB base gives a lower error than the plain mean, and orange that it gives a higher one.}
\label{tab:disturb}
\celltable\setlength{\cw}{29pt}
\begin{tabular}{@{}l@{\hskip 5pt}cc@{\gb}cc@{}}
\toprule
& \multicolumn{2}{c@{\gb}}{PixelNIR} & \multicolumn{2}{c@{}}{MS2}\\
\cmidrule(r{9pt}){2-3}\cmidrule{4-5}
Disturbance & \iv{plain mean} & \iv{RGB base} & \iv{plain mean} & \iv{RGB base}\\
\midrule
None & 8.4 & \cel{r2}{9.7} & 15.9 & \cel{r2}{18.1}\\
\addlinespace[2.5pt]
Ramp added to NIR & 15.4 & \cel{b3}{9.7} & 18.1 & \cel{n0}{18.1}\\
Pattern added to NIR, period 128 px & 18.7 & \cel{b3}{9.6} & 19.8 & \cel{b1}{18.2}\\
Pattern added to NIR, period 8 px & 8.6 & \cel{r2}{9.8} & 14.8 & \cel{r2}{17.0}\\
Twofold gain of NIR, clipped & 37.2 & \cel{b4}{10.2} & 31.0 & \cel{b3}{18.7}\\
\addlinespace[2.5pt]
Ramp added to RGB & 15.4 & \cel{r2}{19.2} & 18.1 & \cel{r3}{23.3}\\
\bottomrule
\end{tabular}
\keyc{error of the RGB base lower by}{higher by}
\end{table}
Real pairs add noise, occlusions, and texture that differs between the bands. We therefore disturb one band in the right image of 64 night pairs of PixelNIR outside the selected events and of 60 pairs of MS2. The disturbance is a ramp or cosine of either sign with a root mean square of 0.1 in log brightness, or a twofold gain with clipping in NIR. For up to 96 LiDAR points of each pair, we sample a $17\times17$ grid in a $33\times33$ window. We search within 8 pixels of the true position in half-pixel steps and refine the minimum by a quadratic fit. Table~\ref{tab:disturb} lists how far the match misses the true position with the plain mean and with the RGB base.

On PixelNIR, the disturbances act as the derivation says. A ramp in NIR nearly doubles the squared error with the plain mean, from 8.4 to 15.4 squared pixels. The error with the RGB base stays at 9.7, because the filter removes the ramp in the interior. A pattern with a long period and a twofold gain have an even larger effect on the plain mean and hardly any on the RGB base. If the period falls to 8 pixels, the pattern lies in the detail, and the RGB base no longer helps. If the ramp is added to RGB, the roles are exchanged and the plain mean is better. The advantage thus depends on which band is disturbed and at which scale.

The table also shows the price of the RGB base. Without an added disturbance, the plain mean has the smaller error in both data sets. On MS2 the ramp in NIR just makes up for this difference, and the stronger disturbances exceed it. The best share itself cannot be read from undisturbed real pairs, where a few large errors dominate the mean square (Appendix~\ref{app:points}). We therefore turn to a more robust measure.

\subsubsection{Real Pairs with Different Light}
\label{sec:pairs}
\begin{table}[t]
\centering
\caption{Change in the share of correct matches when the RGB base replaces the plain mean, in percentage points, with window matching. Stereo groups compare the left and the right view, and moved groups compare two positions of the robot. Unequal and similar refer to the NIR brightness of the two views. The ratio $S_n/S_v$ is the median over the pairs.}
\label{tab:groups}
\footnotesize\setlength{\tabcolsep}{3pt}
\begin{tabular}{@{}lcccc@{}}
\toprule
Group & Pairs & $S_n/S_v$ & Predicted & Measured\\
\midrule
Night, stereo, unequal & 324 & 36 & +5.8 & +8.6 \iv{[6.5, 10.8]}\\
Night, moved robot & 173 & 10 & +2.1 & +3.8 \iv{[2.4, 5.3]}\\
Day, moved robot & 190 & 1.3 & $-$0.1 & +0.2 \iv{[$-$0.1, 0.5]}\\
Day, stereo & 195 & 1.0 & $-$1.4 & $-$0.8 \iv{[$-$1.6, 0.0]}\\
Night, stereo, similar & 194 & 0.9 & $-$1.7 & $-$1.7 \iv{[$-$2.3, $-$1.1]}\\
Night, stereo, MS2 & 192 & 0.3 & $-$1.5 & $-$1.4 \iv{[$-$1.7, $-$1.0]}\\
\bottomrule
\end{tabular}
\end{table}
\begin{figure}[t]
\centering
\includegraphics{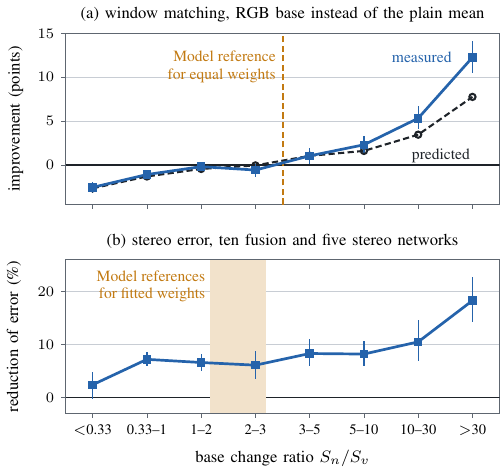}
\captionsetup{skip=11pt}
\caption{Improvement for pairs in the order of the base change ratio $S_n/S_v$. (a)~Change in correct matches from the plain mean to the RGB base over 1{,}268 pairs. (b)~Reduction of the stereo error by LaminaFuse over 1{,}098 night pairs. The line and band show the thresholds on $q$ above which (\ref{eq:rule}) favors the RGB base, for equal weights and for the ten fitted shares. They serve as references on the $S_n/S_v$ axis. Bars show 95\% intervals.}
\label{fig:prediction}
\end{figure}
For a fixed method, the more direct quantity is the number of points that are matched correctly. We call a match correct when it falls within one pixel of the reference and count how the share of correct matches changes when the RGB base replaces the plain mean. We use the same search grid on 1,268 pairs in six groups. These include stereo views and views two time stamps apart on the moving robot, by night and by day. To predict this improvement, we convert the energies of the residual and the gradient into a probability with one fitted scale factor (Appendix~\ref{app:proofs}).

Table~\ref{tab:groups} compares prediction and measurement. The median base change ratio is 36 on pairs with a large brightness difference and 10 between two robot positions at night. There the RGB base raises the share of correct matches by 8.6 and 3.8 percentage points. In the other groups, the median ratio is at most 1.3, and the share changes by $-$1.7 to +0.2 points. Fig.~\ref{fig:prediction}(a) orders all pairs by the ratio and shows that the improvement grows with it.

For the plain mean and $C=0$, (\ref{eq:rule}) gives a threshold of 3 on the squared shift ratio $q$. We test whether the measured ratio $S_n/S_v$ gives a similar boundary for correct matches. We use the RGB base above a threshold and the plain mean otherwise. Across all six groups, the mean fraction of correct matches per pair peaks at 3.0 [0.8, 4.0] on a grid of 121 logarithmically spaced thresholds from 0.1 to 100. The interval is wide, and (\ref{eq:rule}) compares squared shifts instead of correct matches. The effect remains when one brightness offset per image pair is removed (Appendix~\ref{app:points}).

The moving robot also lets us check the sign of (\ref{eq:lamp}). For general camera motion we project the residual onto the image derivative with respect to relative depth. At night the NIR base shifts the estimated depth 2.5\% [1.0, 3.8] farther away than the RGB base. The shift is similar for motions of 0.4, 0.8, and 1.7~m. By day it falls to $-$0.3\% [$-$1.4, 0.7].

\begingroup
\widowpenalty=10000
\subsubsection{Predicting the Improvement for Single Pairs}
\label{sec:gain}
\begin{figure}[t]
\centering
\includegraphics{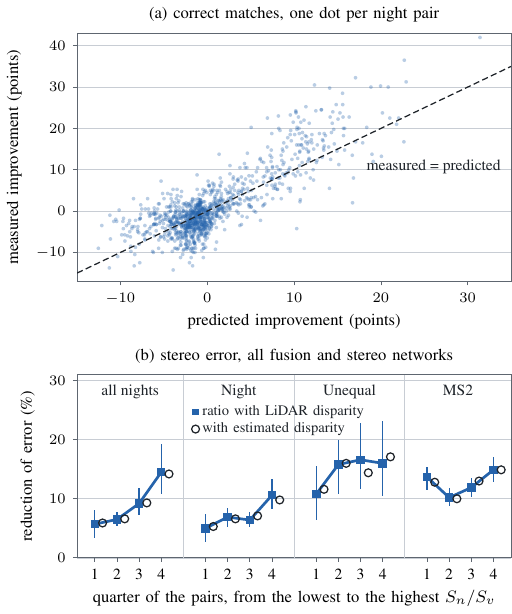}
\captionsetup{skip=10pt}
\caption{Prediction for single pairs. (a)~Predicted and measured change in correct matches when the RGB base replaces the base of the plain mean. The scale factor is fitted on the other recordings. (b)~Reduction of the stereo error by LaminaFuse for the four quarters of the base change ratio within each recording. All nights joins Night and Unequal. For the circles, the ratio uses disparities that Lite Any Stereo estimates from RGB. Bars show 95\% intervals.}
\label{fig:gain}
\end{figure}
\setlength{\baselineskip}{12.45pt}
We next predict the change in correct matches for each of the 1,098 distinct night pairs of PixelNIR. For each recording we fit the scale factor on RGB and NIR images of the other recordings only. The prediction explains 69\% [59, 74] of the variance between all pairs (Fig.~\ref{fig:gain}(a)) and gives the right sign for 82\% of them, but it underestimates the largest improvements. It still explains 65\% [50, 73] when Lite Any Stereo estimates the disparities of the same points from RGB. On MS2, it explains none of the variance.

Stereo networks follow the same trend on PixelNIR. Fig.~\ref{fig:prediction}(b) repeats the comparison with stereo networks in place of window matching and with the ten fusion networks in place of the plain mean. On average over the fusion networks, LaminaFuse lowers the error by 14.1\% [11.5, 17.0] for pairs with a ratio above three and by 6.0\% [5.0, 7.1] for the others. With the fixed detail of (\ref{eq:share}), the RGB base lowers the error of the plain mean by 6.3\% [4.6, 8.0] above this ratio and hardly changes it below (0.6\% [$-$0.4, 1.6]).

To separate this trend from differences in scene content, we sort the pairs of each recording by the ratio and join the corresponding quarters of all recordings (Fig.~\ref{fig:gain}(b)). Over all night pairs, the reduction rises from 5.7\% [3.3, 8.1] in the lowest quarter to 14.5\% [10.8, 19.2] in the highest. With disparities from Lite Any Stereo, it rises from 5.9 to 14.2\%.

One result does not fit this picture. On MS2, nearly all ratios lie below one, and window matching favors the plain mean (Table~\ref{tab:groups}). Yet LaminaFuse lowers the stereo error of the fusion networks there by 10.2 to 14.9\% in the four quarters, in no clear order. We return to this point in Section~\ref{sec:features}, where we look at the features that the stereo networks match.\par
\endgroup

\begin{table*}[t]
\centering
\caption{Mean AbsRel in \% before and after LaminaFuse. Small numbers show the paired reduction in \% on the same regions, computed from individual error ratios as in Fig.~\ref{fig:paired}. Larger reductions are better. We underline the better input and bold the lowest error in each column.}
\label{tab:main}
\celltable\setlength{\cw}{23pt}\setlength{\cx}{39pt}
\begin{tabular}{@{}l@{\hskip 5pt}cc@{\ga}cc@{\ga}cc@{\gb}cc@{\ga}cc@{\ga}cc@{}}
\toprule
& \multicolumn{6}{c@{\gb}}{Whole image} & \multicolumn{6}{c@{}}{Inside saturated NIR}\\
\cmidrule(r{9pt}){2-7}\cmidrule{8-13}
& \multicolumn{2}{c@{\ga}}{Night} & \multicolumn{2}{c@{\ga}}{Unequal} & \multicolumn{2}{c@{\gb}}{MS2} & \multicolumn{2}{c@{\ga}}{Night} & \multicolumn{2}{c@{\ga}}{Unequal} & \multicolumn{2}{c@{}}{MS2}\\
Input & before & after & before & after & before & after & before & after & before & after & before & after\\
\midrule
RGB & \multicolumn{2}{c@{\ga}}{13.84} & \multicolumn{2}{c@{\ga}}{\underline{25.00}} & \multicolumn{2}{c@{\gb}}{\underline{16.90}} & \multicolumn{2}{c@{\ga}}{\underline{12.50}} & \multicolumn{2}{c@{\ga}}{\underline{18.42}} & \multicolumn{2}{c@{}}{\underline{\textbf{10.63}}}\\
NIR & \multicolumn{2}{c@{\ga}}{\underline{11.47}} & \multicolumn{2}{c@{\ga}}{33.50} & \multicolumn{2}{c@{\gb}}{18.75} & \multicolumn{2}{c@{\ga}}{17.46} & \multicolumn{2}{c@{\ga}}{46.47} & \multicolumn{2}{c@{}}{15.37}\\
\addlinespace[2.5pt]
\meth{CDDFuse}{CVPR 2023} & 11.78 & \chg{b1}{9.83}{9.2\%} & 28.32 & \chg{b2}{23.22}{14.1\%} & 19.35 & \chg{b2}{16.74}{10.2\%} & 15.96 & \chg{b2}{9.86}{13.0\%} & 28.43 & \chg{b2}{17.57}{20.9\%} & 13.50 & \chg{b1}{11.55}{7.2\%}\\
\meth{EMMA}{CVPR 2024} & 11.36 & \chg{b1}{9.78}{7.5\%} & 27.25 & \chg{b2}{23.07}{11.5\%} & 18.46 & \chg{b1}{\textbf{16.53}}{8.3\%} & 15.63 & \chg{b2}{9.55}{12.7\%} & 26.18 & \chg{b2}{17.13}{17.3\%} & 14.15 & \chg{b2}{11.35}{10.8\%}\\
\meth{CS2Fusion}{Inf. Fusion 2024} & 12.27 & \chg{b1}{10.24}{8.4\%} & 30.57 & \chg{b2}{23.85}{16.0\%} & 25.06 & \chg{b2}{18.62}{20.3\%} & 17.80 & \chg{b2}{10.82}{14.1\%} & 31.24 & \chg{b2}{17.63}{24.3\%} & 22.47 & \chg{b3}{13.46}{27.8\%}\\
\meth{SAGE}{CVPR 2025} & 12.44 & \chg{b1}{11.17}{4.3\%} & 31.01 & \chg{b2}{24.47}{15.1\%} & 21.92 & \chg{b1}{21.31}{3.1\%} & 17.44 & \chg{b2}{10.21}{15.1\%} & 31.68 & \chg{b2}{18.16}{24.3\%} & 20.11 & \chg{b2}{15.92}{12.7\%}\\
\meth{DCEvo}{CVPR 2025} & 11.83 & \chg{b1}{9.72}{9.6\%} & 28.56 & \chg{b2}{22.80}{15.8\%} & 20.03 & \chg{b2}{16.87}{12.3\%} & 15.83 & \chg{b2}{\textbf{9.50}}{13.5\%} & 27.75 & \chg{b2}{16.87}{21.7\%} & 13.95 & \chg{b1}{11.92}{8.3\%}\\
\meth{PixelNIR}{CVPR 2025} & 11.17 & \chg{b1}{9.66}{6.7\%} & 26.76 & \chg{b2}{21.77}{14.2\%} & 23.18 & \chg{b2}{17.88}{17.1\%} & 15.51 & \chg{b2}{9.60}{14.5\%} & 26.39 & \chg{b2}{16.48}{19.1\%} & 22.92 & \chg{b3}{13.53}{26.1\%}\\
\meth{GIFNet}{CVPR 2025} & 10.75 & \chg{b1}{10.00}{5.3\%} & 25.56 & \chg{b1}{22.83}{9.0\%} & 17.72 & \chg{n0}{17.19}{2.3\%} & 12.52 & \chg{b1}{9.99}{9.3\%} & 22.48 & \chg{b2}{17.29}{12.2\%} & 11.96 & \chg{n0}{11.78}{$-$1.3\%}\\
\meth{LUT-Fuse}{ICCV 2025} & 12.47 & \chg{b1}{10.18}{9.5\%} & 31.06 & \chg{b2}{23.52}{17.2\%} & 26.88 & \chg{b2}{18.69}{24.5\%} & 17.33 & \chg{b2}{10.15}{15.0\%} & 31.78 & \chg{b2}{17.42}{24.7\%} & 24.20 & \chg{b3}{13.94}{31.5\%}\\
\meth{ISFuse}{CVPR 2026} & 12.44 & \chg{b1}{10.65}{9.1\%} & 31.05 & \chg{b2}{24.61}{17.1\%} & 19.85 & \chg{b2}{17.34}{10.4\%} & 14.37 & \chg{b2}{10.87}{11.2\%} & 29.63 & \chg{b2}{18.70}{21.8\%} & 14.97 & \chg{b2}{11.79}{15.3\%}\\
\meth{CLDyN}{CVPR 2026} & 12.04 & \chg{b2}{9.78}{11.2\%} & 29.07 & \chg{b2}{22.79}{17.7\%} & 21.38 & \chg{b2}{16.94}{15.7\%} & 14.77 & \chg{b2}{9.51}{13.6\%} & 27.48 & \chg{b2}{16.78}{23.2\%} & 16.82 & \chg{b2}{12.04}{17.2\%}\\
\addlinespace[2.5pt]
LaminaFuse alone & \multicolumn{2}{c@{\ga}}{\textbf{9.62}} & \multicolumn{2}{c@{\ga}}{\textbf{21.29}} & \multicolumn{2}{c@{\gb}}{16.83} & \multicolumn{2}{c@{\ga}}{9.62} & \multicolumn{2}{c@{\ga}}{\textbf{15.36}} & \multicolumn{2}{c@{}}{10.90}\\
\bottomrule
\end{tabular}
\keyb{error lower after LaminaFuse by}{higher by}
\end{table*}
\begin{figure*}[t]
\centering
\includegraphics{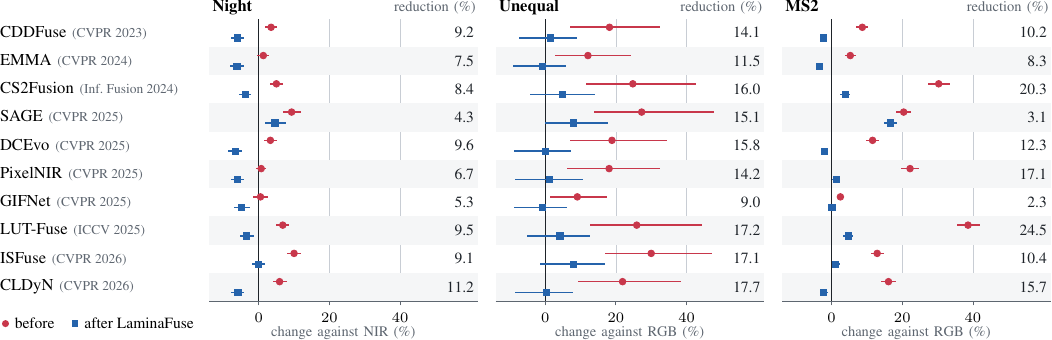}
\caption{Paired change of AbsRel against the better input of each set, before and after LaminaFuse. Values above zero mean a higher error than the better input. The right column repeats the paired reduction from Table~\ref{tab:main} for the whole image. Positive values in that column mean improvement. Bars show 95\% intervals.}
\label{fig:paired}
\end{figure*}
\begin{table*}[t]
\centering
\caption{Reduction of the mean AbsRel by LaminaFuse in \% for each combination of fusion network, stereo network, and set. Negative values mean a higher error.}
\label{tab:cells}
\celltable\setlength{\cw}{36.5pt}
\begin{tabular}{@{}l@{\hskip 5pt}l@{\hskip 4pt}cccccccccc@{}}
\toprule
& & CDDFuse & EMMA & CS2Fusion & SAGE & DCEvo & PixelNIR & GIFNet & LUT-Fuse & ISFuse & CLDyN\\[-1.5pt]
Set & Stereo network & \iv{CVPR 2023} & \iv{CVPR 2024} & \iv{Inf. Fus. 2024} & \iv{CVPR 2025} & \iv{CVPR 2025} & \iv{CVPR 2025} & \iv{CVPR 2025} & \iv{ICCV 2025} & \iv{CVPR 2026} & \iv{CVPR 2026}\\
\midrule
Night & \meth{RAFT-Stereo}{3DV 2021} & \cel{b2}{12.3} & \cel{b1}{8.2} & \cel{b2}{12.2} & \cel{b2}{12.2} & \cel{b2}{15.4} & \cel{b1}{8.7} & \cel{b1}{5.6} & \cel{b2}{13.8} & \cel{b2}{15.3} & \cel{b2}{20.5}\\
 & \meth{IGEV++}{TPAMI 2025} & \cel{b3}{36.1} & \cel{b3}{29.4} & \cel{b3}{37.0} & \cel{b3}{25.0} & \cel{b3}{36.9} & \cel{b3}{28.8} & \cel{b2}{11.5} & \cel{b3}{38.0} & \cel{b3}{28.0} & \cel{b3}{34.5}\\
 & \meth{FoundationStereo}{CVPR 2025} & \cel{b1}{7.5} & \cel{b1}{7.4} & \cel{b1}{5.9} & \cel{n0}{$-$2.1} & \cel{b1}{7.8} & \cel{b1}{5.9} & \cel{b1}{5.6} & \cel{b1}{7.6} & \cel{b1}{5.7} & \cel{b1}{7.8}\\
 & \meth{Fast-FoundationStereo}{CVPR 2026} & \cel{b1}{5.4} & \cel{b1}{6.9} & \cel{b1}{5.0} & \cel{n0}{2.4} & \cel{b1}{6.1} & \cel{b1}{8.7} & \cel{b1}{5.8} & \cel{b1}{6.4} & \cel{b1}{8.1} & \cel{b1}{9.9}\\
 & \meth{Lite Any Stereo}{CVPR 2026} & \cel{b1}{5.0} & \cel{b1}{7.3} & \cel{b1}{4.2} & \cel{b1}{3.6} & \cel{b1}{5.3} & \cel{b1}{3.5} & \cel{b1}{4.5} & \cel{b1}{6.8} & \cel{b1}{5.8} & \cel{b1}{7.3}\\
\addlinespace[2.5pt]
Unequal & \meth{RAFT-Stereo}{3DV 2021} & \cel{b2}{20.8} & \cel{b2}{14.5} & \cel{b2}{24.9} & \cel{b3}{28.7} & \cel{b3}{25.3} & \cel{b2}{16.9} & \cel{b2}{12.0} & \cel{b3}{27.0} & \cel{b3}{29.5} & \cel{b3}{32.0}\\
 & \meth{IGEV++}{TPAMI 2025} & \cel{b3}{33.5} & \cel{b3}{30.9} & \cel{b3}{38.3} & \cel{b3}{38.6} & \cel{b3}{34.0} & \cel{b3}{32.3} & \cel{b2}{17.0} & \cel{b3}{38.8} & \cel{b3}{30.1} & \cel{b3}{32.0}\\
 & \meth{FoundationStereo}{CVPR 2025} & \cel{b1}{8.5} & \cel{b1}{4.6} & \cel{b1}{4.8} & \cel{r1}{$-$3.5} & \cel{b2}{10.3} & \cel{b2}{12.6} & \cel{b1}{6.5} & \cel{b2}{11.7} & \cel{b1}{7.6} & \cel{b1}{8.2}\\
 & \meth{Fast-FoundationStereo}{CVPR 2026} & \cel{b1}{5.9} & \cel{b1}{8.5} & \cel{b2}{17.0} & \cel{b2}{11.0} & \cel{b2}{10.4} & \cel{b2}{11.5} & \cel{b1}{8.3} & \cel{b2}{17.1} & \cel{b2}{16.3} & \cel{b2}{12.8}\\
 & \meth{Lite Any Stereo}{CVPR 2026} & \cel{b1}{3.6} & \cel{b1}{3.8} & \cel{b1}{3.2} & \cel{b1}{5.7} & \cel{n0}{2.7} & \cel{b1}{4.1} & \cel{b1}{4.5} & \cel{b1}{7.2} & \cel{b1}{4.0} & \cel{b1}{4.8}\\
\addlinespace[2.5pt]
MS2 & \meth{IGEV++}{TPAMI 2025} & \cel{b1}{7.2} & \cel{b1}{9.8} & \cel{b2}{21.7} & \cel{b2}{17.2} & \cel{n0}{2.7} & \cel{b3}{30.7} & \cel{b1}{3.4} & \cel{b2}{20.9} & \cel{n0}{2.3} & \cel{b2}{12.4}\\
 & \meth{FoundationStereo}{CVPR 2025} & \cel{b3}{30.8} & \cel{b2}{13.7} & \cel{b2}{22.8} & \cel{r4}{$-$58.7} & \cel{b3}{34.4} & \cel{b2}{16.6} & \cel{b1}{3.0} & \cel{b3}{44.3} & \cel{b1}{7.8} & \cel{b3}{38.7}\\
 & \meth{Fast-FoundationStereo}{CVPR 2026} & \cel{b1}{5.6} & \cel{b2}{12.0} & \cel{b3}{43.2} & \cel{b3}{30.3} & \cel{b2}{14.6} & \cel{b3}{28.7} & \cel{n0}{2.4} & \cel{b3}{34.9} & \cel{b3}{34.0} & \cel{b2}{17.7}\\
 & \meth{Lite Any Stereo}{CVPR 2026} & \cel{b1}{5.2} & \cel{b1}{5.9} & \cel{b1}{7.5} & \cel{n0}{2.9} & \cel{b1}{7.0} & \cel{b1}{7.0} & \cel{b1}{3.2} & \cel{b1}{7.9} & \cel{n0}{0.2} & \cel{b1}{7.0}\\
\bottomrule
\end{tabular}
\keyd{error lower after LaminaFuse by}{higher by}
\end{table*}
\pagebreak[4]
\subsection{Stereo Depth}
\label{sec:stereo}
\subsubsection{Fusion against Its Better Input}
\label{sec:inputs}
Table~\ref{tab:main} lists the mean error for all inputs to the stereo networks. RGB and NIR have opposite strengths. On Night, RGB is too dark in most places and NIR is the better input. On Unequal and MS2, where the NIR views differ in brightness or large areas are saturated, RGB is the better one. A robot does not know in advance which case comes next. A useful fusion should therefore reach the better input in every set.

\begin{figure}[t]
\centering
\includegraphics{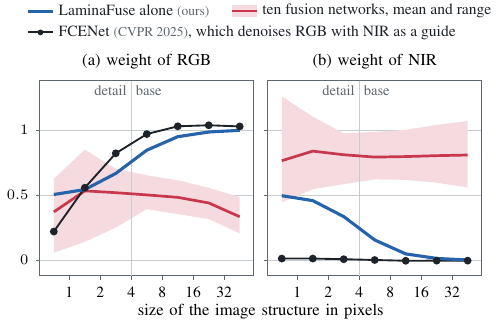}
\caption{Least-squares coefficients for RGB and NIR from fine to coarse scales. Each curve uses the median over 416 night images. For the ten fusion networks we show the mean and range of these medians. The coefficients need not sum to one.}
\label{fig:frequency}
\end{figure}
\begin{figure*}[!t]
\centering
\LFpanel[.90]{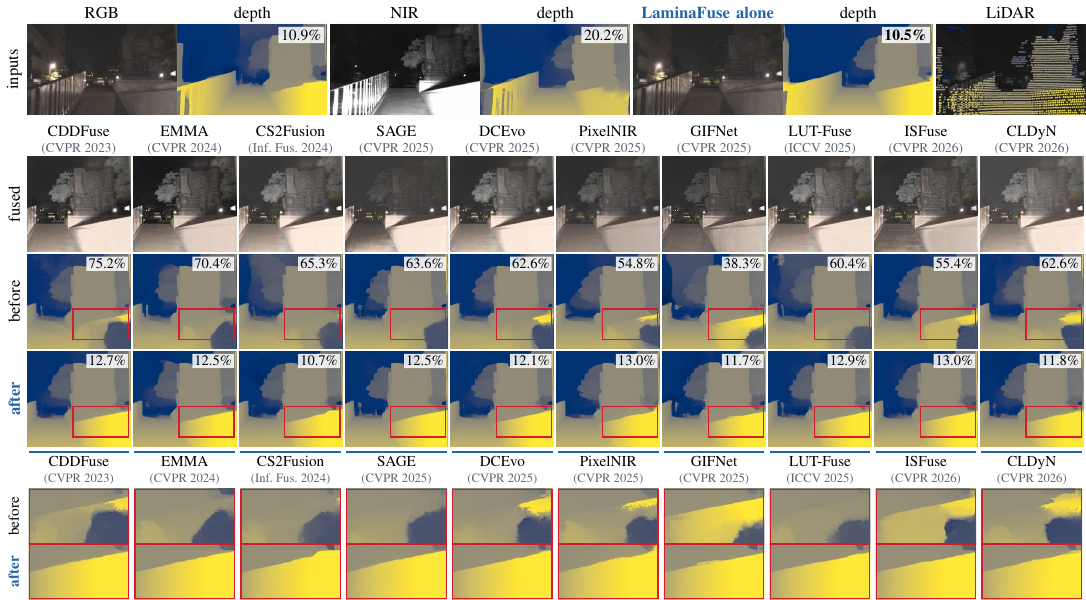}

\vspace{5pt}
\LFpanel[.90]{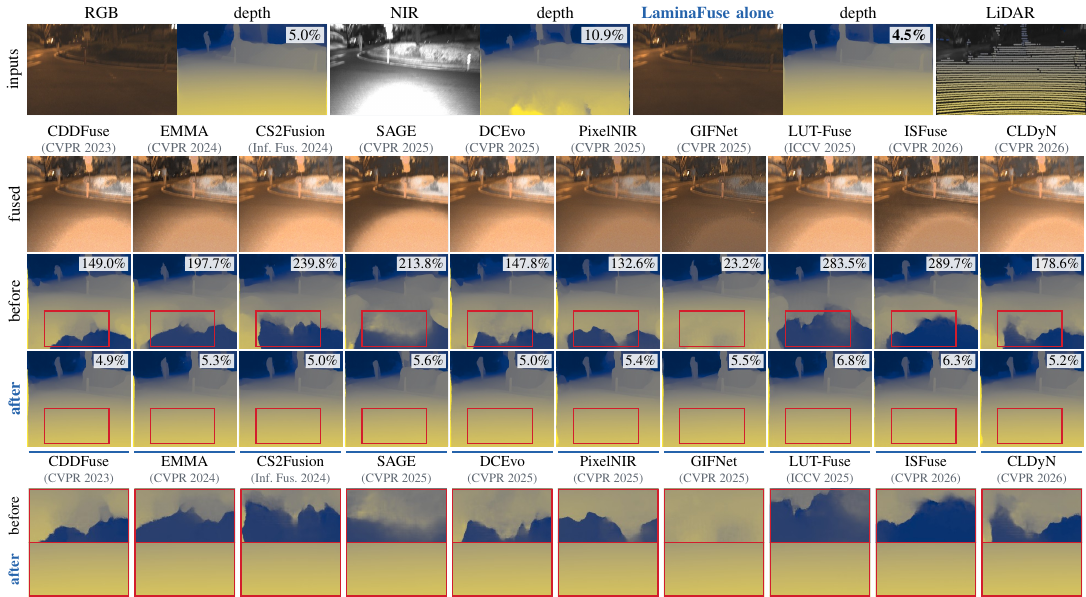}
\caption{Two night pairs. Each panel shows the inputs, LaminaFuse alone, their depths and the LiDAR reference, then the fused left views and depth before and after LaminaFuse. The bottom rows enlarge the boxed area on the wall (first pair) or road (second pair). Depth comes from IGEV++~\cite{igev} (TPAMI 2025) in the colors of Fig.~\ref{fig:teaser}. The lowest whole-pair AbsRel is bold.}
\label{fig:compare}
\end{figure*}
Fig.~\ref{fig:paired} makes this comparison pair by pair. In none of the 30 combinations of fusion network and set is the fused pair reliably better than the better input. Its error is higher by 0.5 to 10.0\% on Night, by 9.1 to 30.0\% on Unequal, and by 2.5 to 38.6\% on MS2, and the interval excludes zero in 27 of the 30 cases. EMMA, PixelNIR, and GIFNet have a slightly lower mean error than NIR on Night, mostly because of the tenth of the pairs on which NIR fails most severely (Appendix~\ref{app:nets}).

Fusion can even lose to both inputs on the same pair. We count each image pair once per fusion and stereo network in each set. The fused pair is worse than both of its inputs in 22\% of these cases on Night, 26\% on Unequal, and 41\% on MS2, and in 28\% of all 80{,}590 cases.

The networks lose most in the saturated areas. Inside them, their AbsRel is 12.5 to 17.8\% on Night and 22.5 to 31.8\% on Unequal, while RGB has 12.5 and 18.4\%. The networks pass the overexposure on, although RGB holds the texture. LaminaFuse alone reaches 9.6 and 15.4\% there.

LaminaFuse alone meets this demand. Its mean AbsRel is lower than that of the better input in all three sets, although the better input changes between them. The alternatives all fail somewhere. RGB alone costs 20.7\% on Night compared with NIR, and NIR alone costs 34.0\% on Unequal and 10.9\% on MS2 compared with RGB. In its least favorable set, each of the ten fusion networks has an error that is 4.8 to 59.0\% higher than that of the better input.

This also puts the result on MS2 into perspective. There, LaminaFuse alone lowers the error of RGB by only 1.4\% [0.8, 2.1], and a robot that stayed on these roads could use RGB. The same choice would give up 24.4\% [18.7, 29.8] on Night. NIR, the better input on Night, would give up 30.8\% [26.0, 35.5] on Unequal. The value of LaminaFuse lies in this worst case. One fixed rule covers the dark scene and the overexposed one, without a detector that has to switch between the inputs in time. On Unequal it also improves on RGB, by 6.5\% [0.0, 14.1]. Appendix~\ref{app:warp} examines the small difference on MS2 by drive.

\subsubsection{What the Networks Take from Each Band}
\label{sec:bands}
Which parts of each input survive fusion? We split the log output into seven spatial frequency bands, from the finest detail to structures above 32 pixels. In each band we fit the output by least squares to the corresponding RGB and NIR bands. Fig.~\ref{fig:frequency} shows the fitted weights over 416 night images.

The ten fusion networks follow NIR at every scale. Its mean weight is 0.76 at the finest scale and 0.81 at the coarsest, where most of the lamp light lies. The mean RGB weight stays between 0.33 and 0.53. Some training losses favor the brighter input at each pixel~\cite{cddfuse,dcevo}. On these images that input is NIR at 73\% of the pixels.

The black curve in Fig.~\ref{fig:frequency} shows a different use of NIR. FCENet~\cite{fcenet} uses NIR to denoise RGB, yet its fitted NIR weight stays near zero at every scale (Appendix~\ref{sec:denoise}). LaminaFuse alone takes half of the finest detail from NIR, but its NIR weight falls to zero at coarse scales.

\subsubsection{LaminaFuse after a Fusion Network}
\label{sec:fix}
Fig.~\ref{fig:paired} also shows what happens when LaminaFuse replaces the base of each network. The paired error falls in all 30 cases, by 4.3 to 11.2\% on Night, by 9.0 to 17.7\% on Unequal, and by 2.3 to 24.5\% on MS2.

Table~\ref{tab:cells} resolves the result by stereo network. The mean error falls in 137 of the 140 combinations of fusion network, stereo network, and set. Before LaminaFuse, 20 of these combinations have a lower mean error than both inputs, and 88 have it afterwards. The share of single cases in which the fused pair is worse than both inputs falls to 13\% on Night, 15\% on Unequal, and 24\% on MS2. The diffusion model Mask-DiFuser~\cite{maskdifuser}, which we tested on a fixed subset because of its runtime, improves as well. Its paired error falls by 10.8, 11.8, and 12.3\% on the three sets (Appendix~\ref{app:nets}). The improvement also carries over to local 3D maps that join the stereo depth of neighboring pairs (Appendix~\ref{app:maps}).

All three exceptions belong to SAGE with FoundationStereo. On Night and Unequal, their mean error rises by 2.1 and 3.5\%. On MS2, it rises from 18.16 to 28.81\%, and the number of pairs with an error above 50\% grows from 16 to 116 of 576. On these pairs the error is high at every distance and both inside and outside the saturated areas, so FoundationStereo loses the whole image and not only the part lit by the lamp. Neither ingredient fails by itself. SAGE with its own base gives 16 such pairs, and the RGB base with equal detail weights gives 14. The failure comes from combining the detail of SAGE with the dark base, and it is specific to FoundationStereo, since the other three stereo networks average 21.1\% error on the same images. For the other nine fusion networks, LaminaFuse has the opposite effect on FoundationStereo and reduces the number of such pairs from 594 to 171 in total.

Fig.~\ref{fig:compare} shows two pairs with all ten networks. In both, the lamp overexposes a near surface, the low wall beside the path in the first pair and the road in the second. The networks copy this light, and their depth fails on the same surface, with errors between 23.2 and 289.7\%. The detail of each network on the base of RGB brings the error down to between 4.9 and 13.0\%. LaminaFuse alone reaches 10.5 and 4.5\%, below both inputs. Appendix~\ref{app:more} shows more pairs from both data sets.

\subsubsection{When the Two Views Differ in Brightness}
\label{sec:events}
\begin{table}[t]
\centering
\caption{Reduction of AbsRel in \% where the two NIR views agree or differ in brightness, with 95\% intervals. The RGB base is compared with the plain mean, and the last column is the mean reduction by LaminaFuse over the ten fusion networks. The lower rows compare 33 runs of frames on Night with the frames next to them.}
\label{tab:mismatch}
\celltable\setlength{\cx}{55pt}
\begin{tabular}{@{}l@{\hskip 4pt}c@{\hskip 5pt}cc@{}}
\toprule
Brightness of the two NIR views & Pairs & RGB base & Networks\\
\midrule
Less than 0.25 stops apart (Night) & 743 & \cel[\cx]{n0}{0.7 \iv{[$-$0.2, 1.5]}} & \cel[\cx]{b1}{7.0 \iv{[5.8, 8.3]}}\\
0.25 stops apart or more (Unequal) & 324 & \cel[\cx]{b1}{6.9 \iv{[4.8, 9.6]}} & \cel[\cx]{b2}{14.8 \iv{[10.7, 20.7]}}\\
\addlinespace[2.5pt]
Within a run of differing frames & 83 & \cel[\cx]{b2}{11.2 \iv{[6.3, 16.5]}} & \cel[\cx]{b2}{19.8 \iv{[13.2, 27.7]}}\\
Next to such a run & 66 & \cel[\cx]{n0}{$-$0.4 \iv{[$-$2.4, 1.5]}} & \cel[\cx]{b1}{5.6 \iv{[3.1, 8.4]}}\\
Within minus next to it (points) &  & 11.5 \iv{[5.9, 17.8]} & 14.2 \iv{[7.4, 21.8]}\\
\bottomrule
\end{tabular}
\keyb{error lower after LaminaFuse by}{higher by}
\end{table}
\begin{figure}[t]
\centering
\includegraphics{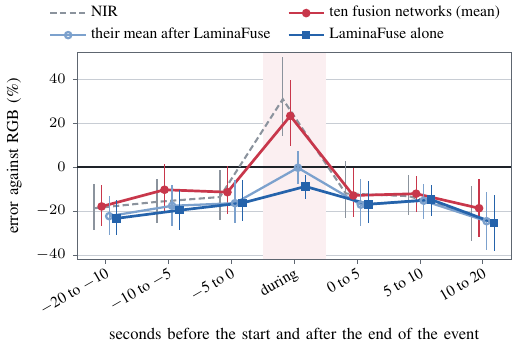}
\caption{Stereo error relative to RGB around the 34 brightness events in Unequal. Bars show 95\% intervals over events.}
\label{fig:events}
\end{figure}
If the base carries the harm, it should matter more when the two views differ more in brightness. We compare the NIR brightness at corresponding LiDAR points from 1 to 40~m, using means over $7\times7$ pixels between 0.05 and 0.95 in both views. For the means $N_R$ and $N_L$ in the right and left views, the brightness difference in stops is $|\mathrm{median}\,\log_2(N_R/N_L)|$.

On Night, the RGB base lowers the error of the plain mean by 9.7\% on the 84 pairs with a difference of at least 0.25 stops and by only 0.7\% on the other 743. All three recordings with large differences favor the RGB base in the first group. Table~\ref{tab:mismatch} adds the more densely sampled events of Unequal, where the reduction is 6.9\% [4.8, 9.6]. After the fusion networks, LaminaFuse lowers the error by 7.0\% on the pairs with a small difference and by 14.8\% on Unequal.

The same scene shows this change within seconds. We group consecutive frames of Night whose difference, now measured without LiDAR at equal image coordinates, is at least 0.25 stops. This gives 33 runs with 83 frames, and we compare each run with the frames just before and after it. During a run the RGB base has an 11.2\% [6.3, 16.5] lower error than the plain mean, and next to it the two are level. After the fusion networks, LaminaFuse lowers the error by 19.8\% during a run and by 5.6\% next to it.

Fig.~\ref{fig:events} follows the error through the events of Unequal. In the seconds before and after an event, NIR and the fusion networks are better than RGB. During the event the order reverses. The error of NIR is then 30.9\% [14.3, 49.9] higher than that of RGB, and the error of the networks is 23.3\% [9.6, 39.8] higher. After LaminaFuse the networks stay level with RGB ($-$0.3\% [$-$7.8, 7.1]), and LaminaFuse alone is 8.8\% [3.4, 14.3] better than RGB. The better input can thus change within seconds on the same road.

\subsubsection{Controlled Overexposure}
\label{sec:exposure}
\begin{figure*}[t]
\centering
\LFpanel{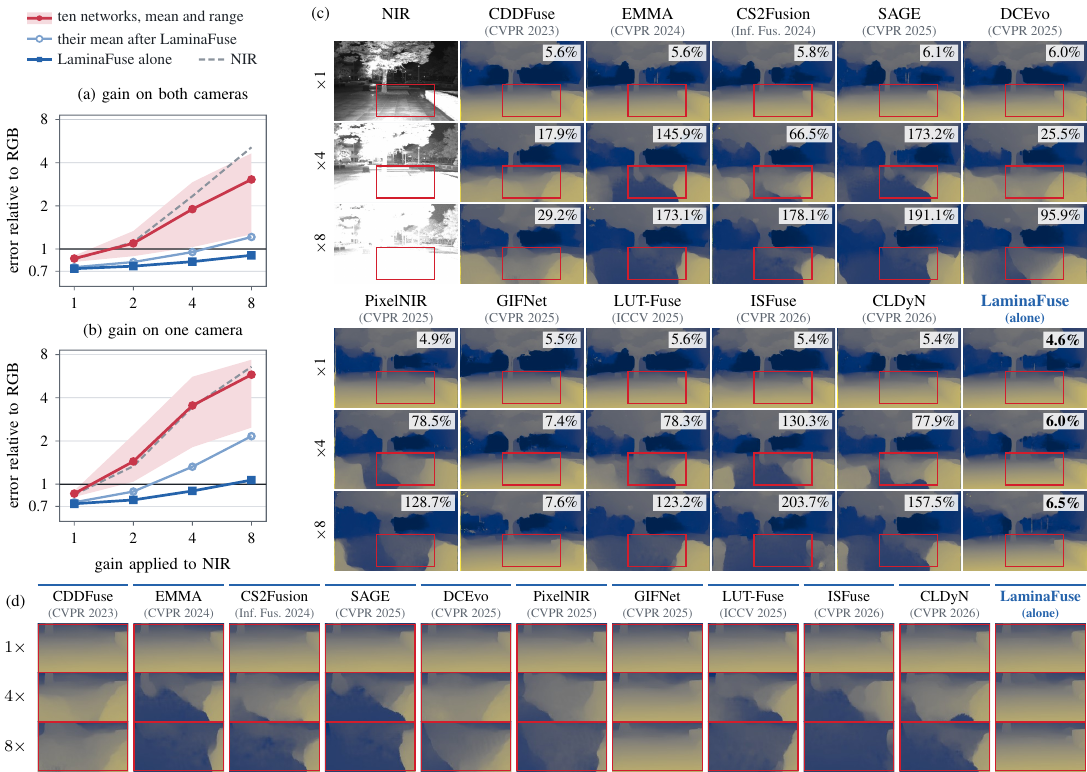}
\caption{Controlled NIR overexposure. (a, b)~Error relative to RGB over 152 night pairs and four stereo networks, with gain applied to both cameras or to one. (c)~One pair with gain applied to both cameras. IGEV++~\cite{igev} (TPAMI 2025) estimates depth from each uncorrected fusion output and from LaminaFuse alone. Percentages are whole-pair AbsRel, with the lowest error at each gain in bold. RGB gives 7.2\%. (d)~Depth in the boxed pavement region at $1\times$, $4\times$ and $8\times$ gain for all eleven outputs. Colors follow Fig.~\ref{fig:teaser}.}
\label{fig:exposure}
\end{figure*}
\begin{table*}[t]
\centering
\caption{AbsRel divided by that of RGB when a gain is applied to the recorded NIR images of both cameras or of one camera, before and after LaminaFuse, for 152 night pairs and four stereo networks. A value above 1 means that RGB alone would be better. The lowest value is bold.}
\label{tab:exposure}
\celltable\setlength{\cw}{26pt}
\begin{tabular}{@{}l@{\hskip 5pt}cc@{\gb}cc@{\ga}cc@{\ga}cc@{\gb}cc@{\ga}cc@{\ga}cc@{}}
\toprule
& \multicolumn{2}{c@{\gb}}{Recorded} & \multicolumn{6}{c@{\gb}}{Gain on both cameras} & \multicolumn{6}{c@{}}{Gain on one camera}\\
\cmidrule(r{9pt}){2-3}\cmidrule(r{9pt}){4-9}\cmidrule{10-15}
& \multicolumn{2}{c@{\gb}}{$\times$1} & \multicolumn{2}{c@{\ga}}{$\times$2} & \multicolumn{2}{c@{\ga}}{$\times$4} & \multicolumn{2}{c@{\gb}}{$\times$8} & \multicolumn{2}{c@{\ga}}{$\times$2} & \multicolumn{2}{c@{\ga}}{$\times$4} & \multicolumn{2}{c@{}}{$\times$8}\\
Input & before & after & before & after & before & after & before & after & before & after & before & after & before & after\\
\midrule
NIR & \multicolumn{2}{c@{\gb}}{0.85} & \multicolumn{2}{c@{\ga}}{1.12} & \multicolumn{2}{c@{\ga}}{2.34} & \multicolumn{2}{c@{\gb}}{5.12} & \multicolumn{2}{c@{\ga}}{1.33} & \multicolumn{2}{c@{\ga}}{3.45} & \multicolumn{2}{c@{}}{6.58}\\
\addlinespace[2.5pt]
\meth{CDDFuse}{CVPR 2023} & 0.84 & \cel{b2}{\textbf{0.72}} & 1.04 & \cel{b2}{0.80} & 1.64 & \cel{b3}{0.92} & 2.42 & \cel{b4}{1.12} & 1.35 & \cel{b3}{0.87} & 3.05 & \cel{b4}{1.30} & 5.18 & \cel{b4}{2.16}\\
\meth{EMMA}{CVPR 2024} & 0.83 & \cel{b2}{\textbf{0.72}} & 1.06 & \cel{b3}{0.78} & 1.93 & \cel{b4}{0.89} & 2.97 & \cel{b4}{1.08} & 1.32 & \cel{b3}{0.83} & 3.57 & \cel{b4}{1.24} & 5.87 & \cel{b4}{2.10}\\
\meth{CS2Fusion}{Inf. Fusion 2024} & 0.86 & \cel{b2}{0.76} & 1.14 & \cel{b3}{0.84} & 2.23 & \cel{b4}{1.03} & 3.90 & \cel{b4}{1.45} & 1.40 & \cel{b3}{0.90} & 4.06 & \cel{b4}{1.36} & 6.92 & \cel{b4}{2.55}\\
\meth{SAGE}{CVPR 2025} & 0.88 & \cel{b1}{0.80} & 1.34 & \cel{b3}{0.87} & 2.93 & \cel{b4}{1.08} & 4.65 & \cel{b4}{1.80} & 2.21 & \cel{b4}{1.03} & 5.61 & \cel{b4}{1.75} & 7.37 & \cel{b4}{2.82}\\
\meth{DCEvo}{CVPR 2025} & 0.86 & \cel{b2}{0.73} & 1.04 & \cel{b2}{0.78} & 1.69 & \cel{b3}{0.90} & 2.64 & \cel{b4}{1.09} & 1.33 & \cel{b3}{0.84} & 3.31 & \cel{b4}{1.20} & 5.87 & \cel{b4}{1.98}\\
\meth{PixelNIR}{CVPR 2025} & 0.85 & \cel{b2}{0.74} & 1.12 & \cel{b3}{0.80} & 2.14 & \cel{b4}{0.94} & 3.97 & \cel{b4}{1.17} & 1.26 & \cel{b3}{0.87} & 3.34 & \cel{b4}{1.22} & 6.40 & \cel{b4}{2.03}\\
\meth{GIFNet}{CVPR 2025} & 0.81 & \cel{b1}{0.74} & 0.89 & \cel{b2}{0.77} & 1.03 & \cel{b2}{\textbf{0.82}} & 1.27 & \cel{b3}{\textbf{0.89}} & 1.04 & \cel{b2}{0.83} & 1.81 & \cel{b3}{1.08} & 2.48 & \cel{b3}{1.38}\\
\meth{LUT-Fuse}{ICCV 2025} & 0.88 & \cel{b2}{0.76} & 1.13 & \cel{b3}{0.83} & 2.01 & \cel{b4}{0.99} & 3.67 & \cel{b4}{1.30} & 1.49 & \cel{b3}{0.91} & 4.19 & \cel{b4}{1.32} & 7.25 & \cel{b4}{2.36}\\
\meth{ISFuse}{CVPR 2026} & 0.90 & \cel{b2}{0.77} & 1.18 & \cel{b3}{0.86} & 1.98 & \cel{b3}{1.04} & 3.14 & \cel{b4}{1.34} & 1.84 & \cel{b3}{0.97} & 3.92 & \cel{b4}{1.72} & 6.20 & \cel{b4}{2.72}\\
\meth{CLDyN}{CVPR 2026} & 0.87 & \cel{b2}{0.73} & 1.08 & \cel{b3}{0.80} & 1.98 & \cel{b4}{0.93} & 3.59 & \cel{b4}{1.11} & 1.45 & \cel{b3}{0.86} & 3.73 & \cel{b4}{1.19} & 6.61 & \cel{b4}{1.91}\\
Geometric mean & 0.86 & \cel{b2}{0.75} & 1.10 & \cel{b3}{0.81} & 1.90 & \cel{b3}{0.95} & 3.06 & \cel{b4}{1.21} & 1.44 & \cel{b3}{0.89} & 3.53 & \cel{b4}{1.32} & 5.80 & \cel{b4}{2.16}\\
\addlinespace[2.5pt]
LaminaFuse alone & \multicolumn{2}{c@{\gb}}{0.73} & \multicolumn{2}{c@{\ga}}{\textbf{0.76}} & \multicolumn{2}{c@{\ga}}{\textbf{0.82}} & \multicolumn{2}{c@{\gb}}{0.91} & \multicolumn{2}{c@{\ga}}{\textbf{0.78}} & \multicolumn{2}{c@{\ga}}{\textbf{0.90}} & \multicolumn{2}{c@{}}{1.07}\\
\bottomrule
\end{tabular}
\keyb{error lower after LaminaFuse by}{higher by}
\end{table*}
During the events, the two NIR cameras also differ slightly in timing (Appendix~\ref{app:points}). To isolate the effect of brightness, we multiply the recorded NIR values of one or both cameras by a gain of 2, 4, or 8 and clip at the maximum. This changes brightness and saturation and leaves the motion of the cameras untouched. Fig.~\ref{fig:exposure}(a) and (b) show the error relative to RGB over 152 night pairs and four stereo networks, and Table~\ref{tab:exposure} lists each fusion network.

With a gain of four on both cameras, the fusion networks have on average 1.9 times the error of RGB, and with the same gain on one camera 3.5 times. LaminaFuse alone stays below RGB in both cases, at 0.82 and 0.90 of its error. A gain of eight on one camera clips most of its NIR pixels. LaminaFuse alone then has 1.07 times the error of RGB, and the networks have 5.8 times. In Fig.~\ref{fig:exposure}(c, d), increasing the gain from $1\times$ to $8\times$ shifts much of the pavement toward the far end of the depth scale for SAGE and ISFuse. The same region changes little for GIFNet and LaminaFuse alone. This agrees with Section~\ref{sec:leak}, where less than 5\% of the change of NIR reaches the output. Averaging the two bases does not avoid the damage. With a gain of two, four, and eight on one camera, its error is 13, 40, and 55\% higher than that of the RGB base with the same detail (Appendix~\ref{app:nets}).

LaminaFuse also helps the fusion networks under these conditions. It lowers their error in all 60 combinations of network and gain, by 26.0 to 62.7\% on average for the six gain settings. With a gain of two or four on both cameras and a gain of two on one, the networks are then on average better than RGB. With a gain of eight on both cameras, and with a gain of four or eight on one, their error remains 1.21, 1.32, and 2.16 times that of RGB, since a new base leaves the damage to the detail in place.

\subsubsection{Where LaminaFuse Helps}
\label{sec:where}
\begin{table*}[t]
\centering
\caption{Paired reduction of AbsRel in \% by distance and by region. Points is the share of the LiDAR points. Networks is the reduction by LaminaFuse after a fusion network, pooled over the ten networks on the log scale with its 95\% interval. RGB and NIR give the reduction by LaminaFuse alone against this input. On Night and Unequal, less than 0.3\% of the points lie beyond 40~m, too few to compare.}
\label{tab:where}
\celltable\setlength{\cw}{24pt}\setlength{\cx}{60pt}
\begin{tabular}{@{}l@{\hskip 4pt}c@{\hskip 3pt}ccc@{\gb}c@{\hskip 3pt}ccc@{\gb}c@{\hskip 3pt}ccc@{}}
\toprule
& \multicolumn{4}{c@{\gb}}{Night} & \multicolumn{4}{c@{\gb}}{Unequal} & \multicolumn{4}{c@{}}{MS2}\\
\cmidrule(r{9pt}){2-5}\cmidrule(r{9pt}){6-9}\cmidrule{10-13}
& Points & Networks & RGB & NIR & Points & Networks & RGB & NIR & Points & Networks & RGB & NIR\\
\midrule
All points & 100 & \cel[\cx]{b1}{8.1 \iv{[6.9, 9.2]}} & \cel{b2}{24.4} & \cel{b1}{6.5} & 100 & \cel[\cx]{b2}{14.8 \iv{[10.7, 20.7]}} & \cel{b1}{6.5} & \cel{b3}{30.8} & 100 & \cel[\cx]{b2}{12.7 \iv{[11.8, 13.6]}} & \cel{n0}{1.4} & \cel{b1}{7.2}\\
\addlinespace[2.5pt]
0 to 10 m & 71 & \cel[\cx]{b2}{10.9 \iv{[9.2, 12.5]}} & \cel{b3}{26.7} & \cel{b2}{10.5} & 77 & \cel[\cx]{b2}{17.7 \iv{[12.7, 24.7]}} & \cel{b1}{6.3} & \cel{b3}{36.1} & 15 & \cel[\cx]{b2}{18.1 \iv{[16.6, 19.6]}} & \cel{n0}{$-$2.0} & \cel{b3}{35.7}\\
10 to 20 m & 23 & \cel[\cx]{b1}{3.9 \iv{[3.0, 4.9]}} & \cel{b2}{20.3} & \cel{n0}{0.8} & 19 & \cel[\cx]{b1}{8.2 \iv{[5.2, 11.8]}} & \cel{n0}{2.7} & \cel{b2}{16.2} & 44 & \cel[\cx]{b2}{13.0 \iv{[11.9, 14.0]}} & \cel{n0}{$-$0.5} & \cel{b1}{9.9}\\
20 to 40 m & 6 & \cel[\cx]{n0}{0.3 \iv{[$-$0.8, 1.5]}} & \cel{b2}{12.4} & \cel{r1}{$-$4.6} & 4 & \cel[\cx]{b1}{5.8 \iv{[1.5, 10.4]}} & \cel{n0}{$-$1.1} & \cel{b2}{11.7} & 32 & \cel[\cx]{b1}{9.8 \iv{[8.9, 10.8]}} & \cel{b1}{3.7} & \cel{r1}{$-$3.1}\\
40 to 80 m &  &  &  &  &  &  &  &  & 9 & \cel[\cx]{b1}{9.8 \iv{[8.7, 10.8]}} & \cel{b1}{6.0} & \cel{r2}{$-$18.6}\\
\addlinespace[2.5pt]
In saturated NIR & 10 & \cel[\cx]{b2}{13.2 \iv{[10.7, 15.6]}} & \cel{b2}{15.1} & \cel{b2}{14.3} & 21 & \cel[\cx]{b2}{21.0 \iv{[15.8, 28.1]}} & \cel{b2}{10.0} & \cel{b3}{41.1} & 25 & \cel[\cx]{b2}{16.2 \iv{[14.9, 17.4]}} & \cel{n0}{$-$1.1} & \cel{b2}{17.7}\\
Up to 8 px from it & 8 & \cel[\cx]{b1}{8.6 \iv{[7.7, 9.6]}} & \cel{b2}{17.3} & \cel{b1}{7.0} & 12 & \cel[\cx]{b2}{15.6 \iv{[11.9, 20.7]}} & \cel{b1}{9.3} & \cel{b3}{26.2} & 12 & \cel[\cx]{b2}{10.9 \iv{[10.0, 11.9]}} & \cel{n0}{2.6} & \cel{r1}{$-$3.0}\\
Elsewhere & 82 & \cel[\cx]{b1}{6.7 \iv{[5.6, 7.9]}} & \cel{b2}{24.5} & \cel{b1}{4.4} & 68 & \cel[\cx]{b2}{12.8 \iv{[9.0, 18.0]}} & \cel{b1}{4.6} & \cel{b3}{25.6} & 63 & \cel[\cx]{b2}{11.0 \iv{[10.1, 11.8]}} & \cel{n0}{1.9} & \cel{n0}{2.4}\\
\bottomrule
\end{tabular}
\key{error lower with LaminaFuse by}{higher by}
\end{table*}
Table~\ref{tab:where} splits the comparison by region and by distance. LaminaFuse helps the fusion networks most inside saturated NIR, where their error falls by 13.2\% on Night, 21.0\% on Unequal, and 16.2\% on MS2. It also helps away from saturated areas, by 6.7 to 12.8\%. This agrees with (\ref{eq:model}), since lamp and exposure change the base of the whole image and clipping is only their most visible effect.

The reduction becomes smaller with the distance. For points up to 10~m, it is 10.9 to 18.1\% in the three sets. Beyond 20~m, there is no measurable change (0.3\% [$-$0.8, 1.5]) on Night, while on MS2 the error still falls by about 10\% out to 80~m. LaminaFuse alone shows the same pattern against NIR. Its advantage is largest at close range and in saturated areas, and beyond 20~m, NIR alone is the better input on Night and MS2. Against RGB on MS2, LaminaFuse alone stays within 2\% up to 20~m and is 3.7 to 6.0\% better beyond.

\subsubsection{Matching Features of the Stereo Networks}
\label{sec:features}
\begin{figure}[t]
\centering
\includegraphics{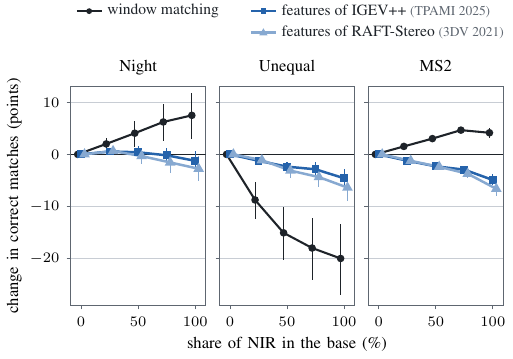}
\caption{Change in correct matches when NIR enters the base, compared with the RGB base. Values above zero mean that NIR helps. All three kinds of matching use the same points, search range, and tolerance. Bars show 95\% intervals over 64 to 69 pairs.}
\label{fig:features}
\end{figure}
LaminaFuse helps stereo networks even where window matching prefers the plain mean (Section~\ref{sec:gain}). To find the reason, we first look at the points that improve. On night pairs with similar NIR brightness, measured for four of the fusion networks, 82 to 84\% of the points are within two pixels of the true disparity both before and after LaminaFuse, and they contribute almost nothing. The improvement comes from large errors at the remaining points.

We then look at the features with which a stereo network matches the two views. We change only the share of NIR in the base and search the best match of the same LiDAR points within 24 pixels of the truth, once by window matching and once with the features of IGEV++ and RAFT-Stereo. A match counts as correct here if it lies within two pixels. Fig.~\ref{fig:features} shows how the share of correct matches changes compared with the RGB base, for 64 to 69 pairs per set.

On MS2, the two kinds of matching prefer different bases. With the plain mean, window matching finds 3.0 [2.5, 3.5] percentage points more correct matches than with the RGB base, while the features of IGEV++ and RAFT-Stereo find 2.3 [1.8, 2.9] and 2.4 [1.9, 3.0] points fewer. On Night, NIR in the base helps window matching and makes no difference to the features up to one half. On Unequal, all three prefer the RGB base.

This difference helps explain why LaminaFuse still helps when the views are close in brightness. For all ten fusion networks, it improves feature matching with both stereo networks on all three sets, by 1.5 to 7.3 points, while window matching at the same points improves only on Unequal (Appendix~\ref{app:nets}). The base matters for the brightness of corresponding points and also for the features by which a stereo network identifies them. This fits the pair of Fig.~\ref{fig:teaser}, where the brightness difference alone does not stop stereo on NIR.

\subsection{3D Reconstruction}
\label{sec:recon3d}
The two cameras of a stereo pair see nearly the same instant. As the robot travels, however, its lamp sweeps across the scene, and Section~\ref{sec:lamp} predicts that even a small shift of this pattern biases a match. We now test whether the choice of base still matters when a reconstruction joins many positions of the robot.

\subsubsection{Two Positions of the Robot}
\label{sec:positions}
\begin{table}[t]
\centering
\caption{Depth from two positions of the robot without a network. Share of points whose depth is within 10\% of the reference, in \%, before and after LaminaFuse. Higher is better. The small number is the change in percentage points, and the highest share is bold.}
\label{tab:positions}
\celltable\setlength{\cw}{24pt}\setlength{\cx}{44pt}
\begin{tabular}{@{}l@{\hskip 5pt}cc@{\gb}cc@{}}
\toprule
& \multicolumn{2}{c@{\gb}}{Night} & \multicolumn{2}{c@{}}{Unequal}\\
\cmidrule(r{9pt}){2-3}\cmidrule{4-5}
Image & before & after & before & after\\
\midrule
RGB & \multicolumn{2}{c@{\gb}}{\underline{50.2}} & \multicolumn{2}{c@{}}{\underline{39.1}}\\
NIR & \multicolumn{2}{c@{\gb}}{49.0} & \multicolumn{2}{c@{}}{31.0}\\
\addlinespace[2.5pt]
\meth{CDDFuse}{CVPR 2023} & 49.1 & \chg{b2}{56.6}{+7.5} & 36.6 & \chg{b2}{43.1}{+6.6}\\
\meth{EMMA}{CVPR 2024} & 49.7 & \chg{b2}{\textbf{57.4}}{+7.7} & 38.0 & \chg{b2}{\textbf{43.8}}{+5.8}\\
\meth{CS2Fusion}{Inf. Fusion 2024} & 48.6 & \chg{b2}{56.7}{+8.0} & 34.4 & \chg{b2}{42.3}{+7.9}\\
\meth{SAGE}{CVPR 2025} & 41.2 & \chg{b3}{53.8}{+12.5} & 32.7 & \chg{b2}{40.6}{+7.9}\\
\meth{DCEvo}{CVPR 2025} & 49.2 & \chg{b2}{56.9}{+7.7} & 37.0 & \chg{b2}{43.2}{+6.2}\\
\meth{PixelNIR}{CVPR 2025} & 48.1 & \chg{b2}{55.4}{+7.3} & 35.4 & \chg{b2}{41.1}{+5.8}\\
\meth{GIFNet}{CVPR 2025} & 50.8 & \chg{b1}{54.3}{+3.5} & 39.4 & \chg{b1}{42.8}{+3.4}\\
\meth{LUT-Fuse}{ICCV 2025} & 47.6 & \chg{b2}{55.0}{+7.4} & 33.2 & \chg{b2}{40.4}{+7.2}\\
\meth{ISFuse}{CVPR 2026} & 50.2 & \chg{b2}{55.3}{+5.1} & 37.9 & \chg{b2}{43.1}{+5.2}\\
\meth{CLDyN}{CVPR 2026} & 48.7 & \chg{b2}{56.0}{+7.4} & 36.3 & \chg{b2}{42.5}{+6.2}\\
\addlinespace[2.5pt]
LaminaFuse alone & \multicolumn{2}{c@{\gb}}{55.7} & \multicolumn{2}{c@{}}{42.2}\\
\bottomrule
\end{tabular}
\pointkey{2}{5}{10}
\end{table}
We first test the cost that a reconstruction uses to compare two views. For each LiDAR point seen from two positions 1 to 8~s apart, we test 57 candidate depths between half and twice the reference depth and keep the one with the lowest cost. The cost combines the absolute brightness difference with structural similarity~\cite{ssim} as in Gaussian splatting~\cite{gs3d}, with one brightness factor per image.

Table~\ref{tab:positions} gives the share of points whose depth is within 10\% of the reference, for 518 pairs from Night and 183 pairs from Unequal. Before LaminaFuse, only GIFNet finds more points than RGB, by 0.6 and 0.4 percentage points. After LaminaFuse, all ten find more points than RGB on both sets. Relative to each network's own output before LaminaFuse, the gains range from 3.5 to 12.5 percentage points on Night and from 3.4 to 7.9 on Unequal. LaminaFuse alone finds 55.7 and 42.2\% of the points and is better than both inputs.

\subsubsection{Night Scenes}
\label{sec:recon}
A better match for single points does not guarantee a better scene, so we turn to the full reconstruction.

\begin{table}[t]
\centering
\caption{Depth error (AbsRel in \%) of the 3D reconstructions before and after LaminaFuse, mean over 13 night scenes. The reduction of this mean is given in \% with its 95\% interval, and the last column counts the scenes with a lower error after LaminaFuse. LaminaFuse turns the plain mean into LaminaFuse alone. The lowest error is bold.}
\label{tab:recon}
\celltable\setlength{\cw}{26pt}\setlength{\cx}{43pt}
\begin{tabular}{@{}l@{\hskip 5pt}cc@{\hskip 6pt}c@{\hskip 6pt}c@{}}
\toprule
Input images & before & after & reduction & scenes\\
\midrule
RGB & \multicolumn{2}{c}{\underline{17.87}} & \\
NIR & \multicolumn{2}{c}{29.98} & \\
\addlinespace[2.5pt]
\meth{CDDFuse}{CVPR 2023} & 23.71 & \cel{b3}{16.29} & 31.3 \iv{[22.0, 39.1]} & 12\\
\meth{EMMA}{CVPR 2024} & 23.59 & \cel{b3}{\textbf{15.84}} & 32.8 \iv{[24.5, 39.8]} & 13\\
\meth{CS2Fusion}{Inf. Fusion 2024} & 25.80 & \cel{b3}{16.91} & 34.5 \iv{[25.6, 41.4]} & 13\\
\meth{SAGE}{CVPR 2025} & 34.03 & \cel{b3}{18.22} & 46.5 \iv{[41.1, 51.3]} & 13\\
\meth{DCEvo}{CVPR 2025} & 24.44 & \cel{b3}{16.52} & 32.4 \iv{[23.4, 40.2]} & 13\\
\meth{PixelNIR}{CVPR 2025} & 25.88 & \cel{b3}{17.79} & 31.3 \iv{[21.6, 38.6]} & 13\\
\meth{GIFNet}{CVPR 2025} & 22.10 & \cel{b3}{16.28} & 26.3 \iv{[18.4, 33.2]} & 13\\
\meth{LUT-Fuse}{ICCV 2025} & 24.95 & \cel{b3}{16.79} & 32.7 \iv{[25.6, 39.4]} & 13\\
\meth{ISFuse}{CVPR 2026} & 23.21 & \cel{b3}{16.30} & 29.8 \iv{[21.2, 37.0]} & 12\\
\meth{CLDyN}{CVPR 2026} & 25.11 & \cel{b3}{17.52} & 30.2 \iv{[20.2, 37.9]} & 13\\
\addlinespace[2.5pt]
Plain mean & 21.95 & \cel{b2}{18.23} & 16.9 \iv{[4.4, 26.4]} & 11\\
\bottomrule
\end{tabular}
\keyb{error lower after LaminaFuse by}{higher by}
\end{table}
\begin{figure*}[!t]
\centering
\LFpanel[.90]{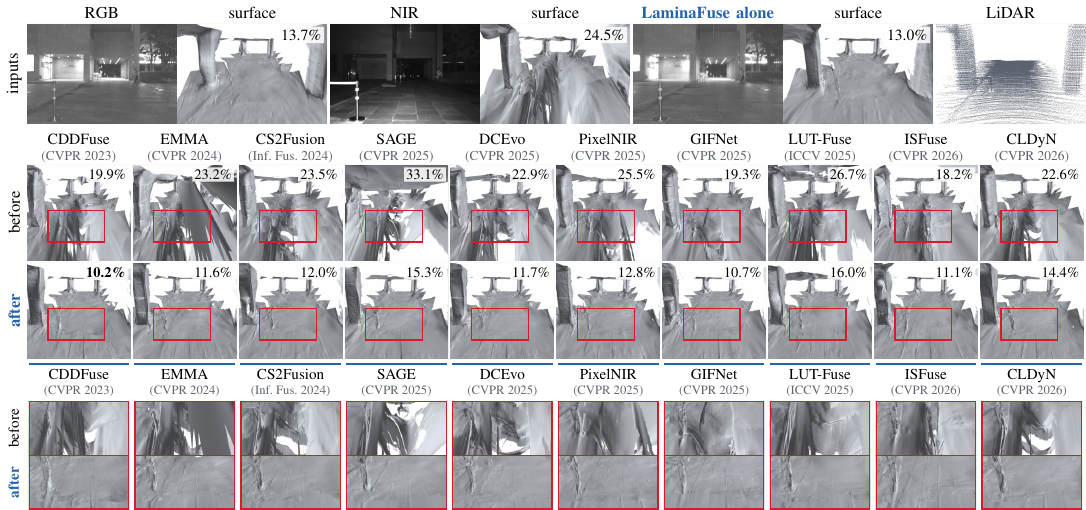}

\vspace{5pt}
\LFpanel[.90]{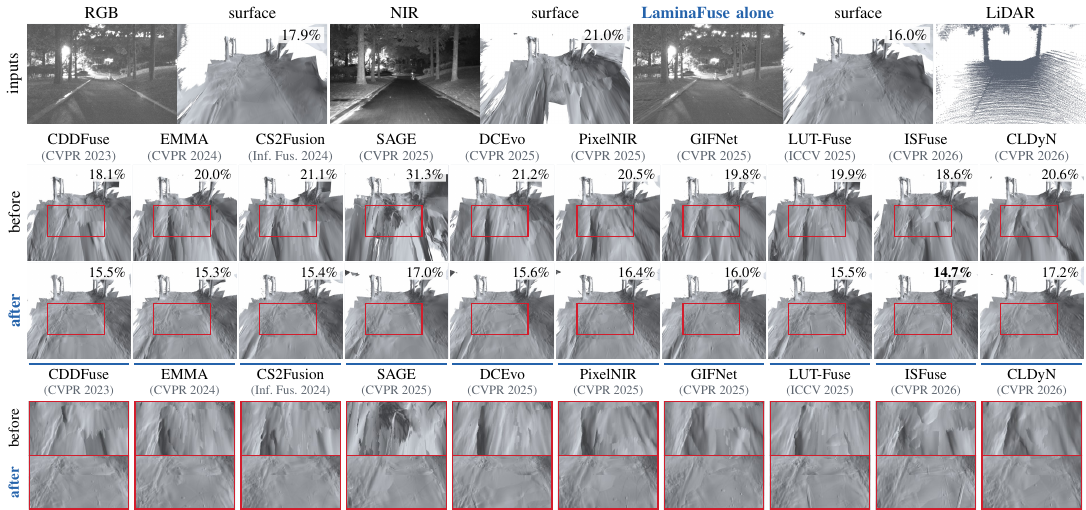}
\caption{Two night scenes reconstructed with 2D Gaussian splatting~\cite{gs2d} (SIGGRAPH 2024) from each kind of input, seen from a new viewpoint. The bottom rows enlarge the boxed ground region before and after LaminaFuse. Numbers give scene AbsRel over the reserved left views, with the lowest value in bold.}
\label{fig:recon}
\end{figure*}
We reconstruct 13 scenes from the four night recordings with 2D Gaussian splatting~\cite{gs2d}. Each scene contains 60 stereo time stamps. We set aside seven regularly spaced time stamps for depth evaluation and fit the scene to the other views, with one exposure factor per training image. All methods use the same poses and initial points. The poses come from LiDAR odometry and are refined over the full trajectory without any fused image. Three further scenes needed a repair of their poses with stereo depth from LaminaFuse. We leave them out here and report all 16 scenes in Appendix~\ref{app:recon}.

Fig.~\ref{fig:recon} shows two of the scenes from viewpoints that the robot never took. With NIR, and with every fusion network before LaminaFuse, the ground breaks into ridges and holes. A highlight that moves with the robot cannot belong to a fixed surface, and the reconstruction explains it by false geometry. With the RGB base the ground is flat, and trees and pillars stand where the LiDAR sees them.

Table~\ref{tab:recon} confirms this with AbsRel at the reserved left views. RGB alone reaches 17.9\% and NIR alone 30.0\%. The ten networks reach 22.1 to 34.0\%. LaminaFuse lowers their error by 26.3 to 46.5\%, and the error falls in at least 12 of the 13 scenes. LaminaFuse alone reaches 18.2\%, well below NIR and the plain mean and level with RGB. After LaminaFuse, the errors of the networks lie between 2.0 points below and 0.3 points above that of RGB. All ten then have a lower mean error than LaminaFuse alone, although the margin for SAGE is only 0.01 percentage points. The detail that a network selects can therefore serve the reconstruction better than equal weights.

\subsubsection{What Changes in Daylight}
\label{sec:day}
By day, the two bases change by similar amounts across views. For seven fusion networks (CDDFuse, EMMA, CS2Fusion, SAGE, DCEvo, PixelNIR, and LUT-Fuse), LaminaFuse reduces stereo error by 0.8\% [0.4, 1.3] on one recording and 0.0\% [$-$0.4, 0.3] on the other. In 3D, LaminaFuse lowers the mean error of EMMA by 32.8\% on the 13 night scenes (Table~\ref{tab:recon}) but raises it by 11.8\% [$-$0.4, 22.6] on eight daytime scenes. There, EMMA reaches 17.0\% AbsRel against 20.5\% for RGB. Replacing its base raises the error in six scenes and brings the mean to 19.0\%. In daylight the NIR base appears to carry useful scene information.

\subsection{Ablation Study and Comparisons}
\label{sec:comparisons}
\subsubsection{Ablation Study}
\label{sec:ablation}
\begin{table}[t]
\centering
\caption{Ablation study. Paired change of AbsRel in \% when one choice of LaminaFuse alone is altered, with 95\% intervals. Positive values mean a higher error.}
\label{tab:ablation}
\celltable\setlength{\cw}{55pt}
\begin{tabular}{@{}l@{\hskip 4pt}ccc@{}}
\toprule
Setting & Night & Unequal & MS2\\
\midrule
\multicolumn{4}{@{}l}{Share of NIR in the base (LaminaFuse: 0)}\\
\hspace{5pt}25\% & \cel{n0}{+0.3 \iv{[$-$0.3, 0.9]}} & \cel{r1}{+3.0 \iv{[1.6, 4.7]}} & \cel{n0}{0.0 \iv{[$-$0.5, 0.4]}}\\
\hspace{5pt}50\%, plain mean & \cel{n0}{+1.6 \iv{[0.7, 2.5]}} & \cel{r1}{+7.4 \iv{[5.1, 10.6]}} & \cel{n0}{+1.2 \iv{[0.4, 1.9]}}\\
\hspace{5pt}75\% & \cel{r1}{+3.3 \iv{[2.1, 4.6]}} & \cel{r2}{+12.8 \iv{[9.3, 18.4]}} & \cel{n0}{+2.7 \iv{[1.7, 3.7]}}\\
\hspace{5pt}100\% & \cel{r1}{+6.2 \iv{[4.6, 7.8]}} & \cel{r2}{+20.3 \iv{[14.4, 29.8]}} & \cel{r1}{+7.0 \iv{[5.7, 8.4]}}\\
\addlinespace[2.5pt]
\multicolumn{4}{@{}l}{Pattern of the base (LaminaFuse: RGB pattern)}\\
\hspace{5pt}RGB pattern halved & \cel{n0}{+1.1 \iv{[0.4, 1.9]}} & \cel{r1}{+3.8 \iv{[1.8, 5.6]}} & \cel{n0}{+0.6 \iv{[$-$0.2, 1.3]}}\\
\hspace{5pt}half NIR pattern added & \cel{n0}{+0.9 \iv{[0.0, 1.7]}} & \cel{r1}{+6.5 \iv{[3.6, 9.2]}} & \cel{r1}{+5.7 \iv{[4.8, 6.6]}}\\
\addlinespace[2.5pt]
\multicolumn{4}{@{}l}{Weight of RGB in the detail (LaminaFuse: 0.5)}\\
\hspace{5pt}0 & \cel{n0}{$-$0.8 \iv{[$-$2.2, 0.8]}} & \cel{r2}{+11.1 \iv{[6.3, 16.7]}} & \cel{n0}{+0.1 \iv{[$-$0.9, 1.0]}}\\
\hspace{5pt}0.25 & \cel{n0}{$-$2.0 \iv{[$-$2.8, $-$1.2]}} & \cel{r1}{+4.8 \iv{[1.9, 8.0]}} & \cel{n0}{$-$1.2 \iv{[$-$1.7, $-$0.6]}}\\
\hspace{5pt}0.75 & \cel{r1}{+9.1 \iv{[6.3, 11.9]}} & \cel{n0}{$-$0.2 \iv{[$-$2.8, 3.0]}} & \cel{n0}{+0.8 \iv{[0.3, 1.3]}}\\
\hspace{5pt}1, RGB alone & \cel{r3}{+32.2 \iv{[23.0, 42.5]}} & \cel{r1}{+6.9 \iv{[0.0, 16.4]}} & \cel{n0}{+1.5 \iv{[0.8, 2.2]}}\\
\addlinespace[2.5pt]
\multicolumn{4}{@{}l}{Scale of the filter (LaminaFuse: 4 px)}\\
\hspace{5pt}2 px & \cel{r1}{+6.4 \iv{[4.5, 8.3]}} & \cel{n0}{$-$0.5 \iv{[$-$2.5, 2.2]}} & \cel{n0}{+1.6 \iv{[1.2, 2.1]}}\\
\hspace{5pt}8 px & \cel{n0}{$-$1.0 \iv{[$-$1.5, $-$0.4]}} & \cel{n0}{+2.3 \iv{[1.0, 3.7]}} & \cel{n0}{$-$0.6 \iv{[$-$1.0, $-$0.2]}}\\
\hspace{5pt}16 px & \cel{n0}{$-$0.4 \iv{[$-$1.1, 0.3]}} & \cel{r1}{+4.0 \iv{[2.4, 6.0]}} & \cel{n0}{0.0 \iv{[$-$0.6, 0.5]}}\\
\bottomrule
\end{tabular}
\keyc{error lower than LaminaFuse alone by}{higher by}
\end{table}
Among the five NIR base shares in (\ref{eq:share}), zero gives the lowest mean AbsRel on Night and Unequal. On MS2 a quarter share does better by only 0.05 percentage points.

Relative to a share of zero (Table~\ref{tab:ablation}), every positive share tested on Unequal raises paired error, by 3.0\% at 25\% and 20.3\% at 100\%. On Night and MS2, the intervals for a quarter share include zero and larger shares cost 1.2 to 7.0\%. Neither estimator we tested consistently improves on zero by choosing a share for each pair (Appendix~\ref{app:nets}).

The plain mean halves the RGB base and adds half the NIR base. On Unequal, halving the spatial pattern of the RGB base alone raises the error by 3.8\% [1.8, 5.6]. Adding half the NIR pattern alone raises it by 6.5\% [3.6, 9.2]. On Night each change costs about 1\%.

With the RGB base fixed, dropping NIR detail raises paired AbsRel by 32.2\% on Night. Dropping RGB detail raises it by 11.1\% on Unequal. Sharma and Van Gool~\cite{sharma2016} and Park~\cite{park2020} also use only NIR detail, with their own filters. Equal weights keep the mean error within 3\% of the lowest tested on each set. Doubling the Gaussian scale to 8 pixels lowers the error by 1.0 and 0.6\% on Night and MS2 and raises it by 2.3\% on Unequal. At 2 pixels the error rises by 6.4\% on Night.

ICF~\cite{li2025} also keeps the RGB base and chooses detail weights separately in each view. For stereo, we want the detail at a scene point to change little when one view gets brighter. In ICF a gain can scale the NIR detail itself. LaminaFuse alone uses the same Gaussian and detail weights in both views. Under (\ref{eq:model}), a gain adds a nearly constant offset to log brightness, which $(I-G)$ suppresses.

On the fixed subsets of Table~\ref{tab:icf}, LaminaFuse alone lowers paired AbsRel relative to our reimplementation of ICF by 0.8\% on Night, 1.2\% [$-$1.3, 3.7] on MS2, and 5.7\% on Unequal. With equal weights in both methods, the reduction on Unequal is still 4.8\% [0.9, 9.9] (Appendix~\ref{sec:icf}).

\subsubsection{A Global Brightness Adjustment Is Not Enough}
\label{sec:simple}
If only the overall brightness mattered, matching the two NIR views in brightness would make the RGB base unnecessary. We test this on Unequal. We remove the black level of the NIR images, scale the darker view to match the brighter one, and clip both at the same point. The RGB base then still has a 5.6\% [4.0, 7.9] lower error than the mean of both bases, compared with 6.1\% [4.3, 8.6] without the adjustment. Both images in this test share the detail weights of Appendix~\ref{app:nets}, which follow the noise of the two bands.

A second test shifts the log brightness of the fused image until its mean agrees with that of RGB. LaminaFuse alone has a 7.3\% [5.3, 9.6] lower error than the plain mean with this shift on Unequal and about 1\% lower error on Night and MS2. After EMMA, the error with LaminaFuse is 5.8 to 10.1\% lower than with the shift in the three sets. A global adjustment leaves the spatial variation of the light in place.

\subsubsection{Other Ways to Use NIR}
\label{sec:ff}
NIR can also serve only to clean the RGB image. LaminaFuse alone has a lower error than two networks that denoise RGB with NIR as a guide, by 4.7 to 35.2\% across the three sets (Appendix~\ref{sec:denoise}).

A stereo network can also receive both bands directly. PixelNIR releases such a network, a RAFT-Stereo that fuses RGB and NIR features and was fine-tuned on this data set~\cite{pixelnir}. We compare it with LaminaFuse alone in front of the frozen stereo networks.

On the night recording that is not in its training list, the error with LaminaFuse alone is 21.3\% [18.6, 24.1] lower, and on MS2 it is 17.3\% [14.5, 20.1] lower. Most of the difference on the night recording does not depend on newer stereo networks, since it is still 16.4\% [10.7, 21.7] with RAFT-Stereo alone. On MS2 it comes mainly from stereo networks that work well in unseen scenes, since RGB with these networks already has a 16.1\% [13.2, 18.9] lower error.

\subsubsection{Runtime}
\label{sec:runtime}
\begin{table}[t]
\centering
\caption{Size and runtime of the fusion methods for a stereo pair of $540\times720$ pixels on a partition of an NVIDIA H200 (32 of its 132 processors). Times include host transfers. For Mask-DiFuser, we instead double the median sampling time per image. The lowest values are bold.}
\label{tab:runtime}
\footnotesize
\setlength{\tabcolsep}{8pt}
\begin{tabular}{@{}lcc@{}}
\toprule
Method & Parameters (M) & Time (ms)\\
\midrule
\meth{CDDFuse}{CVPR 2023} & 1.19 & 701\\
\meth{EMMA}{CVPR 2024} & 1.52 & 95.5\\
\meth{CS2Fusion}{Inf. Fusion 2024} & 0.19 & 177\\
\meth{SAGE}{CVPR 2025} & 0.14 & 21.8\\
\meth{DCEvo}{CVPR 2025} & 2.00 & 1{,}070\\
\meth{PixelNIR}{CVPR 2025} & 1.87 & 81.3\\
\meth{GIFNet}{CVPR 2025} & 0.82 & 363\\
\meth{LUT-Fuse}{ICCV 2025} & 0.01 & 9.7\\
\meth{ISFuse}{CVPR 2026} & 0.23 & 42.7\\
\meth{CLDyN}{CVPR 2026} & 0.03 & 89.2\\
\meth{Mask-DiFuser}{TPAMI 2026} & 172.33 & 22{,}820\\
\addlinespace[2.5pt]
\meth{FCENet}{CVPR 2025} & 4.44 & 443\\
\meth{NIR-NAFNet}{TMM 2025} & 35.06 & 225\\
\addlinespace[2.5pt]
LaminaFuse & \textbf{0} & \textbf{3.5}\\
\bottomrule
\end{tabular}
\end{table}
LaminaFuse uses one Gaussian filter for fusion and one for color restoration, with no trained parameters. It takes 3.5~ms for a stereo pair, while the ten fusion networks take 9.7~ms to 1.1~s and the diffusion model Mask-DiFuser~\cite{maskdifuser} takes 22.8~s (Table~\ref{tab:runtime}).

\subsubsection{Image Quality}
\label{sec:image}
\begin{table}[t]
\centering
\caption{Image quality on 576 MS2 left views. The first four columns sum scores against RGB luminance and NIR before averaging over views. SSIM can exceed 1 because each input contributes up to 1. The last column gives the percentage of bright outputs where NIR saturates and $0.10<V<0.95$. Best values are bold.}
\label{tab:image}
\footnotesize
\setlength{\tabcolsep}{4pt}
\begin{tabular}{@{}lccccc@{}}
\toprule
& \multicolumn{4}{c}{Sum over RGB and NIR $\uparrow$} & \\
\cmidrule(lr){2-5}
Fusion method & NMI & \shortstack{MI\\(nats)} & \shortstack{SSIM\\max 2} & VIF & \shortstack{$F\geq0.95$\\(\%) $\downarrow$}\\
\midrule
\meth{CDDFuse}{CVPR 2023} & 0.731 & 3.542 & 1.269 & 0.816 & 28.37\\
\meth{EMMA}{CVPR 2024} & 0.718 & 3.447 & 1.313 & \textbf{0.868} & 2.75\\
\meth{CS2Fusion}{Inf. Fusion 2024} & 0.722 & 3.459 & 1.256 & 0.829 & 99.79\\
\meth{SAGE}{CVPR 2025} & 0.632 & 2.878 & 1.267 & 0.608 & 95.80\\
\meth{DCEvo}{CVPR 2025} & 0.693 & 3.361 & 1.259 & 0.836 & 79.56\\
\meth{PixelNIR}{CVPR 2025} & 0.735 & 3.445 & 1.342 & 0.756 & 0.43\\
\meth{GIFNet}{CVPR 2025} & 0.674 & 3.132 & 1.284 & 0.769 & 9.53\\
\meth{LUT-Fuse}{ICCV 2025} & 0.706 & 3.406 & 1.261 & 0.793 & 29.11\\
\meth{ISFuse}{CVPR 2026} & 0.542 & 2.553 & 1.279 & 0.754 & 0.34\\
\meth{CLDyN}{CVPR 2026} & 0.662 & 3.196 & 1.231 & 0.789 & 77.97\\
\addlinespace[2.5pt]
LaminaFuse alone & \textbf{0.849} & \textbf{3.706} & \textbf{1.345} & 0.798 & \textbf{0.04}\\
\bottomrule
\end{tabular}
\end{table}
LaminaFuse aims at depth, and Table~\ref{tab:image} adds common measures of image fusion. For each left view, we compare the fused luminance $Y_f$ with RGB luminance $Y_{\rm RGB}$ and registered NIR $N$. For a metric $m$ the score is
\[
  Q_m=\frac{1}{576}\sum_{i=1}^{576}
  \bigl[m(Y_{{\rm RGB},i},Y_{f,i})+m(N_i,Y_{f,i})\bigr].
\]
We use normalized mutual information (NMI)~\cite{hossny2008}, mutual information (MI)~\cite{qu2002}, structural similarity (SSIM)~\cite{ssim}, and visual information fidelity (VIF)~\cite{vif}. LaminaFuse alone has the highest NMI, MI, and SSIM of all fusions.

Since LaminaFuse keeps the low brightness of RGB, it falls behind in measures that grow with the contrast of the output. This holds for VIF, for the edge measure $Q^{AB/F}$~\cite{xydeas2000}, and for the number of sparse keypoints (Appendix~\ref{app:image}). On MS2, among valid pixels with $N\geq0.98$ and $0.10<V<0.95$, only 0.04\% reach $F\geq0.95$ with LaminaFuse alone, compared with 99.79\% for CS2Fusion and 95.80\% for SAGE (Table~\ref{tab:image}). The output is meant for machines that measure dense depth, and a display for people would need a separate tone mapping.

\section{Scope and Limitations}
\label{sec:limits}
LaminaFuse is most useful when the NIR base varies across views and the RGB base is stable. Glare in RGB can reverse the choice, as can daylight or a lamp that is too weak at long range. The method requires aligned inputs and cannot restore texture lost to clipping. The derivation holds for small disturbances. On real images, occlusions and the features of the stereo network also matter, as the example of SAGE and FoundationStereo shows. Finally, the dark RGB base can reduce the number of sparse keypoints, even when dense depth improves (Appendix~\ref{app:image}).

\section{Conclusion}
We asked which part of a fused image spoils two useful views, and found it in the smooth base. In the scene with the cone in Fig.~\ref{fig:teaser}, changing only the base of CLDyN reduces the depth error from 40.2\% to 10.0\%. Replacing the base also lowers the error of 3D reconstruction, where the lamp moves between the views. How much harm the base does depends on how its change lines up with the texture that a matcher uses. Even at fixed energy, the scale of the light moves the best NIR share from one half to less than one sixth. For the night scenes we studied, taking the base from RGB costs little compared with the best fixed share of NIR and leaves the choice of the detail free. This separation suggests a way to train future fusion networks. We can vary the illumination of a surface during training and ask the network to keep both the texture it reveals and the position that this texture marks.

{\emergencystretch=1em\relax
\spaceskip=2pt plus 1pt minus 0.8pt\relax
\bibliographystyle{IEEEtran}
\bibliography{refs}

\begin{thebibliography}{10}
\providecommand{\url}[1]{#1}
\csname url@samestyle\endcsname
\providecommand{\newblock}{\relax}
\providecommand{\bibinfo}[2]{#2}
\providecommand{\BIBentrySTDinterwordspacing}{\spaceskip=0pt\relax}
\providecommand{\BIBentryALTinterwordstretchfactor}{4}
\providecommand{\BIBentryALTinterwordspacing}{\spaceskip=\fontdimen2\font plus
\BIBentryALTinterwordstretchfactor\fontdimen3\font minus \fontdimen4\font\relax}
\providecommand{\BIBforeignlanguage}[2]{{%
\expandafter\ifx\csname l@#1\endcsname\relax
\typeout{** WARNING: IEEEtran.bst: No hyphenation pattern has been}%
\typeout{** loaded for the language `#1'. Using the pattern for}%
\typeout{** the default language instead.}%
\else
\language=\csname l@#1\endcsname
\fi
#2}}
\providecommand{\BIBdecl}{\relax}
\BIBdecl

\bibitem{igev}
G.~Xu \emph{et~al.}, ``{IGEV++}: Iterative multi-range geometry encoding volumes for stereo matching,'' \emph{IEEE Trans. Pattern Anal. Mach. Intell.}, vol.~47, no.~8, pp. 7108--7122, 2025.

\bibitem{pixelnir}
J.~Kim and S.-H. Baek, ``Pixel-aligned {RGB-NIR} stereo imaging and dataset for robot vision,'' in \emph{Proc. CVPR}, 2025, pp. 11\,482--11\,492.

\bibitem{foundationstereo}
B.~Wen \emph{et~al.}, ``{FoundationStereo}: Zero-shot stereo matching,'' in \emph{Proc. CVPR}, 2025, pp. 5249--5260.

\bibitem{fastfoundationstereo}
B.~Wen, S.~Dewan, and S.~Birchfield, ``{Fast-FoundationStereo}: Real-time zero-shot stereo matching,'' in \emph{Proc. CVPR}, 2026, pp. 7513--7524.

\bibitem{las1}
J.~Jing, W.~Luo, Y.~Mao, and K.~Mikolajczyk, ``{Lite Any Stereo}: Efficient zero-shot stereo matching,'' in \emph{Proc. CVPR}, 2026, pp. 21\,725--21\,735.

\bibitem{cldyn}
Z.~Yang \emph{et~al.}, ``Customized fusion: A closed-loop dynamic network for adaptive multi-task-aware infrared-visible image fusion,'' in \emph{Proc. CVPR}, 2026, pp. 188--198.

\bibitem{cddfuse}
Z.~Zhao \emph{et~al.}, ``{CDDFuse}: Correlation-driven dual-branch feature decomposition for multi-modality image fusion,'' in \emph{Proc. CVPR}, 2023, pp. 5906--5916.

\bibitem{emma}
Z.~Zhao \emph{et~al.}, ``Equivariant multi-modality image fusion,'' in \emph{Proc. CVPR}, 2024, pp. 25\,912--25\,921.

\bibitem{cs2}
X.~Wang \emph{et~al.}, ``{CS2Fusion}: Contrastive learning for self-supervised infrared and visible image fusion by estimating feature compensation map,'' \emph{Inf. Fusion}, vol. 102, p. 102039, 2024.

\bibitem{sage}
G.~Wu \emph{et~al.}, ``Every {SAM} drop counts: Embracing semantic priors for multi-modality image fusion and beyond,'' in \emph{Proc. CVPR}, 2025, pp. 17\,882--17\,891.

\bibitem{dcevo}
J.~Liu \emph{et~al.}, ``{DCEvo}: Discriminative cross-dimensional evolutionary learning for infrared and visible image fusion,'' in \emph{Proc. CVPR}, 2025, pp. 2226--2235.

\bibitem{gifnet}
C.~Cheng \emph{et~al.}, ``One model for {ALL}: Low-level task interaction is a key to task-agnostic image fusion,'' in \emph{Proc. CVPR}, 2025, pp. 28\,102--28\,112.

\bibitem{lut}
X.~Yi \emph{et~al.}, ``{LUT-Fuse}: Towards extremely fast infrared and visible image fusion via distillation to learnable look-up tables,'' in \emph{Proc. ICCV}, 2025, pp. 14\,559--14\,568.

\bibitem{isfuse}
X.~Wang, Z.~Guan, W.~Qian, C.~Wang, and R.~Ma, ``Multi-modal image fusion via intervention-stable feature learning,'' in \emph{Proc. CVPR}, 2026, pp. 33\,827--33\,837.

\bibitem{okutomi1993}
M.~Okutomi and T.~Kanade, ``A multiple-baseline stereo,'' \emph{IEEE Trans. Pattern Anal. Mach. Intell.}, vol.~15, no.~4, pp. 353--363, 1993.

\bibitem{bilateral2007}
E.~P. Bennett, J.~L. Mason, and L.~McMillan, ``Multispectral bilateral video fusion,'' \emph{IEEE Trans. Image Process.}, vol.~16, no.~5, pp. 1185--1194, 2007.

\bibitem{darkflash2009}
D.~Krishnan and R.~Fergus, ``Dark flash photography,'' \emph{ACM Trans. Graph.}, vol.~28, no.~3, pp. 1--11, 2009.

\bibitem{zhang2008}
X.~Zhang, T.~Sim, and X.~Miao, ``Enhancing photographs with near infra-red images,'' in \emph{Proc. CVPR}, 2008, pp. 1--8.

\bibitem{darkvision}
S.~Jin \emph{et~al.}, ``{DarkVisionNet}: Low-light imaging via {RGB-NIR} fusion with deep inconsistency prior,'' in \emph{Proc. AAAI}, 2022, pp. 1104--1112.

\bibitem{naid}
R.~Xu, Z.~Zhang, R.~Wu, and W.~Zuo, ``{NIR}-assisted image denoising: A selective fusion approach and a real-world benchmark dataset,'' \emph{IEEE Trans. Multimedia}, vol.~27, pp. 2543--2555, 2025.

\bibitem{fcenet}
Y.~Wang \emph{et~al.}, ``Complementary advantages: Exploiting cross-field frequency correlation for {NIR}-assisted image denoising,'' in \emph{Proc. CVPR}, 2025, pp. 12\,679--12\,689.

\bibitem{spectrum2023}
M.~Niu, Z.~Li, Z.~Zhong, and Y.~Zheng, ``Visibility constrained wide-band illumination spectrum design for seeing-in-the-dark,'' in \emph{Proc. CVPR}, 2023, pp. 13\,976--13\,985.

\bibitem{dark3d2026}
M.~Niu \emph{et~al.}, ``Toward robust and {3D}-aware {RGB-NIR} imaging in the dark,'' in \emph{Proc. ACM Int. Conf. Multimedia}, 2026, pp. 7884--7893.

\bibitem{nirgbgs2026}
C.~Yang, Y.~Zhang, Y.~Lei, and Q.~Li, ``{NIRGB-GS}: Near-infrared assisted low-light scene reconstruction and enhancement via {G}aussian splatting,'' \emph{Adv. Intell. Syst.}, vol.~8, no.~7, 2026, art. no. e202501258.

\bibitem{chung2026}
H.-G. Chung, J.~Kim, H.~Kang, and S.-H. Baek, ``Ambient-robust inverse rendering using active {RGB-NIR} imaging,'' in \emph{Proc. ACM SIGGRAPH}, 2026, arXiv:2605.30250.

\bibitem{deepfuse2017}
K.~R. Prabhakar, V.~S. Srikar, and R.~V. Babu, ``{DeepFuse}: A deep unsupervised approach for exposure fusion with extreme exposure image pairs,'' in \emph{Proc. ICCV}, 2017, pp. 4724--4732.

\bibitem{densefuse2019}
H.~Li and X.-J. Wu, ``{DenseFuse}: A fusion approach to infrared and visible images,'' \emph{IEEE Trans. Image Process.}, vol.~28, no.~5, pp. 2614--2623, 2019.

\bibitem{u2fusion2022}
H.~Xu, J.~Ma, J.~Jiang, X.~Guo, and H.~Ling, ``{U2Fusion}: A unified unsupervised image fusion network,'' \emph{IEEE Trans. Pattern Anal. Mach. Intell.}, vol.~44, no.~1, pp. 502--518, 2022.

\bibitem{maskdifuser}
L.~Tang, C.~Li, and J.~Ma, ``{Mask-DiFuser}: A masked diffusion model for unified unsupervised image fusion,'' \emph{IEEE Trans. Pattern Anal. Mach. Intell.}, vol.~48, no.~1, pp. 591--608, 2026.

\bibitem{tardal}
J.~Liu \emph{et~al.}, ``Target-aware dual adversarial learning and a multi-scenario multi-modality benchmark to fuse infrared and visible for object detection,'' in \emph{Proc. CVPR}, 2022, pp. 5802--5811.

\bibitem{segmif2023}
J.~Liu \emph{et~al.}, ``Multi-interactive feature learning and a full-time multi-modality benchmark for image fusion and segmentation,'' in \emph{Proc. ICCV}, 2023, pp. 8115--8124.

\bibitem{aptp}
Y.~Deng \emph{et~al.}, ``Beyond strict pairing: Arbitrarily paired training for high-performance infrared and visible image fusion,'' in \emph{Proc. CVPR}, 2026, pp. 12\,334--12\,343.

\bibitem{evafusion}
J.~Liu \emph{et~al.}, ``Bridging human evaluation to infrared and visible image fusion,'' in \emph{Proc. CVPR}, 2026, pp. 12\,322--12\,333.

\bibitem{dts2}
Z.~Liu \emph{et~al.}, ``{DTS2}: A decoupled two-stage semantic alignment framework for nighttime infrared and visible image fusion,'' in \emph{Proc. ICME}, 2026, pp. 1--6.

\bibitem{oppenheim1968}
A.~V. Oppenheim, R.~W. Schafer, and T.~G. Stockham, Jr., ``Nonlinear filtering of multiplied and convolved signals,'' \emph{Proc. IEEE}, vol.~56, no.~8, pp. 1264--1291, 1968.

\bibitem{land1971}
E.~H. Land and J.~J. McCann, ``Lightness and {R}etinex theory,'' \emph{J. Opt. Soc. Am.}, vol.~61, no.~1, pp. 1--11, 1971.

\bibitem{durand2002}
F.~Durand and J.~Dorsey, ``Fast bilateral filtering for the display of high-dynamic-range images,'' \emph{ACM Trans. Graph.}, vol.~21, no.~3, pp. 257--266, 2002.

\bibitem{flash2004}
G.~Petschnigg \emph{et~al.}, ``Digital photography with flash and no-flash image pairs,'' \emph{ACM Trans. Graph.}, vol.~23, no.~3, pp. 664--672, 2004.

\bibitem{eisemann2004}
E.~Eisemann and F.~Durand, ``Flash photography enhancement via intrinsic relighting,'' \emph{ACM Trans. Graph.}, vol.~23, no.~3, pp. 673--678, 2004.

\bibitem{burt1993}
P.~J. Burt and R.~J. Kolczynski, ``Enhanced image capture through fusion,'' in \emph{Proc. ICCV}, 1993, pp. 173--182.

\bibitem{mertens2007}
T.~Mertens, J.~Kautz, and F.~Van~Reeth, ``Exposure fusion,'' in \emph{Proc. Pacific Graphics}, 2007, pp. 382--390.

\bibitem{guidedfusion2013}
S.~Li, X.~Kang, and J.~Hu, ``Image fusion with guided filtering,'' \emph{IEEE Trans. Image Process.}, vol.~22, no.~7, pp. 2864--2875, 2013.

\bibitem{hybrid2006}
A.~Oliva, A.~Torralba, and P.~G. Schyns, ``Hybrid images,'' \emph{ACM Trans. Graph.}, vol.~25, no.~3, pp. 527--532, 2006.

\bibitem{stablesr}
J.~Wang, Z.~Yue, S.~Zhou, K.~C.~K. Chan, and C.~C. Loy, ``Exploiting diffusion prior for real-world image super-resolution,'' \emph{Int. J. Comput. Vis.}, vol. 132, no.~12, pp. 5929--5949, 2024.

\bibitem{ilvr}
J.~Choi, S.~Kim, Y.~Jeong, Y.~Gwon, and S.~Yoon, ``{ILVR}: Conditioning method for denoising diffusion probabilistic models,'' in \emph{Proc. ICCV}, 2021, pp. 14\,347--14\,356.

\bibitem{zhou2020}
K.~Zhou and C.~Jung, ``Multispectral fusion of {RGB} and {NIR} images using weighted least squares and alternating guidance,'' in \emph{Proc. ICASSP}, 2020, pp. 1489--1493.

\bibitem{li2023}
Z.~Li and B.~Li, ``Visible and {NIR} image fusion algorithm based on information complementarity,'' in \emph{Proc. CICAI 2023}, ser. LNCS, vol. 14473, 2024, pp. 400--411.

\bibitem{fdinr2026}
L.~Shi, Z.~Pang, C.~Liu, S.~Sun, and J.~Qiu, ``Frequency-decomposed {INR} for {NIR}-assisted low-light {RGB} image denoising,'' \emph{arXiv preprint arXiv:2604.16800}, 2026.

\bibitem{sharma2016}
V.~Sharma and L.~Van~Gool, ``Does {V-NIR} based image enhancement come with better features?'' \emph{arXiv preprint arXiv:1608.06521}, 2016.

\bibitem{park2020}
H.~Park, ``An {RGB-NIR} image fusion method for improving feature matching,'' \emph{Int. J. Eng. Technol. Innov.}, vol.~10, no.~3, pp. 225--234, 2020.

\bibitem{li2025}
Z.~Li, S.~Pu, M.~Ji, F.~Zeng, and B.~Li, ``Visible and near-infrared image fusion based on information complementarity,'' \emph{CAAI Trans. Intell. Technol.}, vol.~10, no.~1, pp. 193--206, 2025.

\bibitem{zabih1994}
R.~Zabih and J.~Woodfill, ``Non-parametric local transforms for computing visual correspondence,'' in \emph{Proc. ECCV}, 1994, pp. 151--158.

\bibitem{hirschmuller2009}
H.~Hirschm{\"u}ller and D.~Scharstein, ``Evaluation of stereo matching costs on images with radiometric differences,'' \emph{IEEE Trans. Pattern Anal. Mach. Intell.}, vol.~31, no.~9, pp. 1582--1599, 2009.

\bibitem{dso2018}
J.~Engel, V.~Koltun, and D.~Cremers, ``Direct sparse odometry,'' \emph{IEEE Trans. Pattern Anal. Mach. Intell.}, vol.~40, no.~3, pp. 611--625, 2018.

\bibitem{vankadari2022}
M.~Vankadari \emph{et~al.}, ``When the sun goes down: Repairing photometric losses for all-day depth estimation,'' in \emph{Proc. CoRL 2022}, ser. PMLR, vol. 205, 2023, pp. 1992--2003.

\bibitem{sharma2020night}
A.~Sharma, L.-F. Cheong, L.~Heng, and R.~T. Tan, ``Nighttime stereo depth estimation using joint translation-stereo learning: Light effects and uninformative regions,'' in \emph{Proc. 3DV}, 2020, pp. 23--31.

\bibitem{dualexposure2025}
J.~Choi \emph{et~al.}, ``Dual exposure stereo for extended dynamic range {3D} imaging,'' in \emph{Proc. CVPR}, 2025, pp. 6283--6293.

\bibitem{lamba2023}
M.~Lamba, M.~V.~A. Suhas~Kumar, and K.~Mitra, ``Real-time restoration of dark stereo images,'' in \emph{Proc. WACV}, 2023, pp. 4903--4913.

\bibitem{tosi2022}
F.~Tosi \emph{et~al.}, ``{RGB}-multispectral matching: Dataset, learning methodology, evaluation,'' in \emph{Proc. CVPR}, 2022, pp. 15\,937--15\,947.

\bibitem{brucker2024}
S.~Brucker, S.~Walz, M.~Bijelic, and F.~Heide, ``Cross-spectral gated-{RGB} stereo depth estimation,'' in \emph{Proc. CVPR}, 2024, pp. 21\,654--21\,665.

\bibitem{sippel2024}
F.~Sippel, N.~Genser, H.~Och, J.~Seiler, and A.~Kaup, ``Color agnostic cross-spectral disparity estimation,'' in \emph{Proc. ICASSP}, 2024, pp. 3575--3579.

\bibitem{qin2024}
Z.~Qin, J.~Xu, W.~Zhao, J.~Jiang, and X.~Liu, ``Adaptive stereo depth estimation with multi-spectral images across all lighting conditions,'' \emph{arXiv preprint arXiv:2411.03638}, 2024.

\bibitem{lightdepth2023}
J.~Rodr{\'\i}guez-Puigvert \emph{et~al.}, ``{LightDepth}: Single-view depth self-supervision from illumination decline,'' in \emph{Proc. ICCV}, 2023, pp. 21\,273--21\,283.

\bibitem{nerfw}
R.~Martin-Brualla \emph{et~al.}, ``{NeRF} in the wild: Neural radiance fields for unconstrained photo collections,'' in \emph{Proc. CVPR}, 2021, pp. 7210--7219.

\bibitem{darkgs}
T.~Zhang, K.~Huang, W.~Zhi, and M.~Johnson-Roberson, ``{DarkGS}: Learning neural illumination and {3D} {G}aussians relighting for robotic exploration in the dark,'' in \emph{Proc. IROS}, 2024, pp. 12\,864--12\,871.

\bibitem{oruc2003}
I.~Oru{\c{c}}, L.~T. Maloney, and M.~S. Landy, ``Weighted linear cue combination with possibly correlated error,'' \emph{Vision Res.}, vol.~43, no.~23, pp. 2451--2468, 2003.

\bibitem{ms2}
U.~Shin, J.~Park, and I.~S. Kweon, ``Deep depth estimation from thermal image,'' in \emph{Proc. CVPR}, 2023, pp. 1043--1053.

\bibitem{raft}
L.~Lipson, Z.~Teed, and J.~Deng, ``{RAFT-Stereo}: Multilevel recurrent field transforms for stereo matching,'' in \emph{Proc. 3DV}, 2021, pp. 218--227.

\bibitem{kunsch1989}
H.~R. K{\"u}nsch, ``The jackknife and the bootstrap for general stationary observations,'' \emph{Ann. Statist.}, vol.~17, no.~3, pp. 1217--1241, 1989.

\bibitem{ssim}
Z.~Wang, A.~C. Bovik, H.~R. Sheikh, and E.~P. Simoncelli, ``Image quality assessment: From error visibility to structural similarity,'' \emph{IEEE Trans. Image Process.}, vol.~13, no.~4, pp. 600--612, 2004.

\bibitem{gs3d}
B.~Kerbl, G.~Kopanas, T.~Leimk{\"u}hler, and G.~Drettakis, ``{3D} {G}aussian splatting for real-time radiance field rendering,'' \emph{ACM Trans. Graph.}, vol.~42, no.~4, pp. 139:1--139:14, 2023.

\bibitem{gs2d}
B.~Huang, Z.~Yu, A.~Chen, A.~Geiger, and S.~Gao, ``{2D} {G}aussian splatting for geometrically accurate radiance fields,'' in \emph{Proc. ACM SIGGRAPH}, 2024, pp. 1--11.

\bibitem{hossny2008}
M.~Hossny, S.~Nahavandi, and D.~Creighton, ``Comments on `{I}nformation measure for performance of image fusion','' \emph{Electron. Lett.}, vol.~44, no.~18, pp. 1066--1067, 2008.

\bibitem{qu2002}
G.~Qu, D.~Zhang, and P.~Yan, ``Information measure for performance of image fusion,'' \emph{Electron. Lett.}, vol.~38, no.~7, pp. 313--315, 2002.

\bibitem{vif}
H.~R. Sheikh and A.~C. Bovik, ``Image information and visual quality,'' \emph{IEEE Trans. Image Process.}, vol.~15, no.~2, pp. 430--444, 2006.

\bibitem{xydeas2000}
C.~S. Xydeas and V.~Petrovic, ``Objective image fusion performance measure,'' \emph{Electron. Lett.}, vol.~36, no.~4, pp. 308--309, 2000.

\bibitem{sift}
D.~G. Lowe, ``Distinctive image features from scale-invariant keypoints,'' \emph{Int. J. Comput. Vis.}, vol.~60, no.~2, pp. 91--110, 2004.

\bibitem{disk}
M.~J. Tyszkiewicz, P.~Fua, and E.~Trulls, ``{DISK}: Learning local features with policy gradient,'' in \emph{Proc. NeurIPS}, 2020, pp. 14\,254--14\,265.

\bibitem{lightglue}
P.~Lindenberger, P.-E. Sarlin, and M.~Pollefeys, ``{LightGlue}: Local feature matching at light speed,'' in \emph{Proc. ICCV}, 2023, pp. 17\,627--17\,638.

\end{thebibliography}
\par}

\appendices
\renewcommand{\thesection}{\Alph{section}}
\renewcommand{\thesectiondis}{\thesection.}

\section{Details of the Derivation}
\label{app:proofs}
\begin{table*}[t]
\centering
\caption{AbsRel in \% on PixelNIR for three calibrations of the LiDAR, averaged over five stereo networks. The released rows use the original projection with our SIFT fit. The better input of each row is underlined, and the lowest error is bold. Colors show the change of the mean error.}
\label{tab:pose}
\celltable\setlength{\cw}{17.4pt}\newcommand{\gc}{\hskip 3pt}
\begin{tabular}{@{}l@{\hskip 4pt}c@{\hskip 4pt}c@{\hskip 4pt}cc@{\gc}cc@{\gc}cc@{\gc}cc@{\gc}cc@{\gc}cc@{\gc}cc@{\gc}cc@{\gc}cc@{\gc}cc@{\gc}c@{}}
\toprule
& & & \multicolumn{2}{c@{\gc}}{CDDFuse} & \multicolumn{2}{c@{\gc}}{EMMA} & \multicolumn{2}{c@{\gc}}{CS2Fusion} & \multicolumn{2}{c@{\gc}}{SAGE} & \multicolumn{2}{c@{\gc}}{DCEvo} & \multicolumn{2}{c@{\gc}}{PixelNIR} & \multicolumn{2}{c@{\gc}}{GIFNet} & \multicolumn{2}{c@{\gc}}{LUT-Fuse} & \multicolumn{2}{c@{\gc}}{ISFuse} & \multicolumn{2}{c@{\gc}}{CLDyN} & \iv{Lamina-}\\[-1.5pt]
& & & \multicolumn{2}{c@{\gc}}{\iv{CVPR 2023}} & \multicolumn{2}{c@{\gc}}{\iv{CVPR 2024}} & \multicolumn{2}{c@{\gc}}{\iv{Inf. Fus. 2024}} & \multicolumn{2}{c@{\gc}}{\iv{CVPR 2025}} & \multicolumn{2}{c@{\gc}}{\iv{CVPR 2025}} & \multicolumn{2}{c@{\gc}}{\iv{CVPR 2025}} & \multicolumn{2}{c@{\gc}}{\iv{CVPR 2025}} & \multicolumn{2}{c@{\gc}}{\iv{ICCV 2025}} & \multicolumn{2}{c@{\gc}}{\iv{CVPR 2026}} & \multicolumn{2}{c@{\gc}}{\iv{CVPR 2026}} & \iv{Fuse}\\
\cmidrule(r{3pt}){4-5}\cmidrule(r{3pt}){6-7}\cmidrule(r{3pt}){8-9}\cmidrule(r{3pt}){10-11}\cmidrule(r{3pt}){12-13}\cmidrule(r{3pt}){14-15}\cmidrule(r{3pt}){16-17}\cmidrule(r{3pt}){18-19}\cmidrule(r{3pt}){20-21}\cmidrule(r{3pt}){22-23}
Set, calibration & \iv{RGB} & \iv{NIR} & \iv{before} & \iv{after} & \iv{before} & \iv{after} & \iv{before} & \iv{after} & \iv{before} & \iv{after} & \iv{before} & \iv{after} & \iv{before} & \iv{after} & \iv{before} & \iv{after} & \iv{before} & \iv{after} & \iv{before} & \iv{after} & \iv{before} & \iv{after} & \iv{alone}\\
\midrule
Night, released & 17.8 & \underline{15.6} & 16.1 & \cel{b2}{14.0} & 15.7 & \cel{b2}{14.0} & 16.4 & \cel{b2}{14.3} & 16.4 & \cel{b1}{15.1} & 16.1 & \cel{b2}{13.9} & 15.1 & \cel{b2}{\textbf{13.5}} & 15.2 & \cel{b1}{14.2} & 16.6 & \cel{b2}{14.2} & 16.6 & \cel{b2}{14.8} & 16.2 & \cel{b2}{13.9} & 13.8\\
Night, corrected & 13.8 & \underline{11.5} & 11.8 & \cel{b2}{9.8} & 11.4 & \cel{b2}{9.8} & 12.3 & \cel{b2}{10.2} & 12.4 & \cel{b2}{11.2} & 11.8 & \cel{b2}{9.7} & 11.2 & \cel{b2}{9.7} & 10.7 & \cel{b1}{10.0} & 12.5 & \cel{b2}{10.2} & 12.4 & \cel{b2}{10.7} & 12.0 & \cel{b2}{9.8} & \textbf{9.6}\\
Night, daytime & 14.9 & \underline{12.2} & 12.6 & \cel{b2}{10.6} & 12.2 & \cel{b2}{10.6} & 13.1 & \cel{b2}{11.0} & 13.2 & \cel{b1}{11.9} & 12.6 & \cel{b2}{10.5} & 11.9 & \cel{b2}{\textbf{10.4}} & 11.5 & \cel{b1}{10.8} & 13.3 & \cel{b2}{11.0} & 13.2 & \cel{b2}{11.4} & 12.8 & \cel{b2}{10.5} & \textbf{10.4}\\
\addlinespace[2.5pt]
Unequal, released & \underline{30.5} & 36.8 & 32.9 & \cel{b2}{28.1} & 31.9 & \cel{b2}{28.0} & 34.7 & \cel{b2}{28.5} & 35.0 & \cel{b2}{29.1} & 33.0 & \cel{b2}{27.6} & 30.6 & \cel{b2}{\textbf{26.0}} & 30.4 & \cel{b1}{27.8} & 35.2 & \cel{b2}{28.3} & 35.1 & \cel{b2}{29.2} & 33.4 & \cel{b2}{27.6} & 26.4\\
Unequal, corrected & \underline{25.0} & 33.5 & 28.3 & \cel{b2}{23.2} & 27.2 & \cel{b2}{23.1} & 30.6 & \cel{b2}{23.9} & 31.0 & \cel{b2}{24.5} & 28.6 & \cel{b2}{22.8} & 26.8 & \cel{b2}{21.8} & 25.6 & \cel{b2}{22.8} & 31.1 & \cel{b2}{23.5} & 31.1 & \cel{b2}{24.6} & 29.1 & \cel{b2}{22.8} & \textbf{21.3}\\
Unequal, daytime & \underline{26.7} & 34.8 & 29.6 & \cel{b2}{24.4} & 28.6 & \cel{b2}{24.3} & 32.0 & \cel{b2}{25.0} & 32.5 & \cel{b2}{25.7} & 29.8 & \cel{b2}{24.0} & 27.8 & \cel{b2}{22.7} & 26.9 & \cel{b2}{24.1} & 32.5 & \cel{b2}{24.7} & 32.3 & \cel{b2}{25.8} & 30.3 & \cel{b2}{24.0} & \textbf{22.5}\\
\bottomrule
\end{tabular}
\keyb{error lower after LaminaFuse by}{higher by}
\end{table*}
\begin{table*}[t]
\centering
\caption{Change of the log brightness of the same scene point between two night views, as root mean square times 100, median over the pairs of the groups in Table~\ref{tab:groups}. The color and the small number give the change by LaminaFuse in \%, and the lowest value is bold.}
\label{tab:point}
\celltable\setlength{\cw}{26pt}\setlength{\cx}{42pt}
\begin{tabular}{@{}l@{\hskip 6pt}cc@{\gb}cc@{\gb}cc@{\gb}cc@{}}
\toprule
& \multicolumn{2}{c@{\gb}}{Stereo, unequal} & \multicolumn{2}{c@{\gb}}{Moved robot} & \multicolumn{2}{c@{\gb}}{Stereo, similar} & \multicolumn{2}{c@{}}{Stereo, MS2}\\
\cmidrule(r{9pt}){2-3}\cmidrule(r{9pt}){4-5}\cmidrule(r{9pt}){6-7}\cmidrule{8-9}
Image & before & after & before & after & before & after & before & after\\
\midrule
RGB & \multicolumn{2}{c@{\gb}}{\underline{14.4}} & \multicolumn{2}{c@{\gb}}{\underline{16.4}} & \multicolumn{2}{c@{\gb}}{\underline{9.8}} & \multicolumn{2}{c@{}}{12.6}\\
NIR & \multicolumn{2}{c@{\gb}}{39.5} & \multicolumn{2}{c@{\gb}}{33.5} & \multicolumn{2}{c@{\gb}}{11.3} & \multicolumn{2}{c@{}}{\underline{8.5}}\\
\addlinespace[2.5pt]
\meth{CDDFuse}{CVPR 2023} & 36.9 & \chg{b4}{17.2}{$-$54\%} & 33.3 & \chg{b3}{19.7}{$-$41\%} & 13.3 & \chg{b2}{11.8}{$-$11\%} & 11.1 & \chg{b1}{10.5}{$-$6\%}\\
\meth{EMMA}{CVPR 2024} & 37.1 & \chg{b4}{17.2}{$-$54\%} & 33.9 & \chg{b3}{20.0}{$-$41\%} & 13.2 & \chg{b2}{11.7}{$-$11\%} & 12.2 & \chg{b2}{10.7}{$-$12\%}\\
\meth{CS2Fusion}{Inf. Fusion 2024} & 34.4 & \chg{b4}{15.0}{$-$56\%} & 30.2 & \chg{b3}{18.0}{$-$41\%} & 11.3 & \chg{b2}{10.2}{$-$10\%} & 8.4 & \chg{r2}{9.4}{+12\%}\\
\meth{SAGE}{CVPR 2025} & 40.7 & \chg{b4}{15.7}{$-$61\%} & 34.8 & \chg{b3}{17.8}{$-$49\%} & 11.2 & \chg{b2}{10.0}{$-$11\%} & 10.5 & \chg{b1}{10.0}{$-$5\%}\\
\meth{DCEvo}{CVPR 2025} & 34.4 & \chg{b4}{16.0}{$-$53\%} & 30.6 & \chg{b3}{19.0}{$-$38\%} & 12.3 & \chg{b1}{11.2}{$-$9\%} & 9.4 & \chg{r1}{10.0}{+7\%}\\
\meth{PixelNIR}{CVPR 2025} & 27.2 & \chg{b3}{14.1}{$-$48\%} & 22.9 & \chg{b3}{15.8}{$-$31\%} & 8.9 & \chg{b1}{8.6}{$-$3\%} & \textbf{7.9} & \chg{r2}{9.4}{+19\%}\\
\meth{GIFNet}{CVPR 2025} & 31.6 & \chg{b3}{21.0}{$-$34\%} & 29.5 & \chg{b2}{23.9}{$-$19\%} & 15.4 & \chg{b1}{14.7}{$-$4\%} & 12.2 & \chg{r1}{12.9}{+6\%}\\
\meth{LUT-Fuse}{ICCV 2025} & 33.3 & \chg{b4}{15.1}{$-$55\%} & 29.5 & \chg{b3}{18.0}{$-$39\%} & 11.4 & \chg{b1}{10.3}{$-$9\%} & 8.5 & \chg{r2}{9.5}{+11\%}\\
\meth{ISFuse}{CVPR 2026} & 33.1 & \chg{b3}{18.4}{$-$44\%} & 30.3 & \chg{b3}{22.0}{$-$27\%} & 15.0 & \chg{b1}{13.7}{$-$9\%} & 11.2 & \chg{n0}{11.4}{+2\%}\\
\meth{CLDyN}{CVPR 2026} & 30.9 & \chg{b4}{14.2}{$-$54\%} & 25.5 & \chg{b3}{16.2}{$-$37\%} & 9.1 & \chg{n0}{8.9}{$-$2\%} & 8.0 & \chg{r2}{9.3}{+16\%}\\
\addlinespace[2.5pt]
Plain mean \iv{(after: LaminaFuse alone)} & 23.3 & \chg{b3}{\textbf{13.3}}{$-$43\%} & 20.1 & \chg{b3}{\textbf{15.0}}{$-$26\%} & \textbf{8.0} & \chg{n0}{8.1}{+2\%} & 8.0 & \chg{r2}{9.9}{+23\%}\\
\bottomrule
\end{tabular}
\key{change lower after LaminaFuse by}{higher by}
\end{table*}
LaminaFuse solves a small optimization problem. For a filter $M$ and an image $x$, written as a vector, let $Q_M(x)=x^\top WMx$, where the diagonal matrix $W$ accounts for the mirror boundary. With $v$ and $y$ fixed, consider
\begin{equation}
\min_z\;\bigl[Q_{I-G}(z-y)+Q_G(z-v)\bigr].
\label{eq:objective}
\end{equation}
The first term asks for the detail of $y$ and the second for the base of $v$. We use a Gaussian with 33 samples per axis at $\sigma=4$ pixels and mirror extension without repeating the boundary pixel. The diagonal entries of $W$ are products of one-dimensional weights, with half weight at the endpoints of each axis. This gives weight 1 in the interior, $1/2$ on edges, and $1/4$ at corners. Since $WG=G^\top W$, the derivative of (\ref{eq:objective}) is $2W[(I-G)(z-y)+G(z-v)]$ and the Hessian is $2W$, which is positive definite. The unique solution is therefore (\ref{eq:fuse}). Averaging the first term over $y=v$ and $y=n$ gives the same solution as the plain mean $y=(v+n)/2$.

Truncation at 16 pixels produces a small negative spectral tail. The minimum eigenvalues on the 540- and 720-pixel axes are approximately $-2.354\times10^{-5}$ and $-2.353\times10^{-5}$. Although $Q_G$ can be negative, the objective remains strictly convex.

Let $P$ be an orthogonal projection, such as an ideal low-pass filter. For all images $z$ with $Pz=Pv$, the difference to a given image $y$ splits into two orthogonal parts,
\begin{equation}
\|z-y\|^2=\|P(v-y)\|^2+\|(I-P)(z-y)\|^2 .
\end{equation}
The first part does not depend on $z$. The second part vanishes if $(I-P)z=(I-P)y$, which gives $z=Pv+(I-P)y$. This is (\ref{eq:fuse}) with $P$ in place of $G$.

For the Gaussian, applying $G$ to (\ref{eq:fuse}) gives
\begin{equation}
G\,T(y)=Gv+G(I-G)(y-v).
\end{equation}
The response of $G(I-G)$ is bounded in magnitude by $1/4$, with the peak at half gain. The transfer function also tells how much of a smooth pattern enters the detail. A pattern with a period of 64 pixels keeps 7\% of its amplitude in the detail, one with a period of 32 pixels 27\%, and one with a period of 16 pixels 71\%.

The bound of Section~\ref{sec:leak} for a change $\delta$ whose second derivatives are at most $\beta$ follows from a Taylor expansion around a pixel. Where the filter support stays inside the image, the constant and the linear terms pass the filter unchanged, and the rest at a distance $r$ is at most $\beta r^2/2$. The mean of $r^2$ under the weights of $G$ is at most $2\sigma^2$, so $(I-G)\delta$ is at most $\beta\sigma^2$, and LaminaFuse alone passes half of it.

For the geometric error, let the two views agree up to the change $\Delta$ at the true position. After a shift by $t$, the difference of a window is $\Delta+t\,g$ to first order, and the sum of its squares is smallest at (\ref{eq:error}). For a fixed gradient this error is linear in $\Delta$, which gives (\ref{eq:mixture}), and the mean of its square is (\ref{eq:risk}). The derivative of (\ref{eq:risk}) vanishes at (\ref{eq:best}). The second derivative is $2(A+B-2C)$, which is twice the mean of $(a-b)^2$ and therefore positive unless $a=b$ at all points. Subtracting $R(0)=A$ from (\ref{eq:risk}) and dividing by $\lambda>0$ gives (\ref{eq:rule}). The bound (\ref{eq:bound}) uses the inequality of Cauchy and Schwarz, $|C|\le\sqrt{AB}$. For $C=0$ and $A>0$, the smallest error is $AB/(A+B)$. A share of zero exceeds it by $A-AB/(A+B)=A/(1+q)$, and the plain mean by $(A+B)/4-AB/(A+B)=A(q-1)^2/(4(1+q))$.

To predict whether a match is correct, suppose the residual samples are independent conditional on the gradient, with zero mean and common variance. Equation (\ref{eq:error}) gives the shift variance as the residual variance divided by $\sum g^2$. We approximate the shift by a Gaussian. Let $D_w$ be the mean squared residual in window $w$ and $T_w$ the mean product of the two views' directional gradients, each computed by a difference across one pixel. The product estimates texture shared by the views. We fit an effective sample count $K$ to allow for spatial dependence. The implemented probability is
\begin{equation}
\widehat p_w=\tfrac18+\tfrac78\,\mathrm{erf}\!\left(
\sqrt{\frac{K\max(T_w,0)}{2\max(D_w,10^{-7})}}\right).
\end{equation}
The floor of $1/8$ approximates the chance of landing within one pixel in a uniform search spanning 16 pixels. We average over windows and subtract the two shares of correct matches. The only fitted parameter is $K$. We set it once, to 2.8, with the RGB and NIR images of all groups and use it for every fusion in Section~\ref{sec:pairs}. For individual pairs in Fig.~\ref{fig:gain}(a) we fit it on the other recordings, which gives values from 3.4 to 4.8. For values from 1.4 to 23, the prediction explains 58 to 71\% of the variance between night pairs. The RGB disparity variant retains LiDAR sample locations and estimates the PixelNIR vertical offset from detail correlations in both bands.

Let $s'$ and $\ell'$ denote directional derivatives of texture and lamp pattern. Write $E_s=\sum (s')^2$, $E_l=\sum (\ell')^2$, and $H=\sum s'\ell'$. With $g=s'+\ell'$ and $\Delta=u\ell'$, (\ref{eq:error}) gives $t=-u(E_l+H)/(E_s+E_l+2H)$. Equation (\ref{eq:lamp}) follows when $H=0$. For translational parallax and nonzero motion, the ratio of estimated to true depth then equals $u/(u+t)=1+E_l/E_s$.

\section{LiDAR Projection and Depth Scoring on PixelNIR}
\label{app:lidar}
In the released calibration of PixelNIR, the LiDAR points are displaced against the images by about 16 pixels to the right and 10 pixels down. A rotation of 0.71$^\circ$ about the horizontal and $-$1.10$^\circ$ about the vertical axis of the camera removes the displacement. The rotation is about 1.3$^\circ$ in total. We found it with the depth jumps of the raw LiDAR scan lines, which have to meet brightness edges of the image. After the rotation, the edge strength at the jumps is 1.60 times that of a random position, and 0.98 times before.

Two further checks agree. Complete disparity maps of eight recordings fit the LiDAR best after nearly the same displacement, which is the same at all distances. Finally, scale-invariant feature transform (SIFT)~\cite{sift} matches between left and right should follow one line between disparity and inverse LiDAR depth. With a rotation that was chosen on daytime recordings only, the share of night matches within half a pixel of this line rises from 36 to 49\%.

For the main evaluation we fit $z=120.076/(d+1.975)$ to SIFT and LiDAR correspondences in the four night recordings, where the disparity $d$ is in pixels and the depth $z$ in meters. Of the 163 frames with usable matches, 103 also occur in the evaluation. We therefore repeated the fit without them, which gives $z=121.386/(d+2.075)$. With this conversion, the mean AbsRel of every input changes by at most 0.1 percentage points on both sets, and so does the reduction of every fusion network. The mean reduction is again 8.1\% on Night and 14.7 instead of 14.8\% on Unequal.

We stored the stereo networks' depth estimates at the LiDAR positions of the released projection. We invert the original depth conversion given below to recover disparities, then interpolate them at the corrected positions on a Delaunay triangulation. We apply the new depth conversion after interpolation. All three vertices must lie within 15 pixels of the corrected position and have a finite prediction. This covers 80\% of the corrected points on Night and 84\% on Unequal. A comparison with complete depth maps on 927 images gives nearly the same error, 12.73 and 12.79\%. The points left out lie mostly at depth edges. On one night, grading them as well raises the errors of all tested methods by 1.2 to 2.2 percentage points. Points without a valid disparity are left out on PixelNIR. If the conversion is fitted without the recording being scored, and if only the points that all methods share are used or points without a valid disparity count as 80~m, all reductions against the inputs and all ten fusion networks change by less than 0.4 percentage points. The brightness difference that defines the Unequal set was measured with the released calibration, and 319 of its 324 pairs also pass the threshold with the corrected one. The LiDAR points of MS2 show no such displacement.

Table~\ref{tab:pose} compares three calibrations. The rows marked \emph{released} use the released LiDAR projection and the conversion $z=0.937 f_x B_{\rm cam}/(d+2.77)$, which we fitted to SIFT matches under this projection. Here $f_x$ is the released focal length in pixels and $B_{\rm cam}$ the baseline in meters. The rows marked \emph{corrected} show the main evaluation. The rows marked \emph{daytime} take both corrections from four separate daytime recordings, with a rotation of 0.55$^\circ$ and $-$1.45$^\circ$ about the two axes and the conversion $z=120.2/(d+1.78)$. In the released and daytime rows, missing predictions count as 80~m, so the absolute errors also reflect which points are graded.

With the released calibration, all errors are 3.3 to 5.5 percentage points higher than with the corrected one, and with the daytime calibration they are 0.7 to 1.7 points higher. The order of the 23 inputs stays nearly the same, with a rank correlation of 0.99 to 1.00 against the corrected calibration. LaminaFuse alone has a lower error than both inputs and all fusion networks before LaminaFuse in all three cases. LaminaFuse lowers the paired error of every fusion network in every case, by 3.8 to 11.2\% on Night and by 7.7 to 17.7\% on Unequal. The mean paired reductions on Night and Unequal are 7.4\% [6.3, 8.5] and 12.8\% [9.5, 17.7] with the released calibration, 8.1\% [6.9, 9.2] and 14.8\% [10.7, 20.7] with the corrected one, and 7.4\% [6.2, 8.5] and 14.3\% [10.5, 20.0] with the daytime one.

\section{Registration of MS2}
\label{app:warp}
\begin{table*}[t]
\centering
\caption{Values of Fig.~\ref{fig:paired}. The columns before and after give the paired change of AbsRel in \% against the better input of the set (NIR on Night, RGB on the others), and positive values mean a higher error than this input. The third column gives the paired reduction by LaminaFuse with its 95\% interval.}
\label{tab:fix}
\celltable\setlength{\cw}{27pt}\setlength{\cx}{74pt}
\begin{tabular}{@{}l@{\hskip 6pt}cc@{\hskip 4pt}c@{\gb}cc@{\hskip 4pt}c@{\gb}cc@{\hskip 4pt}c@{}}
\toprule
& \multicolumn{3}{c@{\gb}}{Night} & \multicolumn{3}{c@{\gb}}{Unequal} & \multicolumn{3}{c@{}}{MS2}\\
\cmidrule(r{9pt}){2-4}\cmidrule(r{9pt}){5-7}\cmidrule{8-10}
Fusion network & before & after & reduction & before & after & reduction & before & after & reduction\\
\midrule
\meth{CDDFuse}{CVPR 2023} & +3.5 & $-$6.0 & \cel[\cx]{b1}{9.2 \iv{[7.9, 10.6]}} & +18.2 & +1.6 & \cel[\cx]{b2}{14.1 \iv{[9.9, 20.1]}} & +8.7 & $-$2.4 & \cel[\cx]{b2}{10.2 \iv{[9.1, 11.2]}}\\
\meth{EMMA}{CVPR 2024} & +1.3 & $-$6.2 & \cel[\cx]{b1}{7.5 \iv{[6.2, 8.8]}} & +12.1 & $-$0.8 & \cel[\cx]{b2}{11.5 \iv{[7.2, 17.6]}} & +5.3 & $-$3.5 & \cel[\cx]{b1}{8.3 \iv{[7.3, 9.3]}}\\
\meth{CS2Fusion}{Inf. Fusion 2024} & +5.0 & $-$3.8 & \cel[\cx]{b1}{8.4 \iv{[6.8, 10.0]}} & +24.8 & +4.8 & \cel[\cx]{b2}{16.0 \iv{[11.7, 22.0]}} & +30.3 & +3.9 & \cel[\cx]{b2}{20.3 \iv{[18.8, 21.8]}}\\
\meth{SAGE}{CVPR 2025} & +9.3 & +4.6 & \cel[\cx]{b1}{4.3 \iv{[2.8, 5.9]}} & +27.3 & +8.1 & \cel[\cx]{b2}{15.1 \iv{[10.3, 21.9]}} & +20.4 & +16.6 & \cel[\cx]{b1}{3.1 \iv{[1.5, 4.8]}}\\
\meth{DCEvo}{CVPR 2025} & +3.3 & $-$6.6 & \cel[\cx]{b1}{9.6 \iv{[8.0, 11.2]}} & +18.9 & 0.0 & \cel[\cx]{b2}{15.8 \iv{[11.4, 22.3]}} & +11.6 & $-$2.1 & \cel[\cx]{b2}{12.3 \iv{[11.1, 13.5]}}\\
\meth{PixelNIR}{CVPR 2025} & +0.7 & $-$6.0 & \cel[\cx]{b1}{6.7 \iv{[5.4, 7.9]}} & +18.1 & +1.3 & \cel[\cx]{b2}{14.2 \iv{[10.2, 19.7]}} & +22.2 & +1.3 & \cel[\cx]{b2}{17.1 \iv{[15.8, 18.4]}}\\
\meth{GIFNet}{CVPR 2025} & +0.5 & $-$4.8 & \cel[\cx]{b1}{5.3 \iv{[4.3, 6.2]}} & +9.1 & $-$0.7 & \cel[\cx]{b1}{9.0 \iv{[5.9, 13.3]}} & +2.5 & +0.1 & \cel[\cx]{n0}{2.3 \iv{[1.7, 3.0]}}\\
\meth{LUT-Fuse}{ICCV 2025} & +6.8 & $-$3.4 & \cel[\cx]{b1}{9.5 \iv{[7.8, 11.2]}} & +25.9 & +4.2 & \cel[\cx]{b2}{17.2 \iv{[12.3, 24.1]}} & +38.6 & +4.7 & \cel[\cx]{b2}{24.5 \iv{[23.1, 25.8]}}\\
\meth{ISFuse}{CVPR 2026} & +10.0 & 0.0 & \cel[\cx]{b1}{9.1 \iv{[8.3, 9.9]}} & +30.0 & +7.9 & \cel[\cx]{b2}{17.1 \iv{[13.1, 22.5]}} & +12.9 & +1.1 & \cel[\cx]{b2}{10.4 \iv{[9.4, 11.4]}}\\
\meth{CLDyN}{CVPR 2026} & +5.9 & $-$5.9 & \cel[\cx]{b2}{11.2 \iv{[9.6, 12.8]}} & +21.9 & +0.3 & \cel[\cx]{b2}{17.7 \iv{[12.6, 24.6]}} & +16.1 & $-$2.2 & \cel[\cx]{b2}{15.7 \iv{[14.3, 17.0]}}\\
\bottomrule
\end{tabular}
\keyb{error lower after LaminaFuse by}{higher by}
\end{table*}
\begin{table*}[t]
\centering
\caption{Further measures for the inputs, the fusion networks before LaminaFuse, and LaminaFuse alone, averaged over the stereo networks. RMSE is in m and $\delta_1$ in \%, with the best values in bold. The third column in each group gives the paired reduction of AbsRel by LaminaFuse alone against the input of the row, in \% with its 95\% interval.}
\label{tab:measures}
\celltable\setlength{\cx}{74pt}
\begin{tabular}{@{}l@{\hskip 6pt}c@{\hskip 7pt}c@{\hskip 5pt}c@{\hskip 12pt}c@{\hskip 7pt}c@{\hskip 5pt}c@{\hskip 12pt}c@{\hskip 7pt}c@{\hskip 5pt}c@{}}
\toprule
& \multicolumn{3}{c@{\hskip 12pt}}{Night} & \multicolumn{3}{c@{\hskip 12pt}}{Unequal} & \multicolumn{3}{c@{}}{MS2}\\
\cmidrule(r{11pt}){2-4}\cmidrule(r{11pt}){5-7}\cmidrule{8-10}
Input to stereo & RMSE & $\delta_1$ & reduction & RMSE & $\delta_1$ & reduction & RMSE & $\delta_1$ & reduction\\
\midrule
RGB & 2.82 & 86.70 & \cel[\cx]{b2}{24.4 \iv{[18.7, 29.8]}} & 3.20 & 79.49 & \cel[\cx]{b1}{6.5 \iv{[0.0, 14.1]}} & 7.05 & 77.96 & \cel[\cx]{n0}{1.4 \iv{[0.8, 2.1]}}\\
NIR & 2.43 & 89.73 & \cel[\cx]{b1}{6.5 \iv{[4.5, 8.7]}} & 3.86 & 68.88 & \cel[\cx]{b3}{30.8 \iv{[26.0, 35.5]}} & \textbf{6.65} & 76.82 & \cel[\cx]{b1}{7.2 \iv{[5.4, 9.0]}}\\
\addlinespace[2.5pt]
\meth{CDDFuse}{CVPR 2023} & 2.51 & 89.44 & \cel[\cx]{b1}{9.7 \iv{[8.0, 11.3]}} & 3.53 & 72.75 & \cel[\cx]{b2}{20.9 \iv{[15.3, 28.4]}} & 7.24 & 74.16 & \cel[\cx]{b1}{9.3 \iv{[8.0, 10.6]}}\\
\meth{EMMA}{CVPR 2024} & 2.49 & 89.98 & \cel[\cx]{b1}{7.7 \iv{[6.2, 9.1]}} & 3.39 & 74.77 & \cel[\cx]{b2}{16.6 \iv{[11.2, 24.0]}} & 6.84 & 75.69 & \cel[\cx]{b1}{6.4 \iv{[5.1, 7.7]}}\\
\meth{CS2Fusion}{Inf. Fusion 2024} & 2.56 & 89.10 & \cel[\cx]{b2}{10.9 \iv{[8.8, 13.4]}} & 3.71 & 70.84 & \cel[\cx]{b3}{25.1 \iv{[18.9, 33.5]}} & 8.75 & 65.87 & \cel[\cx]{b2}{24.4 \iv{[22.7, 26.0]}}\\
\meth{SAGE}{CVPR 2025} & 2.71 & 88.63 & \cel[\cx]{b2}{14.5 \iv{[12.6, 16.4]}} & 3.79 & 70.62 & \cel[\cx]{b3}{26.6 \iv{[19.6, 36.2]}} & 7.97 & 69.51 & \cel[\cx]{b2}{18.1 \iv{[16.7, 19.6]}}\\
\meth{DCEvo}{CVPR 2025} & 2.50 & 89.49 & \cel[\cx]{b1}{9.4 \iv{[7.5, 11.4]}} & 3.55 & 72.54 & \cel[\cx]{b2}{21.3 \iv{[15.4, 29.3]}} & 7.46 & 72.76 & \cel[\cx]{b2}{11.7 \iv{[10.3, 13.1]}}\\
\meth{PixelNIR}{CVPR 2025} & 2.38 & 89.62 & \cel[\cx]{b1}{7.1 \iv{[5.4, 8.8]}} & 3.54 & 72.29 & \cel[\cx]{b2}{20.8 \iv{[15.4, 27.9]}} & 7.91 & 69.58 & \cel[\cx]{b2}{19.3 \iv{[17.7, 21.0]}}\\
\meth{GIFNet}{CVPR 2025} & 2.46 & 89.96 & \cel[\cx]{b1}{6.9 \iv{[5.8, 8.1]}} & 3.32 & 75.51 & \cel[\cx]{b2}{14.3 \iv{[10.9, 19.0]}} & 6.88 & 77.68 & \cel[\cx]{b1}{3.8 \iv{[2.9, 4.7]}}\\
\meth{LUT-Fuse}{ICCV 2025} & 2.57 & 88.81 & \cel[\cx]{b2}{12.4 \iv{[10.4, 14.5]}} & 3.69 & 70.35 & \cel[\cx]{b3}{25.7 \iv{[19.3, 34.4]}} & 9.27 & 62.93 & \cel[\cx]{b3}{28.9 \iv{[27.3, 30.5]}}\\
\meth{ISFuse}{CVPR 2026} & 2.67 & 88.37 & \cel[\cx]{b2}{15.0 \iv{[13.7, 16.5]}} & 3.88 & 69.32 & \cel[\cx]{b3}{28.1 \iv{[22.8, 35.5]}} & 7.48 & 71.96 & \cel[\cx]{b2}{12.7 \iv{[11.4, 14.1]}}\\
\meth{CLDyN}{CVPR 2026} & 2.53 & 88.83 & \cel[\cx]{b2}{11.7 \iv{[9.8, 13.7]}} & 3.63 & 71.10 & \cel[\cx]{b2}{23.3 \iv{[17.3, 31.4]}} & 7.74 & 70.88 & \cel[\cx]{b2}{15.1 \iv{[13.6, 16.6]}}\\
\addlinespace[2.5pt]
Plain mean & 2.35 & 90.97 & \cel[\cx]{n0}{1.6 \iv{[0.7, 2.5]}} & 3.11 & 78.23 & \cel[\cx]{b1}{6.9 \iv{[4.8, 9.6]}} & 6.74 & 77.74 & \cel[\cx]{n0}{1.2 \iv{[0.4, 1.9]}}\\
LaminaFuse alone & \textbf{2.29} & \textbf{91.12} &  & \textbf{3.02} & \textbf{80.08} &  & 6.77 & \textbf{78.22} & \\
\bottomrule
\end{tabular}
\keyb{error of LaminaFuse alone lower by}{higher by}
\end{table*}
\begin{table*}[t]
\centering
\caption{AbsRel in \% for each stereo network, before and after LaminaFuse. The better input of each row is underlined, and the lowest error is bold. Colors show the change of the mean error.}
\label{tab:nets}
\celltable\setlength{\cw}{16.2pt}\newcommand{\gc}{\hskip 2.1pt}
\begin{tabular}{@{}l@{\hskip 3pt}c@{\hskip 3.5pt}c@{\hskip 4pt}cc@{\gc}cc@{\gc}cc@{\gc}cc@{\gc}cc@{\gc}cc@{\gc}cc@{\gc}cc@{\gc}cc@{\gc}cc@{\gc}c@{}}
\toprule
& & & \multicolumn{2}{c@{\gc}}{CDDFuse} & \multicolumn{2}{c@{\gc}}{EMMA} & \multicolumn{2}{c@{\gc}}{CS2Fusion} & \multicolumn{2}{c@{\gc}}{SAGE} & \multicolumn{2}{c@{\gc}}{DCEvo} & \multicolumn{2}{c@{\gc}}{PixelNIR} & \multicolumn{2}{c@{\gc}}{GIFNet} & \multicolumn{2}{c@{\gc}}{LUT-Fuse} & \multicolumn{2}{c@{\gc}}{ISFuse} & \multicolumn{2}{c@{\gc}}{CLDyN} & \iv{Lamina-}\\[-1.5pt]
& & & \multicolumn{2}{c@{\gc}}{\iv{CVPR 2023}} & \multicolumn{2}{c@{\gc}}{\iv{CVPR 2024}} & \multicolumn{2}{c@{\gc}}{\iv{Inf. Fus. 2024}} & \multicolumn{2}{c@{\gc}}{\iv{CVPR 2025}} & \multicolumn{2}{c@{\gc}}{\iv{CVPR 2025}} & \multicolumn{2}{c@{\gc}}{\iv{CVPR 2025}} & \multicolumn{2}{c@{\gc}}{\iv{CVPR 2025}} & \multicolumn{2}{c@{\gc}}{\iv{ICCV 2025}} & \multicolumn{2}{c@{\gc}}{\iv{CVPR 2026}} & \multicolumn{2}{c@{\gc}}{\iv{CVPR 2026}} & \iv{Fuse}\\
\cmidrule(r{3pt}){4-5}\cmidrule(r{3pt}){6-7}\cmidrule(r{3pt}){8-9}\cmidrule(r{3pt}){10-11}\cmidrule(r{3pt}){12-13}\cmidrule(r{3pt}){14-15}\cmidrule(r{3pt}){16-17}\cmidrule(r{3pt}){18-19}\cmidrule(r{3pt}){20-21}\cmidrule(r{3pt}){22-23}
Stereo network & \iv{RGB} & \iv{NIR} & \iv{before} & \iv{after} & \iv{before} & \iv{after} & \iv{before} & \iv{after} & \iv{before} & \iv{after} & \iv{before} & \iv{after} & \iv{before} & \iv{after} & \iv{before} & \iv{after} & \iv{before} & \iv{after} & \iv{before} & \iv{after} & \iv{before} & \iv{after} & \iv{alone}\\
\midrule
\multicolumn{24}{@{}l}{Night}\\
\hspace{3pt}\meth{RAFT-Stereo}{3DV 2021} & 13.3 & \underline{11.2} & 11.4 & \cel{b2}{10.0} & 10.7 & \cel{b1}{9.8} & 11.4 & \cel{b2}{10.0} & 11.5 & \cel{b2}{10.1} & 11.4 & \cel{b2}{9.7} & 10.9 & \cel{b1}{9.9} & 10.6 & \cel{b1}{10.0} & 11.5 & \cel{b2}{9.9} & 12.7 & \cel{b2}{10.7} & 12.3 & \cel{b2}{9.8} & \textbf{9.4}\\
\hspace{3pt}\meth{IGEV++}{TPAMI 2025} & 20.5 & \underline{17.6} & 18.3 & \cel{b3}{11.7} & 16.5 & \cel{b3}{\textbf{11.6}} & 19.4 & \cel{b3}{12.3} & 17.8 & \cel{b3}{13.3} & 18.7 & \cel{b3}{11.8} & 16.8 & \cel{b3}{12.0} & 13.8 & \cel{b2}{12.2} & 20.5 & \cel{b3}{12.7} & 17.4 & \cel{b3}{12.6} & 18.3 & \cel{b3}{12.0} & 12.0\\
\hspace{3pt}\meth{FoundationStereo}{CVPR 2025} & 10.6 & \underline{9.2} & 9.6 & \cel{b1}{8.9} & 9.6 & \cel{b1}{8.9} & 9.9 & \cel{b1}{9.3} & 9.9 & \cel{n0}{10.1} & 9.6 & \cel{b1}{8.8} & 9.3 & \cel{b1}{8.7} & 9.5 & \cel{b1}{8.9} & 10.0 & \cel{b1}{9.2} & 9.6 & \cel{b1}{9.1} & 9.7 & \cel{b1}{8.9} & \textbf{8.5}\\
\hspace{3pt}\meth{Fast-Found.Stereo}{CVPR 2026} & 13.7 & \underline{10.1} & 9.9 & \cel{b1}{9.4} & 10.0 & \cel{b1}{9.3} & 10.5 & \cel{b1}{10.0} & 10.8 & \cel{n0}{10.5} & 9.8 & \cel{b1}{9.2} & 9.6 & \cel{b1}{\textbf{8.8}} & 10.0 & \cel{b1}{9.4} & 10.3 & \cel{b1}{9.6} & 11.1 & \cel{b1}{10.2} & 10.1 & \cel{b1}{9.1} & 8.9\\
\hspace{3pt}\meth{Lite Any Stereo}{CVPR 2026} & 11.1 & \underline{9.1} & 9.8 & \cel{b1}{9.3} & 10.0 & \cel{b1}{9.3} & 10.1 & \cel{b1}{9.7} & 12.2 & \cel{b1}{11.8} & 9.6 & \cel{b1}{9.1} & 9.2 & \cel{b1}{\textbf{8.9}} & 9.9 & \cel{b1}{9.4} & 10.2 & \cel{b1}{9.5} & 11.3 & \cel{b1}{10.7} & 9.8 & \cel{b1}{9.1} & 9.3\\
\addlinespace[2.5pt]
\multicolumn{24}{@{}l}{Unequal}\\
\hspace{3pt}\meth{RAFT-Stereo}{3DV 2021} & \underline{24.7} & 36.9 & 33.6 & \cel{b2}{26.6} & 30.2 & \cel{b2}{25.8} & 34.7 & \cel{b2}{26.1} & 35.3 & \cel{b3}{25.2} & 34.4 & \cel{b3}{25.7} & 31.3 & \cel{b2}{26.0} & 29.5 & \cel{b2}{26.0} & 34.5 & \cel{b3}{25.2} & 39.9 & \cel{b3}{28.1} & 36.9 & \cel{b3}{25.1} & \textbf{22.8}\\
\hspace{3pt}\meth{IGEV++}{TPAMI 2025} & \underline{32.6} & 66.4 & 43.7 & \cel{b3}{29.1} & 41.7 & \cel{b3}{\textbf{28.8}} & 49.6 & \cel{b3}{30.6} & 50.1 & \cel{b3}{30.8} & 44.3 & \cel{b3}{29.2} & 43.7 & \cel{b3}{29.6} & 35.5 & \cel{b2}{29.5} & 51.3 & \cel{b3}{31.4} & 46.2 & \cel{b3}{32.3} & 43.8 & \cel{b3}{29.8} & 29.1\\
\hspace{3pt}\meth{FoundationStereo}{CVPR 2025} & 21.8 & \underline{19.1} & 21.5 & \cel{b1}{19.7} & 20.6 & \cel{b1}{19.6} & 22.3 & \cel{b1}{21.2} & 21.5 & \cel{r1}{22.3} & 21.3 & \cel{b2}{19.1} & 19.8 & \cel{b2}{\textbf{17.3}} & 20.5 & \cel{b1}{19.1} & 23.4 & \cel{b2}{20.7} & 21.4 & \cel{b1}{19.8} & 21.5 & \cel{b1}{19.7} & 17.4\\
\hspace{3pt}\meth{Fast-Found.Stereo}{CVPR 2026} & \underline{23.2} & 25.1 & 21.8 & \cel{b1}{20.5} & 22.6 & \cel{b1}{20.7} & 24.5 & \cel{b2}{20.4} & 24.2 & \cel{b2}{21.5} & 22.5 & \cel{b2}{20.1} & 19.4 & \cel{b2}{\textbf{17.2}} & 21.7 & \cel{b1}{19.9} & 24.3 & \cel{b2}{20.1} & 24.4 & \cel{b2}{20.4} & 22.4 & \cel{b2}{19.5} & 17.7\\
\hspace{3pt}\meth{Lite Any Stereo}{CVPR 2026} & 22.7 & \underline{19.9} & 21.0 & \cel{b1}{20.2} & 21.2 & \cel{b1}{20.4} & 21.7 & \cel{b1}{21.0} & 23.9 & \cel{b1}{22.6} & 20.5 & \cel{n0}{19.9} & 19.6 & \cel{b1}{\textbf{18.8}} & 20.6 & \cel{b1}{19.7} & 21.7 & \cel{b1}{20.1} & 23.4 & \cel{b1}{22.5} & 20.8 & \cel{b1}{19.8} & 19.4\\
\addlinespace[2.5pt]
\multicolumn{24}{@{}l}{MS2}\\
\hspace{3pt}\meth{IGEV++}{TPAMI 2025} & \underline{\textbf{19.6}} & 23.3 & 22.9 & \cel{b1}{21.2} & 23.7 & \cel{b1}{21.4} & 28.5 & \cel{b2}{22.3} & 26.6 & \cel{b2}{22.0} & 22.5 & \cel{n0}{21.9} & 33.7 & \cel{b3}{23.3} & 23.4 & \cel{b1}{22.6} & 29.0 & \cel{b2}{22.9} & 21.9 & \cel{n0}{21.4} & 25.2 & \cel{b2}{22.1} & 19.9\\
\hspace{3pt}\meth{FoundationStereo}{CVPR 2025} & \underline{16.9} & 18.3 & 22.9 & \cel{b3}{15.9} & 17.7 & \cel{b2}{15.2} & 28.2 & \cel{b2}{21.7} & 18.2 & \cel{r4}{28.8} & 24.2 & \cel{b3}{15.8} & 22.4 & \cel{b2}{18.7} & 15.5 & \cel{b1}{\textbf{15.1}} & 38.2 & \cel{b3}{21.3} & 17.1 & \cel{b1}{15.8} & 26.7 & \cel{b3}{16.4} & 17.8\\
\hspace{3pt}\meth{Fast-Found.Stereo}{CVPR 2026} & \underline{16.3} & 16.9 & 16.4 & \cel{b1}{15.5} & 17.1 & \cel{b2}{15.1} & 27.6 & \cel{b3}{15.7} & 26.5 & \cel{b3}{18.5} & 18.0 & \cel{b2}{15.4} & 21.2 & \cel{b3}{15.1} & 16.6 & \cel{n0}{16.2} & 24.4 & \cel{b3}{15.9} & 23.9 & \cel{b3}{15.8} & 18.2 & \cel{b2}{\textbf{15.0}} & 15.1\\
\hspace{3pt}\meth{Lite Any Stereo}{CVPR 2026} & \underline{14.9} & 16.5 & 15.2 & \cel{b1}{\textbf{14.4}} & 15.4 & \cel{b1}{\textbf{14.4}} & 16.0 & \cel{b1}{14.8} & 16.4 & \cel{n0}{15.9} & 15.5 & \cel{b1}{\textbf{14.4}} & 15.5 & \cel{b1}{\textbf{14.4}} & 15.3 & \cel{b1}{14.9} & 15.9 & \cel{b1}{14.7} & 16.4 & \cel{n0}{16.4} & 15.5 & \cel{b1}{\textbf{14.4}} & \textbf{14.4}\\
\bottomrule
\end{tabular}
\keyd{error lower after LaminaFuse by}{higher by}
\end{table*}
RGB and NIR come from separate cameras in MS2, so we warp the NIR image into the RGB views with the depth that IGEV++ computes from RGB. Two properties of this procedure could favor RGB. Pixels without an NIR sample take the value of RGB, and an error of the RGB depth displaces the NIR image.

Of the LiDAR points, 99.9\% have an NIR sample in both views, and the mean errors of all methods change by less than 0.01 percentage points when the other points are left out. The displacement is small as well, since the two rigs are mounted a few centimeters apart. An error of the RGB depth moves the NIR sample by 0.21 pixels at the median and by less than 0.8 pixels for 90\% of the points. At the 58\% of the points at which the RGB depth is off by more than 10\%, LaminaFuse still lowers the error by 11.1\% [10.2, 12.1] on average over the seven fusion networks for which we ran this test (CDDFuse, EMMA, CS2Fusion, SAGE, DCEvo, PixelNIR, and LUT-Fuse). These points are defined by a failure of RGB, so this selection works against the RGB base.

A larger misalignment comes from the time between the two images and from the released calibration. The car moves during these 32~ms, and about two pixels remain even when it stands. In 96 of the pairs, the total shift between the bands is 3.2 pixels at the median. It is nearly the same in the left and the right view, and all fusion methods receive the same pairs.

IGEV++ takes part twice on MS2. It provides the depth for the warping, and it is one of the four stereo networks that are graded. We therefore repeat the comparisons without it. We also resample the six drives as a whole, which gives wider intervals than single pairs do. LaminaFuse then lowers the error of the ten fusion networks by 13.9\% [11.8, 16.4] on average, compared with 12.7\% [10.4, 15.2] with all four stereo networks, and nine of the ten improve on each of the six drives. For SAGE, the reduction with all four stereo networks is 3.1\% [$-$0.4, 7.0], and without IGEV++ 0.6\% [$-$3.0, 4.8]. LaminaFuse alone has a 1.4\% [$-$0.1, 2.6] lower error than RGB with all four stereo networks and a 2.3\% [0.5, 3.6] lower one without IGEV++. Without IGEV++, a share of 25\% of NIR in the base has a 1.1\% [0.8, 1.4] lower error than a share of zero, and the plain mean has the same error as zero.

The color of RGB matters as well, since the color step fades it in dark areas. With the recorded colors of all 576 pairs, the error of Lite Any Stereo is 1.2\% [0.1, 2.5] lower. LaminaFuse alone then has a 2.2\% [$-$0.2, 4.5] lower error than RGB, compared with 3.4\% [2.2, 4.6].

\section{Brightness of Scene Points}
\label{app:points}
Table~\ref{tab:point} gives the change of the logarithmic brightness of a scene point between two views for the night groups of Section~\ref{sec:pairs}. For large NIR brightness differences and between two robot positions, LaminaFuse alone changes less than any other image, with 13.3 compared with 23.3 for the plain mean and 27.2 to 40.7 for the ten fusion networks in the first group. After LaminaFuse, the networks come down to 14.1 to 21.0. Where both views see the same light, the plain mean is at least as stable as LaminaFuse alone. The same holds by day, with 11.0 for the plain mean and 11.5 for LaminaFuse alone in stereo pairs, and with 26.2 and 27.3 between two robot positions.

The two base changes have a small normalized inner product at night, with coefficients between 0 and 0.16. By day, the coefficient is 0.7. If the signed shifts had that same normalized cross moment, (\ref{eq:rule}) would give a threshold of about 1.4 for the plain mean. On PixelNIR the base holds only 15 to 39\% of the measured texture at night. For NIR on MS2 it holds 59\%, which makes the common-gradient approximation less plausible.

On Night alone, the reduction for the fusion networks rises from 5.0 to 10.6\% between the lowest and the highest quarter of the base change ratio. On Unequal, where 80\% of the ratios lie above three, it is 10.8\% in the lowest quarter and 15.8 to 16.6\% in the others. The fused images themselves tell more there. If the pairs are sorted by the factor by which LaminaFuse lowers the change of the scene points between the views, the reduction on Unequal rises from 9.6\% [6.5, 12.6] to 24.2\% [17.7, 31.0].

For controlled overexposure we also test the prediction of correct matches. We apply the formula of Appendix~\ref{app:proofs} to the outputs of seven fusion networks (CDDFuse, EMMA, CS2Fusion, SAGE, DCEvo, PixelNIR, and LUT-Fuse) before and after LaminaFuse, with the constant of Section~\ref{sec:pairs} and without any fit to these data. The prediction explains 56\% [51, 59] of the variance of the measured improvement over all pairs, networks, and gain settings. At a fixed setting, its rank correlation with the measured improvement is 0.80 [0.76, 0.83]. It is too low when one camera changes and too high when both do.

On real pairs without an added disturbance, the best share cannot be recovered in this way. Among five shares from 0 to 100\%, the search favors 100\% on the 64 PixelNIR pairs and on MS2, and zero on 61 pairs of Unequal, while (\ref{eq:best}) gives 6, 95, and 41\%. Occlusions and jumps to another structure can move the minimum far from the reference point, and a large error at just a few points then dominates the mean square.

One brightness offset per image pair does not remove the effect. For each base and detail component we average the log differences within each window at the reference match, then take the median across windows. We combine these offsets with the fusion weights and subtract the resulting offset at every candidate shift. Between robot positions at night the RGB base still gains 3.4 points [2.2, 4.7]. Recomputing $S_n/S_v$ and repeating the search across all six groups gives a threshold of 1.5. Spatial variation thus matters even after a global adjustment.

During the events of Section~\ref{sec:events}, brightness is not the only difference between the views. The brighter NIR camera appears to record about 5.0~ms [3.1, 7.6] later than the other one, as estimated from the image motion and the horizontal shift of NIR against RGB in 299 pairs. When the robot turns, this delay displaces the NIR image, by 0.8 pixels on average during the events and by 0.2 pixels before and after them.

The controlled overexposure of Section~\ref{sec:exposure} also reveals a limit of the base change ratio. The two saturated regions agree, and the median of $S_n/S_v$ falls from 2.5 to 0.8 with a gain of two and to almost zero with a gain of four, while LaminaFuse helps the networks more and more. The ratio measures how much the light differs between the views, and it cannot show texture that both views have lost.

\linespread{0.982}\selectfont
\section{Complete Stereo Results}
\label{app:nets}
\begin{table*}[t]
\centering
\caption{Change in the share of correct matches by LaminaFuse, in percentage points, at the points of Fig.~\ref{fig:features}. Window stands for matching with $33\times33$ windows, and the other columns match the features of two stereo networks. Blue means more correct matches after LaminaFuse, orange means fewer, and gray means that the 95\% interval includes zero.}
\label{tab:featnets}
\celltable\setlength{\cw}{40pt}
\begin{tabular}{@{}l@{\hskip 8pt}ccc@{\gb}ccc@{\gb}ccc@{}}
\toprule
& \multicolumn{3}{c@{\gb}}{Night} & \multicolumn{3}{c@{\gb}}{Unequal} & \multicolumn{3}{c@{}}{MS2}\\
\cmidrule(r{9pt}){2-4}\cmidrule(r{9pt}){5-7}\cmidrule{8-10}
& & RAFT-Stereo & IGEV++ & & RAFT-Stereo & IGEV++ & & RAFT-Stereo & IGEV++\\[-1.5pt]
Fusion network & Window & \iv{3DV 2021} & \iv{TPAMI 2025} & Window & \iv{3DV 2021} & \iv{TPAMI 2025} & Window & \iv{3DV 2021} & \iv{TPAMI 2025}\\
\midrule
\meth{CDDFuse}{CVPR 2023} & \cel{n0}{$-$3.0} & \cel{b2}{+5.0} & \cel{b1}{+3.6} & \cel{b3}{+13.7} & \cel{b1}{+4.4} & \cel{b1}{+3.1} & \cel{n0}{$-$0.3} & \cel{b1}{+4.6} & \cel{b1}{+3.0}\\
\meth{EMMA}{CVPR 2024} & \cel{n0}{$-$2.7} & \cel{b1}{+4.5} & \cel{b1}{+3.3} & \cel{b3}{+14.3} & \cel{b1}{+4.1} & \cel{b1}{+3.0} & \cel{n0}{$-$1.1} & \cel{b2}{+5.2} & \cel{b1}{+3.1}\\
\meth{CS2Fusion}{Inf. Fusion 2024} & \cel{n0}{$-$3.4} & \cel{b2}{+6.2} & \cel{b1}{+4.2} & \cel{b3}{+17.2} & \cel{b2}{+6.2} & \cel{b1}{+4.8} & \cel{n0}{$-$1.0} & \cel{b2}{+7.2} & \cel{b1}{+4.9}\\
\meth{SAGE}{CVPR 2025} & \cel{n0}{$-$3.5} & \cel{b1}{+4.5} & \cel{b1}{+3.0} & \cel{b3}{+15.1} & \cel{b2}{+5.9} & \cel{b1}{+4.5} & \cel{r1}{$-$1.4} & \cel{b2}{+6.2} & \cel{b2}{+5.2}\\
\meth{DCEvo}{CVPR 2025} & \cel{r1}{$-$4.0} & \cel{b2}{+5.6} & \cel{b1}{+3.8} & \cel{b3}{+14.9} & \cel{b2}{+5.5} & \cel{b1}{+3.9} & \cel{r1}{$-$4.6} & \cel{b2}{+5.3} & \cel{b1}{+2.8}\\
\meth{PixelNIR}{CVPR 2025} & \cel{n0}{$-$3.1} & \cel{b2}{+5.6} & \cel{b1}{+3.4} & \cel{b3}{+16.9} & \cel{b2}{+5.7} & \cel{b1}{+4.1} & \cel{r1}{$-$2.6} & \cel{b2}{+6.6} & \cel{b1}{+3.7}\\
\meth{GIFNet}{CVPR 2025} & \cel{r1}{$-$3.5} & \cel{b1}{+2.0} & \cel{b1}{+1.5} & \cel{b3}{+11.1} & \cel{b1}{+2.3} & \cel{b1}{+1.9} & \cel{r1}{$-$2.2} & \cel{b1}{+2.7} & \cel{b1}{+2.3}\\
\meth{LUT-Fuse}{ICCV 2025} & \cel{r1}{$-$3.8} & \cel{b2}{+6.0} & \cel{b1}{+4.2} & \cel{b3}{+15.9} & \cel{b2}{+6.2} & \cel{b1}{+4.4} & \cel{r1}{$-$2.7} & \cel{b2}{+7.3} & \cel{b1}{+4.9}\\
\meth{ISFuse}{CVPR 2026} & \cel{n0}{$-$0.1} & \cel{b1}{+4.6} & \cel{b1}{+3.2} & \cel{b3}{+11.9} & \cel{b2}{+5.5} & \cel{b1}{+3.5} & \cel{r1}{$-$3.2} & \cel{b1}{+3.9} & \cel{b1}{+2.5}\\
\meth{CLDyN}{CVPR 2026} & \cel{r1}{$-$4.7} & \cel{b2}{+6.7} & \cel{b1}{+4.5} & \cel{b3}{+14.5} & \cel{b2}{+6.1} & \cel{b1}{+4.7} & \cel{r1}{$-$2.9} & \cel{b2}{+7.2} & \cel{b1}{+4.6}\\
\addlinespace[2.5pt]
\meth{FCENet}{CVPR 2025} & \cel{b1}{+1.3} & \cel{b1}{+3.0} & \cel{b1}{+2.1} & \cel{b1}{+1.9} & \cel{b1}{+4.0} & \cel{b1}{+2.8} & \cel{b1}{+0.5} & \cel{b1}{+1.0} & \cel{b1}{+0.7}\\
\meth{NIR-NAFNet}{TMM 2025} & \cel{b1}{+1.9} & \cel{b3}{+14.0} & \cel{b2}{+9.7} & \cel{b2}{+5.3} & \cel{b3}{+12.4} & \cel{b2}{+8.6} & \cel{b1}{+3.6} & \cel{b2}{+9.7} & \cel{b2}{+7.3}\\
\bottomrule
\end{tabular}
\pointkeyr{5}{10}
\end{table*}

Table~\ref{tab:fix} lists the numbers of Fig.~\ref{fig:paired}. Table~\ref{tab:measures} adds RMSE and $\delta_1$ and compares LaminaFuse alone with the inputs of Table~\ref{tab:main}. LaminaFuse alone has the highest $\delta_1$ in all three sets and the lowest RMSE on Night and Unequal. On MS2 we apply all three metrics to the same output depth. An invalid disparity yields 80~m, which meets the $\delta_1$ criterion for reference depths above 64~m. The lowest RMSE on MS2 belongs to NIR, the better input for the distant points that govern this measure (Section~\ref{sec:where}).

If a difference must be at least 3\% to count, 13 combinations in Table~\ref{tab:cells} are better than both inputs before LaminaFuse and 69 afterwards, compared with 20 and 88 in Section~\ref{sec:fix}. On Night, the mean error of EMMA, PixelNIR, and GIFNet before LaminaFuse is 0.11 to 0.72 points below that of NIR. This lead comes from the tenth of the pairs on which NIR fails most severely. On the other pairs, these networks have a higher mean error than NIR. Compared with the ten fusion networks, LaminaFuse alone lowers the error by 3.8 to 28.9\%, with an interval above zero in all 30 cases. In the paired comparison with the better input, eight of the ten networks have a reliably lower error after LaminaFuse on Night and four of the ten on MS2. On Unequal, nine of the ten are level with RGB.

\begin{table}[t]
\centering
\caption{AbsRel in \% before and after LaminaFuse for the diffusion model Mask-DiFuser~\cite{maskdifuser} (TPAMI 2026) on a fixed subset of 208, 77, and 96 pairs. All rows use the same pairs. Small numbers show the paired reduction in \% as in Table~\ref{tab:main}. The better input is underlined, and the lowest error is bold.}
\label{tab:subset}
\celltable\setlength{\cw}{22pt}\setlength{\cx}{37pt}
\begin{tabular}{@{}l@{\hskip 4pt}cc@{\ga}cc@{\ga}cc@{}}
\toprule
& \multicolumn{2}{c@{\ga}}{Night} & \multicolumn{2}{c@{\ga}}{Unequal} & \multicolumn{2}{c@{}}{MS2}\\
Input & before & after & before & after & before & after\\
\midrule
RGB & \multicolumn{2}{c@{\ga}}{13.82} & \multicolumn{2}{c@{\ga}}{\underline{27.74}} & \multicolumn{2}{c@{}}{\underline{17.28}}\\
NIR & \multicolumn{2}{c@{\ga}}{\underline{10.83}} & \multicolumn{2}{c@{\ga}}{34.38} & \multicolumn{2}{c@{}}{18.79}\\
\addlinespace[2.5pt]
Mask-DiFuser & 13.42 & \chg{b2}{11.36}{10.8\%} & 29.62 & \chg{b2}{24.24}{11.8\%} & 21.67 & \chg{b2}{18.48}{12.3\%}\\
\addlinespace[2.5pt]
LaminaFuse alone & \multicolumn{2}{c@{\ga}}{\textbf{9.67}} & \multicolumn{2}{c@{\ga}}{\textbf{21.92}} & \multicolumn{2}{c@{}}{\textbf{16.92}}\\
\bottomrule
\end{tabular}
\keyb{error lower after LaminaFuse by}{higher by}
\end{table}
Table~\ref{tab:nets} lists AbsRel for each stereo network. LaminaFuse alone has a lower error than both inputs and all ten fusion networks before LaminaFuse in 11 of the 14 combinations of stereo network and set. IGEV++ and RAFT-Stereo lose most on Unequal, and they also improve most with the RGB base. The newer networks are more robust. NIR is better than RGB for all five networks on Night, and RGB is better for all four on MS2. On Unequal, FoundationStereo and Lite Any Stereo are still better with NIR than with RGB.

Averaged over the fusion networks, every stereo network improves in every set. On Night and Unequal, the reduction is largest for IGEV++ with 30.5 and 32.5\%, and it is 4.4 to 11.9\% for FoundationStereo, Fast-FoundationStereo, and Lite Any Stereo. On MS2 it lies between 5.4 and 22.3\%. The result does not depend on whether a network was made for NIR. PixelNIR was made for NIR and for the robot of the first two sets, and its error falls as well, by 6.7\% on Night, 14.2\% on Unequal, and 17.1\% on MS2.

Table~\ref{tab:featnets} resolves the test of Section~\ref{sec:features} by network. The features of both stereo networks find more correct matches after LaminaFuse in every case, by 1.5 to 7.3 points for the ten fusion networks, and every interval excludes zero. Window matching at the same points improves by 11.1 to 17.2 points on Unequal and does not improve on Night and MS2. A second sample of Night, with 98 pairs for IGEV++ and 66 for RAFT-Stereo, confirms the result for EMMA with 3.3 [2.3, 4.3] and 3.6 [2.1, 5.2] points.

The last two rows of the table show the two denoisers of Appendix~\ref{sec:denoise}. The base of FCENet is already close to that of RGB, so LaminaFuse changes less than for the fusion networks. For NIR-NAFNet, the features improve most, since LaminaFuse restores the weakened contrast of RGB. LaminaFuse lowers the stereo error of FCENet by 5.8\% [3.3, 8.1] on Unequal and that of NIR-NAFNet by 23.0\% [14.9, 29.7] on Unequal and 11.4\% [9.4, 13.3] on MS2. In the other three cases the interval includes zero.

We fuse each view separately, except that PixelNIR receives the stereo pair in one batch. We correct an output shift of 8 columns and 2 rows in its released program by symmetric cropping. The released programs of EMMA and FCENet join overlapping crops when the size of an image does not fit the network. We give them the whole image with reflected borders instead. In a test with Lite Any Stereo on 40 pairs from all three sets, the crops change the error by at most 0.6\% and the reduction by LaminaFuse by at most 0.6 percentage points. For CLDyN we use its general fusion network, without the second stage that adapts the image to one recognition task.

The diffusion model Mask-DiFuser~\cite{maskdifuser} needs 22.8~s for a stereo pair. We therefore tested it on a fixed subset of 208, 77, and 96 pairs of the three sets, listed in Table~\ref{tab:subset}. Its paired error is 10.8\% [9.9, 11.6], 11.8\% [6.2, 18.8], and 12.3\% [9.9, 14.7] lower after LaminaFuse, and the mean error falls in 12 of the 14 combinations of stereo network and set. The other two belong to FoundationStereo.

\begin{figure*}[!t]
\centering
\LFpanel[.90]{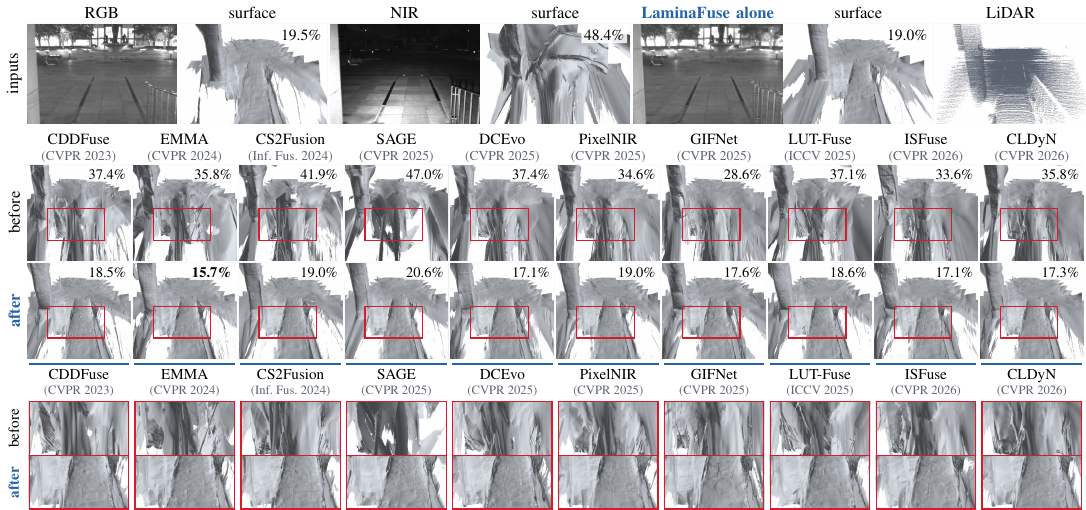}

\vspace{5pt}
\LFpanel[.90]{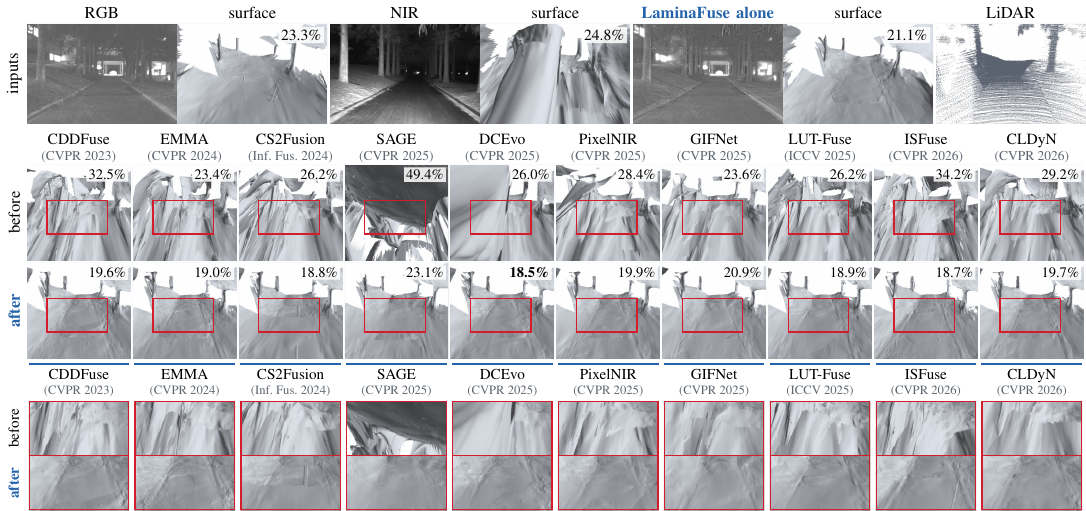}
\caption{Two more reconstructed night scenes, arranged as in Fig.~\ref{fig:recon}.}
\label{fig:scenes}
\end{figure*}
\begin{table}[t]
\centering
\caption{Local 3D maps from stereo depth on the PixelNIR nights. F-measure at 20~cm in \%, before and after LaminaFuse. Higher is better. The small number is the change in percentage points, and the highest value is bold.}
\label{tab:maps}
\celltable\setlength{\cw}{24pt}\setlength{\cx}{44pt}
\begin{tabular}{@{}l@{\hskip 5pt}cc@{\gb}cc@{}}
\toprule
& \multicolumn{2}{c@{\gb}}{Night} & \multicolumn{2}{c@{}}{Unequal}\\
\cmidrule(r{9pt}){2-3}\cmidrule{4-5}
Input to stereo & before & after & before & after\\
\midrule
RGB & \multicolumn{2}{c@{\gb}}{81.2} & \multicolumn{2}{c@{}}{\underline{73.9}}\\
NIR & \multicolumn{2}{c@{\gb}}{\underline{85.5}} & \multicolumn{2}{c@{}}{67.7}\\
\addlinespace[2.5pt]
\meth{CDDFuse}{CVPR 2023} & 85.2 & \chg{n0}{86.0}{+0.8} & 70.2 & \chg{b1}{73.1}{+2.9}\\
\meth{EMMA}{CVPR 2024} & 85.5 & \chg{n0}{86.0}{+0.5} & 71.4 & \chg{b1}{73.6}{+2.2}\\
\meth{CS2Fusion}{Inf. Fusion 2024} & 84.8 & \chg{n0}{85.6}{+0.8} & 68.9 & \chg{b1}{72.4}{+3.5}\\
\meth{SAGE}{CVPR 2025} & 84.6 & \chg{n0}{84.8}{+0.2} & 68.4 & \chg{b1}{71.7}{+3.3}\\
\meth{DCEvo}{CVPR 2025} & 85.1 & \chg{n0}{86.0}{+0.9} & 69.9 & \chg{b1}{73.6}{+3.7}\\
\meth{PixelNIR}{CVPR 2025} & 84.9 & \chg{n0}{85.5}{+0.6} & 69.0 & \chg{b1}{72.4}{+3.4}\\
\meth{GIFNet}{CVPR 2025} & 85.6 & \chg{n0}{85.9}{+0.3} & 71.9 & \chg{n0}{73.7}{+1.8}\\
\meth{LUT-Fuse}{ICCV 2025} & 84.5 & \chg{n0}{85.4}{+0.9} & 68.2 & \chg{b1}{72.2}{+4.0}\\
\meth{ISFuse}{CVPR 2026} & 84.1 & \chg{n0}{85.2}{+1.1} & 67.5 & \chg{b1}{71.6}{+4.1}\\
\meth{CLDyN}{CVPR 2026} & 84.6 & \chg{n0}{85.9}{+1.3} & 68.7 & \chg{b1}{73.4}{+4.7}\\
\addlinespace[2.5pt]
LaminaFuse alone & \multicolumn{2}{c@{\gb}}{\textbf{86.1}} & \multicolumn{2}{c@{}}{\textbf{74.9}}\\
\bottomrule
\end{tabular}
\pointkey{2}{5}{10}
\end{table}
\subsection{Other Choices of Base and Detail}
Instead of a fixed share, each pair could receive the share with the smallest (\ref{eq:risk}), estimated from Lite Any Stereo disparities at sampled points. The error is then 0.9 to 2.3\% higher than with a share of zero. A small network that was trained to choose the share changes the error by at most 0.4\% on recordings and drives that it has not seen. Even if the ground truth chose the best of the five shares for each pair, the error would fall by only 3.2 to 3.8\%.

We also tested weights of the detail that change from pixel to pixel. They follow the noise of both bands, the agreement of the two views, and a small trained network. Compared with equal weights, they lower the error by 0.9\% [0.4, 1.3] on Night and by 1.3\% [1.0, 1.7] on MS2, and they raise it by 1.3\% [0.1, 2.4] on Unequal. These differences are small, so LaminaFuse keeps the equal weights and needs no training.

Another option is to detect saturated pixels and to use RGB there. On MS2, the plain mean with RGB at the saturated pixels has a 4.2\% [3.1, 5.3] higher error than RGB alone, and the error of LaminaFuse alone is 5.4\% [4.6, 6.3] lower than that of this rule. The light of the lamp does not end at the border of a saturated area (Table~\ref{tab:where}).

The cost of keeping half of the NIR base also grows with the disturbance, as Section~\ref{sec:unknown} suggests. In the experiment of Section~\ref{sec:exposure}, we compare the mean of both bases with the RGB base, again with the detail weights of Appendix~\ref{app:nets}. The mean has a 7\% higher error at the recorded brightness. With a gain of two, four, and eight on one NIR camera, its error is 13, 40, and 55\% higher.

For the two-band stereo network of Section~\ref{sec:ff}, on the three recordings in its training list, the error with LaminaFuse alone is 37.3\% [30.6, 43.6] lower.

\subsection{How Detail Changes across Views}
\label{sec:icf}
\begin{table}[t]
\centering
\caption{Detail weights on the fixed subset of Table~\ref{tab:subset} (208, 77, and 96 pairs). ICF is our reimplementation of Li et al.~\cite{li2025}. Bold marks the lowest mean AbsRel. The lower rows give paired reductions with 95\% intervals. Positive values favor the method on the right of the arrow. We tested C only on Unequal.}
\label{tab:icf}
\celltable\setlength{\cw}{54pt}
\begin{tabular*}{\columnwidth}{@{}l@{\hskip 3pt\extracolsep{\fill}}ccc@{}}
\toprule
Mean AbsRel (\%) & Night & Unequal & MS2\\
\midrule
A\enspace ICF, adaptive & 9.75 & 22.56 & 17.64\\
B\enspace ICF, equal & 9.77 & 22.51 & 17.52\\
C\enspace LaminaFuse, adaptive & --- & \textbf{21.89} & ---\\
D\enspace LaminaFuse, equal & \textbf{9.67} & 21.92 & \textbf{16.92}\\
\midrule
Paired reduction (\%) & Night & Unequal & MS2\\
\midrule
A $\to$ B\enspace ICF weights & \cel{n0}{0.9 \iv{[0.6, 1.3]}} & \cel{n0}{0.9 \iv{[$-$0.2, 1.9]}} & \cel{n0}{0.3 \iv{[$-$0.5, 1.2]}}\\
C $\to$ D\enspace Adapted weights & --- & \cel{n0}{1.5 \iv{[0.6, 2.4]}} & ---\\
B $\to$ D\enspace Equal weights & \cel{n0}{$-$0.2 \iv{[$-$1.0, 0.7]}} & \cel{b1}{4.8 \iv{[0.9, 9.9]}} & \cel{n0}{0.9 \iv{[$-$1.4, 3.3]}}\\
A $\to$ D\enspace Full methods & \cel{n0}{0.8 \iv{[0.1, 1.4]}} & \cel{b1}{5.7 \iv{[1.6, 11.0]}} & \cel{n0}{1.2 \iv{[$-$1.3, 3.7]}}\\
\bottomrule
\end{tabular*}
\end{table}
With equal weights in ICF~\cite{li2025} (B in Table~\ref{tab:icf}), the two NIR detail layers contribute $(N-H(N))/2$ to each RGB channel. Here $H$ applies both guided filters in succession. A gain $a$ scales this contribution by $a$ if the filters are fixed. It can also change their coefficients through the local variance.

In LaminaFuse alone (D), a gain $N\mapsto aN$ with $a>0$ and no clipping changes the log output by
\[
\frac{1}{2}(I-G)\log\frac{aN+\varepsilon}{N+\varepsilon}
=\frac{1}{2}(I-G)\log\frac{N+\varepsilon/a}{N+\varepsilon}.
\]
The constant $\log a$ cancels exactly. The remainder is small for $N,aN\gg\varepsilon$ throughout the window. Dark pixels and clipping can leave a residual (Section~\ref{sec:leak}). By symmetry, $(I-G)$ also cancels linear ramps in log brightness in the image interior (Table~\ref{tab:disturb}).

We keep the ICF color output. Its weighted guided filter and guided filter use $7\times7$ and $5\times5$ windows with regularization 0.1. At each scale we apply XDoG to NIR and to each visible channel minus NIR, rescaling the difference to $[0,1]$. For the unspecified defaults we use $1+\tanh(100\min(u,0))$, where $u=G_{0.8}x-0.98G_{1.28}x$ for input $x$ and Gaussian scales in pixels.

What can change if each view chooses its own weights? For visible and NIR detail $r_i,s_i$ at one scale and channel in view $i$, let $h_i=w_i r_i+(1-w_i)s_i$. With $\Delta$ for left minus right and bars for means across views,
\[
\Delta h=\bar w\,\Delta r+(1-\bar w)\,\Delta s
  +\underbrace{\Delta w\,(\bar r-\bar s)}_{Q}.
\]
The term $Q$ can reinforce or offset the others. At LiDAR correspondences from 2 to 40~m it raises the mean squared detail difference by 19.1\% on Unequal and 18.4\% on 192 Night pairs within 0.25 stops. We expand before bilinear interpolation and sum both scales before squaring. Adding the RGB base leaves a 0.3\% increase on Unequal before clipping.

Any shared weight removes $Q$. Setting $w_i=1/2$ (A to B) also fixes $\bar w$. On Unequal this raises the share of correct window matches by 0.44 percentage points [0.18, 0.75] (Section~\ref{sec:features}, using $\log(\max_k C_k+\varepsilon)$) and lowers paired depth error by 0.9\% [$-$0.2, 1.9]. In C we use the first-scale ICF rule on $V$ and $N$ to weight the log details of LaminaFuse. Equal weights (D) lower paired error by 1.5\% [0.6, 2.4]. C has the lower arithmetic mean, but D has the lower geometric mean across networks on 51 of 77 pairs.

In the PixelNIR subsets, the median NIR brightness ratio (brighter view over darker) is 1.01 on Night and 1.50 on Unequal. With equal weights (B to D), the paired reductions are $-$0.2\% and 4.8\%, respectively. The larger gap on Unequal agrees with the gain response above. It measures the joint effect of fusing log brightness, using a fixed Gaussian and restoring RGB color after fusion (Section~\ref{sec:step}).

\subsection{RGB Denoised with NIR as a Guide}
\label{sec:denoise}
\begin{table}[t]
\centering
\caption{RGB denoised with NIR as a guide. Left: AbsRel in \% before and after LaminaFuse, averaged over the stereo networks. Right: share of correct matches in \% with window matching. The best values are bold.}
\label{tab:denoise}
\celltable\setlength{\cw}{23pt}
\begin{tabular}{@{}l@{\hskip 4pt}ccc@{\gb}c@{\hskip 7pt}c@{\hskip 7pt}c@{}}
\toprule
& \multicolumn{3}{c@{\gb}}{AbsRel} & \multicolumn{3}{c@{}}{Correct matches}\\
\cmidrule(r{9pt}){2-4}\cmidrule{5-7}
Input & Night & Unequal & MS2 & Night & Unequal & MS2\\
\midrule
RGB & 13.84 & 25.00 & 16.90 & 32.6 & 22.7 & 25.1\\
\addlinespace[2.5pt]
\meth{FCENet}{CVPR 2025} & 13.71 & 26.82 & 17.80 & 28.3 & 20.1 & 24.3\\
\hspace{6pt}after LaminaFuse & \cel{n0}{13.34} & \cel{b2}{23.99} & \cel{n0}{17.91} & 29.2 & 21.1 & 24.6\\
\meth{NIR-NAFNet}{TMM 2025} & 16.78 & 32.84 & 26.05 & 25.8 & 16.6 & 20.9\\
\hspace{6pt}after LaminaFuse & \cel{b1}{15.45} & \cel{b2}{24.70} & \cel{b2}{22.56} & 26.5 & 18.4 & 22.5\\
\addlinespace[2.5pt]
LaminaFuse alone & \textbf{9.62} & \textbf{21.29} & \textbf{16.83} & \textbf{41.3} & \textbf{24.6} & \textbf{25.3}\\
\bottomrule
\end{tabular}
\keyb{error lower after LaminaFuse by}{higher by}
\end{table}
\begin{figure}[t]
\centering
\LFpanel{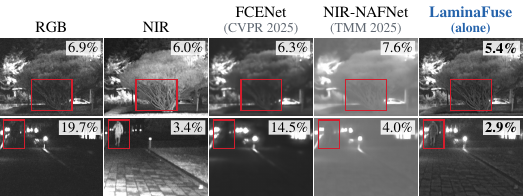}
\caption{Night crops brightened for display. Boxes mark branches (top) and a pedestrian (bottom). Numbers give whole-pair AbsRel averaged over five stereo networks, with the lowest value in bold.}
\label{fig:denoise}
\end{figure}
NIR can also serve only to clean the RGB image. We test two networks that denoise RGB with NIR as a guide. FCENet~\cite{fcenet} weights the spatial frequencies of both bands by how well they agree, and NIR-NAFNet~\cite{naid} selects features of both bands inside a restoration network. Both were trained for the noise of other cameras.

Table~\ref{tab:denoise} compares the restored color images with RGB. With FCENet, the stereo error on Night equals that of RGB in the paired comparison ($-$0.6\% [$-$3.5, 2.4]), and on Unequal and MS2 it is 8.6\% [4.9, 12.9] and 3.4\% [2.3, 4.5] higher. With NIR-NAFNet, it is 13.9 to 44.4\% higher. Window matching also finds fewer correct matches with the restored images in all three sets. Fig.~\ref{fig:denoise} shows why. The noise of RGB is gone, but the branches of the bush are blurred, and the pedestrian and the joints of the pavement, which are clear in NIR, are missing.

Both restored images have an NIR share of at most 4\% in the base. For FCENet, the fitted RGB weight in Fig.~\ref{fig:frequency} is close to one at scales of four pixels and above. LaminaFuse still helps after NIR-NAFNet, which weakens the contrast of RGB at every scale, and the restored contrast may explain this. LaminaFuse alone has a lower error than both networks in all three sets, by 4.7 to 23.9\% for FCENet and by 28.0 to 35.2\% for NIR-NAFNet.

\section{Contrast and Sparse Keypoints}
\label{app:image}
For Table~\ref{tab:image} we use luminance $0.299R+0.587G+0.114B$ and round the images to 8-bit levels for MI and SSIM. For NMI we use 256 bins and divide twice the mutual information by the sum of the two entropies for each comparison. We score the full view for all four measures. For the last column we erode the NIR validity mask with a $3\times3$ square before pooling the pixels. An output that is nearly white where NIR saturates shows hardly any texture. We pool valid pixels with $N\geq 0.98$ and $0.10<V<0.95$ and count those with $F\geq 0.95$ before color restoration. Only 0.04\% of these pixels reach the threshold with LaminaFuse alone, compared with over 95\% for CS2Fusion and SAGE.

Since LaminaFuse keeps the low brightness of RGB at night, measures that grow with the contrast of the output are lower. On MS2 this holds for the edge measure $Q^{AB/F}$, with 0.30 compared with 0.33 to 0.50 for the ten fusion networks, and for the number of SIFT matches~\cite{sift}, whose detector uses a fixed contrast threshold. On Night, LaminaFuse lowers the number of correct SIFT matches after seven of the networks (CDDFuse, EMMA, CS2Fusion, SAGE, DCEvo, PixelNIR, and LUT-Fuse) by 77\% with the usual threshold and by 14\% with a low one. The matches that remain are reliable. On MS2, LaminaFuse alone has the largest share of correct SIFT matches among all fusions.

We also test learned sparse features. With DISK~\cite{disk} and LightGlue~\cite{lightglue}, the same seven networks give 23.9\% [20.2, 26.7] fewer correct matches between the left and the right view on Night after LaminaFuse, and about the same number on Unequal (+0.7\% [$-$7.3, 35.4]).

\section{Local 3D Maps}
\label{app:maps}

To see whether the improvement in single frames survives in a map, we join the stereo depth of neighboring pairs with the LiDAR odometry. A segment has up to 8 pairs of Night (104 segments) or up to 20 pairs of one brightness event (22 segments). The map holds the stereo depth at the LiDAR points up to 10~m. The F-measure is the harmonic mean of two shares, the share of map points within 20~cm of the LiDAR scans of the segment and the share of LiDAR points in view of its cameras within 20~cm of the map. It is averaged over the stereo networks.

Table~\ref{tab:maps} confirms the results on single frames. LaminaFuse raises the F-measure of all ten fusion networks in both sets, and LaminaFuse alone has the highest value of all inputs, with 86.1\% on Night and 74.9\% on Unequal. On Night, it exceeds NIR by 0.7 points [0.2, 1.1]. On Unequal, its difference of 1.0 point [$-$1.0, 3.8] from RGB is within the uncertainty.

The cost that compares two positions of the robot (Section~\ref{sec:positions}) behaves differently in two cases. By day, when the lamp adds little, the RGB base brings no improvement, and NIR with its own base is better by 2.5 points [1.2, 3.7]. The result also depends on the cost. With normalized correlation, which ignores the mean brightness and the contrast of a window, LaminaFuse changes the share by only $-$1.9 to 1.0 points on Night and $-$0.3 to 3.4 points on Unequal.

\linespread{1}\selectfont
\section{Details of the Reconstruction}
\label{app:recon}
The scenes of Section~\ref{sec:recon} were chosen by the path of the robot and the saturation of NIR alone. We divide each recording into parts of 60 stereo time stamps and leave out those with a recording gap, more than 100$^\circ$ of turning, or less than 10~m of path. From the rest of each recording, we take the two with the largest and the two with the smallest saturated area. Figs.~\ref{fig:recon} and~\ref{fig:scenes} draw the depth of the seven reserved views as one surface, up to 14~m from the camera and seen from a new viewpoint.

We initialize the camera poses from LiDAR odometry and refine them over the full trajectory with SIFT matches in both bands and nearby LiDAR depths. To detect wrong poses, we join the stereo depth of neighboring time stamps and compare it with the depth of the single pair at the reserved views. In three scenes, joining raises the error by more than 20\%. We estimate the poses of these scenes again from SIFT matches with the depth that RAFT-Stereo computes on pairs fused by LaminaFuse with the detail weights of Appendix~\ref{app:nets} that follow the noise. Section~\ref{sec:recon} therefore leaves these scenes out, since their poses depend on the method under test. With all 16 scenes, LaminaFuse lowers the error of the ten networks by 23.3 to 43.5\%.

All methods use the same poses and triangulated initial points. Held-out images are excluded from photometric fitting. We use flat Gaussians~\cite{gs2d} with spherical harmonics of degree 3 and train for 10,000 steps with a photometric loss of $0.8\,L_1+0.2\,(1-\mathrm{SSIM})$, normal consistency, and exposure regularization. Here SSIM compares each rendering with its single training image. We scale each input to a common mean brightness over the training views of each scene. These settings, the same for all methods, were chosen on a separate scene with RGB and NIR only. The rendered depth of the held-out left views is compared with their LiDAR points away from depth edges. For the intervals we resample the seven reserved views within each scene and keep the scenes fixed.

On the separate scene, two runs with different random numbers differ by 1.3 percentage points for RGB and by 4.1 points for NIR. Over the 16 scenes, a second run changes the mean error of PixelNIR by 1.0 points before LaminaFuse and by 0.7 points after it. Both runs together give a reduction of 28.6\% [21.7, 34.8]. All other inputs have one run.

\onecolumn
\newcommand{\examplefigure}[6][5pt]{%
  \par\noindent\begin{minipage}{\textwidth}
  \centering
  \captionsetup{type=figure}
  \LFpanel[#2]{#3}\par
  \vspace{#1}
  \LFpanel[#2]{#4}\par
  \caption{#5}\label{#6}
  \end{minipage}\par}
\newcommand{\exampletext}[3][9pt]{%
  \par\vspace{#1 plus 2pt minus 2pt}\noindent
  \begin{minipage}[b]{\dimexpr(\textwidth-\columnsep)/2\relax}
    #2\par
  \end{minipage}\hfill
  \begin{minipage}[b]{\dimexpr(\textwidth-\columnsep)/2\relax}
    #3\par
  \end{minipage}\par}
\section{More Examples}
\label{app:more}
\examplefigure{.93}{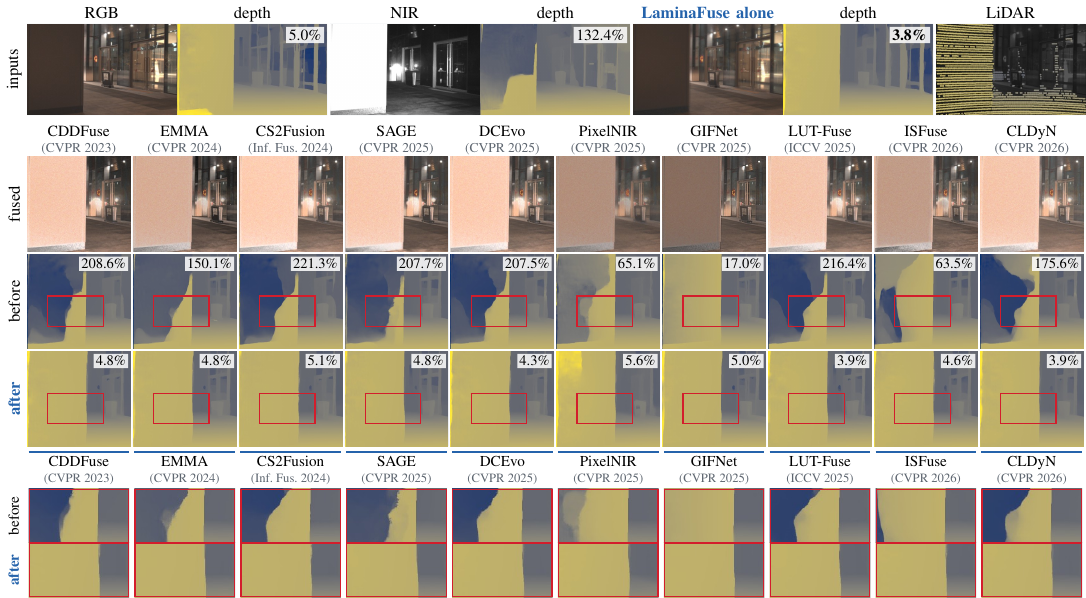}{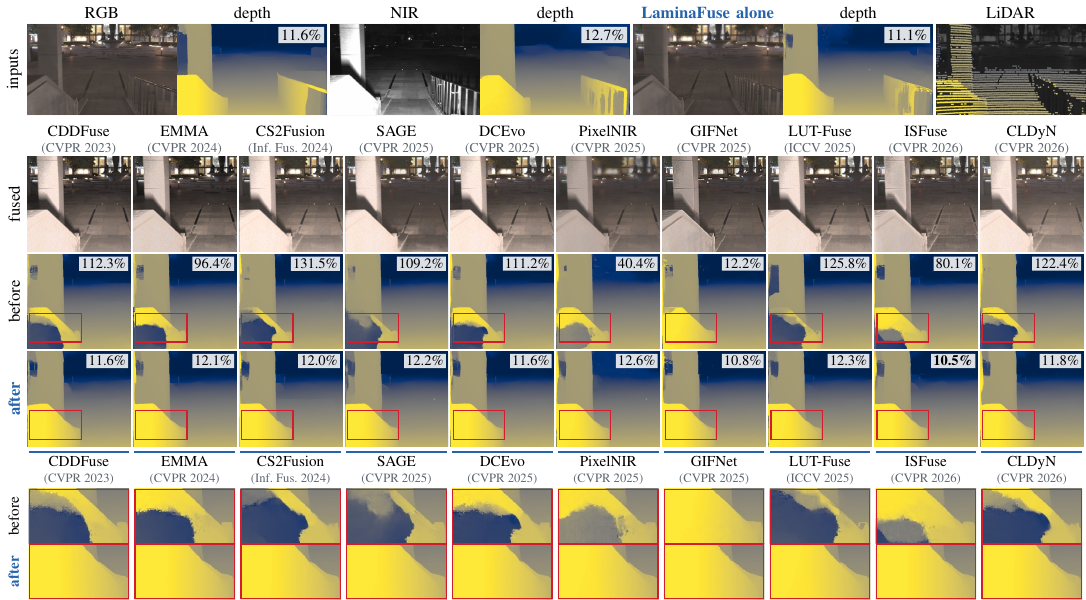}
  {Two night pairs from PixelNIR, arranged as in Fig.~\ref{fig:compare}. IGEV++~\cite{igev} (TPAMI 2025) estimates depth. Percentages give AbsRel over the full stereo pair, including regions outside the red boxes.}
  {fig:more}
\exampletext
  {In the upper pair of Fig.~\ref{fig:more}, the nearby wall appears bright in NIR. The NIR depth map places much of the wall too far away. AbsRel is 132.4\% for NIR, 5.0\% for RGB, and 3.8\% for LaminaFuse alone. All ten fusion networks have higher errors than RGB, between 17.0 and 221.3\%. After the base is replaced, their errors lie between 3.9 and 5.6\%.}
  {In the lower pair, RGB and NIR give similar errors (11.6\% and 12.7\%). Yet nine of the ten fusion networks have higher errors than both inputs. For these nine, replacing the base reduces the range of errors from 40.4--131.5\% to 10.5--12.6\%. The exception is GIFNet, whose error falls from 12.2\% to 10.8\%. LaminaFuse alone gives 11.1\%.}
\newpage
\examplefigure[11pt]{1}{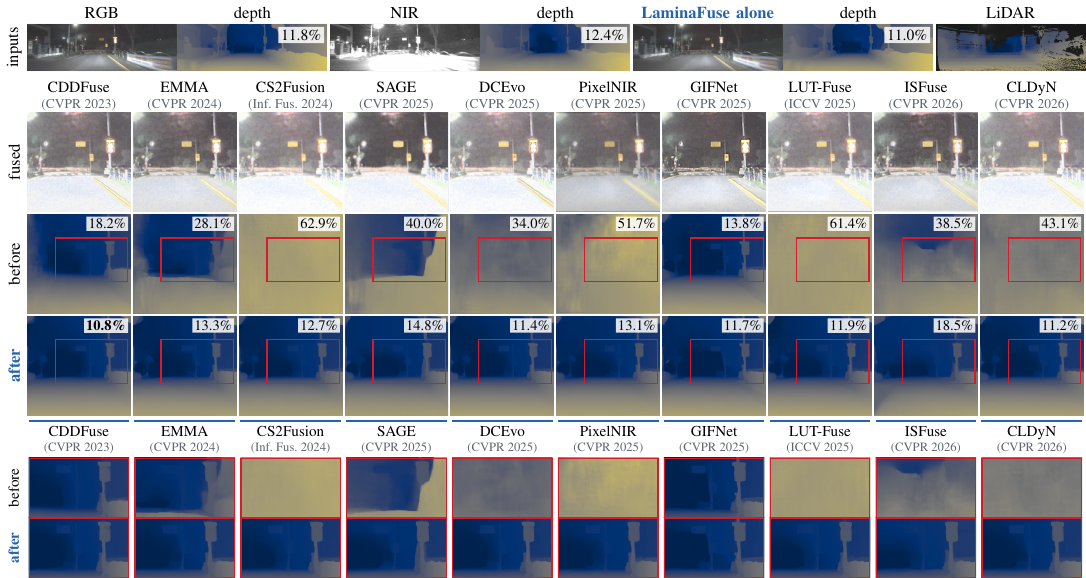}{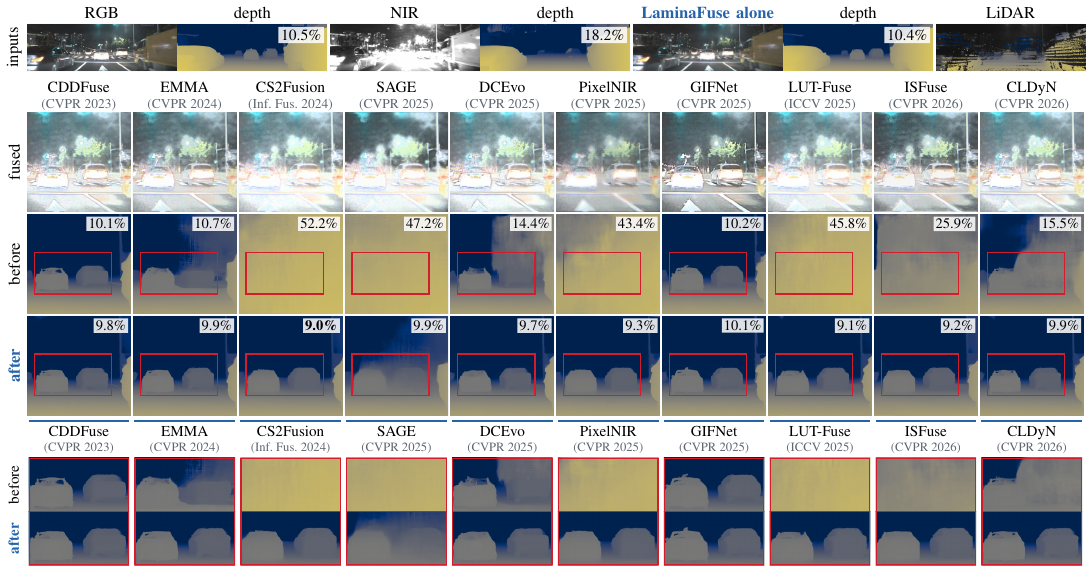}
  {Two night pairs from MS2, arranged as in Fig.~\ref{fig:compare}. Fast-FoundationStereo~\cite{fastfoundationstereo} (CVPR 2026) estimates depth. Percentages give AbsRel over the full stereo pair, including regions outside the red boxes.}
  {fig:ms2}
\exampletext[15pt]
  {In the upper pair of Fig.~\ref{fig:ms2}, the outline of the road sign is easier to see in the depth map after the base is replaced. The error of CS2Fusion falls from 62.9\% to 12.7\%, still above the 11.8\% of RGB. All ten networks improve over their own outputs. Four also yield lower errors than RGB (CDDFuse, DCEvo, GIFNet, and CLDyN).}
  {In the lower pair, the cars are easier to distinguish in the corrected depth maps. The error of CS2Fusion falls from 52.2\% to 9.0\%, while that of GIFNet changes only from 10.2\% to 10.1\%. All ten corrected outputs have lower errors than RGB (10.5\%), and LaminaFuse alone gives 10.4\%. NIR alone, which is overexposed near the car, gives 18.2\%.}
\end{document}